\documentclass[11pt]{article}

\usepackage[letterpaper]{geometry}
\usepackage[english]{babel}
\usepackage{graphicx}
\usepackage{float}
\usepackage[colorlinks=true, allcolors=blue]{hyperref}
\usepackage{amsmath}
\usepackage{mathrsfs}
\usepackage{amsfonts}
\usepackage{csvsimple}
\usepackage{tabularx}
\usepackage{amsthm}
\usepackage{subcaption}
\usepackage{xcolor}
\usepackage{authblk}
\usepackage{tikz}
\usepackage{mathtools}
\usepackage{booktabs}
\usetikzlibrary{arrows.meta,calc}

\numberwithin{equation}{section}
\graphicspath{ {images/} }

\newtheorem{theorem}{Theorem}[section]
\newtheorem{lemma}{Lemma}[section]
\newtheorem{definition}{Definition}[section]
\newtheorem{corollary}{Corollary}[section]
\newtheorem{proposition}{Proposition}[section]
\newtheorem{remark}{Remark}[section]

\usepackage{longtable,booktabs}
\date{}

\usepackage{amsmath,amssymb,booktabs,longtable,tikz}
\usetikzlibrary{arrows.meta}

\begin{document}

\title{\bf\Large {A novel monomial-space method for quasi-exact solvability}}

\author[1]{Siyu Li \footnote{Siyu.Li@latrobe.edu.au}}
\author[2]{Ian Marquette \footnote{i.marquette@latrobe.edu.au}}
\author[3]{Sarah Post \footnote{spost@hawaii.edu}}
\author[4]{Yao-Zhong Zhang \footnote{yzz@maths.uq.edu.au}}

\affil[1]{\em Department of Mathematical and Physical Sciences, La Trobe University, Bundoora, VIC 3086, Australia}
\affil[2]{\em Department of Mathematical and Physical Sciences, La Trobe University, Bendigo, VIC 3552, Australia}
\affil[3]{\em Department of Mathematics, University of Hawaii, Honolulu, HI 96822, United States of America}
\affil[4]{\em School of Mathematics and Physics, The University of Queensland, Brisbane, QLD 4072, Australia}

\maketitle

\begin{abstract}
Quasi-exact solvability is usually studied by algebraization or direct analytic methods such as the Bethe ansatz. We develop a novel grading method that connects these approaches without assuming an algebraic realization in advance. We derive the necessary and sufficient linear conditions for tridiagonal actions of a second-order differential operator with polynomial coefficients on a finite monomial space which may omit intermediate powers and/or the constant monomial. These conditions determine the admissible parameters, finite matrix representation and directed action graph. For polynomial algebra closure, we distinguish identities of differential operators from relations that hold only on finite modules. Local Liouville and gauge transformations connect the algebraic sectors of ordinary and weighted Schr\"odinger equations. Our construction yields two strongly connected sectors joined by a one-way ladder connection. The resulting module is a non-split extension of two irreducible sectors. The finite matrix can develop a Jordan block at resonant parameter values, although the corresponding physical Schr\"odinger problem remains diagonalizable. For a real hyperbolic realization, the invariant sector gives normalizable algebraic bound states and the quotient sector gives non-normalizable formal solutions. We prove that a connected tridiagonal monomial module of a second-order differential operator with at least four basis monomials must have equally spaced exponents. For exceptional three-state sectors, we obtain explicit eigenvectors, including cases with elliptic Liouville quadrature. For degree bounds $(5,4,3)$ on subspaces of $\mathcal L_6=\operatorname{span}\{1,z,\ldots,z^6\}$, we classify all $127$ nonempty exponent sets, obtain their generic action graphs and degree reductions, compare them with the standard $sl(2)$ realization and derive the corresponding Fuchsian equations.
\end{abstract}

\section{Introduction}

Exactly solvable and quasi-exactly solvable differential equations connect spectral theory, special functions and representation theory. A standard approach to quasi-exact solvability (QES) uses a differential operator realization of $sl(2)$ in one variable. In this approach, the differential operator is expressed as a polynomial in the $sl(2)$ generators, which act on a finite-dimensional polynomial space. This allows part of the spectral problem to be solved algebraically \cite{tur87,tur88,gon91,gon92a,gon92b,post94}. Polynomial deformations of Lie algebras extend this setting by allowing commutators that are polynomial in the generators \cite{zhe92,bon94,let95,be99,deb00}. Related algebraic structures occur in bosonic and spin--boson models, where Bargmann realizations and Bethe ansatz equations produce finite sets of exact states \cite{ya10a,ya10b,lee11}.

The algebraic and analytic descriptions of QES systems are not always presented in the same form. Polynomial solutions may exist even when the underlying $sl(2)$ structure is not immediately apparent. A suitable change of variable or gauge transformation may reveal this structure. This leads us to a different approach. We start directly from the differential equation and seek to determine its finite algebraic sector and the associated algebraic structure, without assuming in advance which algebra describes the system. Quadratic algebra descriptions of the Lipkin--Meshkov--Glick model, the asymmetric rigid rotor and the two-axis countertwisting Hamiltonian \cite{li25}, together with supersymmetric deformations of QES systems \cite{li25b}, provide examples relevant to this distinction. St\"ackel transforms and coupling constant metamorphosis also show that the absence of a standard $sl(2)$ form in one realization does not exclude such a form after transformation \cite{li26stackel}.

A second ingredient is the theory of finite invariant polynomial and monomial spaces \cite{bri94,bri98,deb00,deb03,gom05,kli04,gom07}. The standard $sl(2)$ module is the consecutive space $\operatorname{span}\{1,z,\ldots,z^N\}$, but finite invariant spaces may start at a positive degree, contain missing monomials, or decompose into several components. We consider general finite monomial spaces
\[
\mathcal F_K=\operatorname{span}\{z^{k_0},z^{k_1},\ldots,z^{k_M}\},\qquad 0\le k_0<\cdots<k_M,
\]
with no restriction on the number of gaps. When gaps occur, we also use the term exceptional monomial space, following the finite-dimensional monomial space literature. This is distinct from an infinite system of exceptional orthogonal polynomials: here the monomials form a finite QES module. Likewise, the polynomial factors of individual QES eigenfunctions should not be identified automatically with Bender--Dunne spectral polynomials.

Our choice of monomial spaces provides a common setting for comparison with the earlier work of Brihaye and Debergh. Some conclusions depend on this restriction. In particular, equal spacing of the exponents for connected tridiagonal modules of dimension at least four is proved here for monomial spaces and second-order differential operators. It is not asserted for arbitrary invariant polynomial spaces.

The method developed in this paper begins with a second-order ODE with polynomial coefficients of degree bounds $(n,n-1,n-2)$. Euler grading decomposes the differential operator into homogeneous components. Their positive, zero and negative grades define generalized raising, diagonal and lowering operators. For a specific exponent set $K$, the requirement that the total raising and lowering operators connect only adjacent monomials gives explicit linear conditions on the ODE coefficients. The same calculation determines the finite matrix representation of the operator. In this form, the problem is inverse: the ODE coefficients and the finite monomial module are determined together, rather than obtained from a representation fixed in advance.

The graded action also defines a directed graph on the exponent set. This graph records the nonzero ladder transitions and gives a direct description of reducible, decomposable and indecomposable finite modules. The homogeneous differential operators provide, at the same time, a natural set of generators with which to investigate polynomial algebras. Finite-dimensional invariance and polynomial algebra closure are treated separately. Some algebraic identities hold for the differential operators themselves, while others hold only when the operators act on a particular finite-dimensional QES space. This distinction is essential for determining what algebra is genuinely associated with the ODE and what additional relations are consequences of a particular finite representation.

We can also study indecomposable modules without fixing an upper bound on the monomial degrees in advance. The main construction used here is a pair of strongly connected sectors joined by one directed bridge. Algebraically this gives a nonsplit short exact sequence rather than a direct sum, even though the matrix of the ODE is block triangular and its characteristic polynomial factorizes. We determine the two sector polynomials separately, identify the resonance mechanism by which a common sector eigenvalue produces a Jordan block in the finite algebraic matrix, and derive a Schr\"odinger realization in which the invariant sector supplies the physical algebraic bound states while the quotient sector gives formal, non-normalizable solutions. We then examine whether the same structure can occur when the monomial gaps are unequal. We show that a connected tridiagonal monomial module of a second-order differential operator with at least four basis monomials must have equally spaced exponents. Genuinely nonuniform connected tridiagonal modules are therefore confined to dimension three. These three-state sectors can be solved explicitly. The simplest example, involving a single missing monomial degree, reproduces a known rational extension of the generalized P\"oschl--Teller system. Examples with larger gaps generally lead to elliptic or hyperelliptic Liouville quadratures.

The method also connects the algebraic sector with spectral problems. By making a suitable change of variable and applying a gauge transformation, we can rewrite these equations in the standard Schr\"odinger form or in a weighted form. The weighted formulation includes Sturm--Liouville and radial-type realizations that do not naturally appear in the unweighted form. For generic parameter values, the coordinate quadrature is elliptic or hyperelliptic. Imposing conditions that give repeated roots on the leading polynomial coefficients may produce degenerate subfamilies for which the quadrature reduces to trigonometric or hyperbolic form. The physical interpretation then depends on the choice of interval, the integration measure and the behaviour of the solutions at the boundaries, rather than on algebraic solvability alone.

The relation with previous work is therefore specific. Debergh and Van den Bossche classified second-order ladder operators preserving finite-dimensional monomial spaces and closing to cubic polynomial deformations of a diagonal generator \cite{deb03}, while invariant subspace and intertwining approaches give further QES constructions beyond the standard Lie algebraic setting \cite{gom05,kli04,gom07}. The use of monomial spaces and polynomial algebras separately is not new. The contribution here is to combine them in a systematic construction that begins with the ODE: Euler grading, inverse determination of arbitrary gap tridiagonal monomial modules, action graph analysis, polynomial algebra closure at both the differential operator and finite module levels, and transformation of the resulting algebraic sector to Schr\"odinger form. The general results in Sections 2 and 3 do not require an upper bound on the monomial degrees to be fixed in advance.

To give a complete finite application of the method, we later specialize to the degree bounds $(5,4,3)$ and to nonempty subspaces of $\mathcal L_6=\operatorname{span}\{1,z,\ldots,z^6\}$. All $2^7-1=127$ exponent sets can then be treated exactly. This classification describes the different patterns of gaps between monomial degrees and the corresponding action graphs. It also identifies cases where the degrees of the differential operator coefficients can be reduced, compares the results with the standard differential operator realization of $sl(2)$ in one variable, and provides examples of Fuchsian and Schr\"odinger equations. The same finite problem also allows the distinction between global differential operator closure and closure on the finite QES module to be decided exactly.

The paper is organized as follows. Section 2 develops the Euler graded construction, the coefficient criterion for tridiagonal admissibility, the finite matrix problem and the local Schr\"odinger transformation. Section 3 establishes restrictions on the gaps between exponents and the possible action graphs, develops the nonsplit extension of two sectors and its Schr\"odinger realization, and proves that connected tridiagonal monomial modules of second-order differential operators with at least four basis monomials must have equally spaced exponents. It then examines the three-state cases with unequal gaps and presents the complete classification within $\mathcal L_6$. Section~4 relates selected admissible spaces to Heun and higher Fuchsian equations. Section~5 derives ordinary and weighted Schr\"odinger realizations and analyses the displayed algebraic states. Section~6 explains the commutator algebra generated by the graded differential operators and the additional relations that appear after restriction to a finite QES space. The appendices provide the longer sector recurrences, the analysis of boundary conditions, a complete collection of the action graphs, the detailed algebraic closure formulas, and the classification results for $\mathcal L_6$.

\section{Polynomial differential operators and monomial spaces}\label{ODE with degrees of polynomial coefficients}

We begin with arbitrary degree $n$. The aim is to extract from the differential operator the homogeneous components, the conditions for a finite monomial sector, and the associated finite matrix problem. We do not fix an upper monomial degree or a particular value of $n$ in advance. The coefficient degree bounds remain $(n,n-1,n-2)$.

Let $D=d/dz$, let $n\geq2$, and consider
\begin{equation}\label{GR ODE n n-1 n-2}
 Tf=(XD^2+YD+Z)f=0,
\end{equation}
where
\begin{equation}
 X(z)=\sum_{i=0}^n a_i z^i,\qquad
 Y(z)=\sum_{j=0}^{n-1}b_jz^j,\qquad
 Z(z)=\sum_{k=0}^{n-2}c_kz^k.
\end{equation}
The degrees are bounded by $(n,n-1,n-2)$ and exact degree requires a nonzero leading coefficient. The algebraic results are over $\mathbb C$ (or over $\mathbb R$ with the same arguments). Set coefficients outside the displayed ranges equal to zero. The zero operator is allowed as a degeneration of an individual homogeneous component and a genuinely second-order equation requires $X\not\equiv0$.

\begin{definition}\label{grading operator construction}
The differential monomial $z^pD^q$ has grade $p-q$. The homogeneous components of $T$ are
\begin{equation}
 A_{-2}=a_0D^2,\qquad A_{-1}=a_1zD^2+b_0D,
\end{equation}
and
\begin{equation}
 A_r=a_{r+2}z^{r+2}D^2+b_{r+1}z^{r+1}D+c_rz^r,
 \qquad 0\leq r\leq n-2.
\end{equation}
Thus $T=\sum_{r=-2}^{n-2}A_r$. We define $P_0=zD-t$, where $t$ is an arbitrary constant. The commutation relations below hold for any value of $t$, including noninteger values.
\end{definition}

\begin{lemma}\label{Euler grading lemma}
The homogeneous components satisfy $[P_0,A_r]=rA_r$. Moreover,
\begin{equation}
 A_0=a_2P_0^2+[(2t-1)a_2+b_1]P_0+t[(t-1)a_2+b_1]+c_0.
\end{equation}
\end{lemma}
\begin{proof}
The identities $[zD,z]=z$ and $[zD,D]=-D$ imply
$[zD,z^pD^q]=(p-q)z^pD^q$ by the commutator product rule. The scalar shift commutes with every operator. Finally, with $\mathcal E=zD=P_0+t$, one has $z^2D^2=\mathcal E(\mathcal E-1)$. Substituting this identity into $A_0$ gives the stated formula.
\end{proof}

A grade describes how a component changes a monomial degree. It is not the order of the differential operator. Thus a component of grade $2$ sends $z^s$ to a multiple of $z^{s+2}$, whereas a component of grade $-1$ sends it to a multiple of $z^{s-1}$.

\subsection{Tridiagonal admissibility}

For a fixed exponent set, the admissibility conditions determine the allowed coefficients of the ODE. Conversely, for a fixed family of ODEs, the same conditions determine which exponent sets can occur. This gives a direct test for a finite monomial sector before any polynomial algebra closure condition is imposed.

The standard monomial space is $\mathcal L_N=\operatorname{span}\{1,z,\ldots,z^N\}$. We consider its nonempty coordinate subspaces, including those with missing degrees. Our aim is to find the coefficient constraints for each chosen subspace without assuming consecutive exponents.

\begin{definition}\label{ladder operator action rules}
Define
\begin{equation}\label{ladder operators R+R-R0}
 R_+=\sum_{r=1}^{n-2}A_r,\qquad R_0=A_0,\qquad R_-=A_{-1}+A_{-2},
\end{equation}
where an empty sum is zero. Let
$\mathcal F=\operatorname{span}\{z^{i_1},\ldots,z^{i_m}\}$ with
$0\leq i_1<\cdots<i_m$ and integer exponents. We call $\mathcal F$ tridiagonally admissible when
\begin{equation}\label{ladder operators actions}
\begin{aligned}
 R_+z^{i_k}&=e_{k+1,k}z^{i_{k+1}} &&(1\leq k\leq m-1),\\
 R_-z^{i_k}&=f_{k-1,k}z^{i_{k-1}} &&(2\leq k\leq m),\\
 R_0z^{i_k}&=h_{k,k}z^{i_k} &&(1\leq k\leq m),
\end{aligned}
\end{equation}
and $R_+z^{i_m}=R_-z^{i_1}=0$. All action coefficients may vanish. For $m=1$, both ladder restrictions vanish.
\end{definition}
Since
\begin{equation}\label{T=RRR}
 T=R_++R_0+R_-,
\end{equation}
the restriction $T|_{\mathcal F}$ has a tridiagonal matrix. With columns denoting images of basis vectors, its entries are
\begin{equation}\label{matrix T}
 (M_T)_{jk}=\begin{cases}
 h_{k,k},&j=k,\\ e_{k+1,k},&j=k+1,\\
 f_{k-1,k},&j=k-1,\\0,&\text{otherwise}.
 \end{cases}
\end{equation}
This convention includes the final off-diagonal entries and applies to every $m\geq1$.

\begin{proposition}[Coefficient criterion]\label{coefficient criterion}
Put $q_r(s)=a_{r+2}s(s-1)+b_{r+1}s+c_r$ with coefficients outside the stated ranges taken to be zero. A space $\mathcal F$ is tridiagonally admissible if and only if every coefficient $q_r(i_k)$ vanishes except for the diagonal grade and, when present, the grades leading to the preceding or following basis monomial. At the lower endpoint both negative grade coefficients vanish, and at the upper endpoint all positive grade coefficients vanish. In particular, for a fixed exponent set the conditions are homogeneous linear equations in the coefficients of $T$.
\end{proposition}
\begin{proof}
Differentiation gives $A_rz^s=q_r(s)z^{s+r}$. Terms with zero coefficient are omitted, including formal negative powers arising from differentiating $1$ or $z$. Distinct grades produce distinct exponents, so their nonzero terms cannot cancel. The action rules therefore hold precisely when all forbidden shifts have zero coefficient. The displayed expression for $q_r$ proves linearity and also sufficiency.
\end{proof}

For example, in $\operatorname{span}\{1,z^2,z^3\}$, a raising transition $1\to z^2$ has grade $2$, while $z^2\to z^3$ has grade $1$. A direct transition $1\to z^3$ would preserve the space, but it would not be tridiagonal in this ordered basis.

Ordinary invariance $T\mathcal F\subseteq\mathcal F$ only excludes exponents outside the chosen set. It permits jumps over an included monomial, and is therefore weaker than tridiagonal admissibility. For example,
\[
 T=z^4D^2+(z^2-2z^3)D+2z^2-2z
\]
preserves $\operatorname{span}\{1,z,z^2\}$, since $T1=-2z+2z^2$, $Tz=-z^2$ and $Tz^2=0$, but its raising action is not tridiagonal in the increasing degree basis. Our classification concerns Definition~\ref{ladder operator action rules}.

\subsection{Finite search and local Schr\"odinger transformation}
We write
\[
 \mathcal L_N^{(k_0,\ldots,k_M)}=\operatorname{span}\{z^{k_0},\ldots,z^{k_M}\},
 \qquad 0\leq k_0<\cdots<k_M\leq N.
\]
Here $N$ is an upper bound on the monomial degrees, $k_M$ is the largest exponent in the chosen space, and the corresponding matrix has dimension $M+1$. For example, $\mathcal L_6^{(0,1,4)}=\operatorname{span}\{1,z,z^4\}$. Applying Proposition~\ref{coefficient criterion} to all nonempty subsets of $\{0,\ldots,N\}$ gives a complete search within the chosen finite bound and within the specified admissibility class. It does not establish a classification for unbounded $N$.

Polynomial solutions of $Tf=0$ correspond to nonzero vectors in $\ker M_T$. When the differential operator depends on an energy parameter $E$, polynomial solutions can exist only for values of $E$ satisfying $\det M_T(E)=0$. However, this condition does not necessarily define a standard matrix eigenvalue problem. Such an interpretation is possible when $T(E)=L-EI$, with $L$ independent of $E$, or when the equation can be reduced to an equivalent form of this type. Tridiagonality alone does not imply diagonalizability: $T=z^3D^2-z^2D+z$ acts on $\operatorname{span}\{1,z\}$ by the nonzero nilpotent matrix $\left(\begin{smallmatrix}0&0\\1&0\end{smallmatrix}\right)$.

Consider the weighted equation
\begin{equation}\label{Schrodinger equation weight}
 \rho(x)\left(-\frac{d^2}{dx^2}+V(x)\right)\psi(x)=E\psi(x),
 \qquad \psi(x)=f(z(x))e^{-g(x)}.
\end{equation}
In the formulas below, $\rho(z)$ denotes the weight function expressed in terms of $z$. A prime denotes differentiation with respect to $z$ for each of the functions $X$, $Y$, $\rho$, and $h$.

\begin{proposition}[Local transformation]\label{local transformation proposition}
Assume that the weight function $\rho(z)$ is twice continuously differentiable and nonzero on the chosen real interval, or holomorphic and nonzero on the chosen complex domain. On a region where $X\rho\neq0$, choose a differentiable branch and a locally invertible change of variable
\begin{equation}\label{Transformation changing variable}
 x=y_\sigma(z)=\int^z\sqrt{\frac{\sigma\rho(t)}{X(t)}}\,dt,
 \qquad \sigma\in\{1,-1\}.
\end{equation}
Set
\begin{equation}\label{Transformation gauge factor}
 h=-\frac{Y}{2X}+\frac14\left(\frac{X'}X-\frac{\rho'}\rho\right),
 \qquad g(x)=\left[\int h(z)\,dz\right]_{z=z(x)}.
\end{equation}
Then $Tf=0$ is transformed to \eqref{Schrodinger equation weight} with
\begin{equation}\label{Transformation potential}
 V_\sigma(x)=\left[
 \frac{E-\sigma Z}{\rho}
 +\frac{\sigma X}{\rho}(h^2-h')
 -\frac{\sigma h}{2}\left(\frac{X'}\rho-\frac{X\rho'}{\rho^2}\right)
 \right]_{z=z(x)}.
\end{equation}
\end{proposition}
\begin{proof}
The change of variable gives $z_x^2=\sigma X/\rho$ and $z_{xx}=\frac\sigma2(X/\rho)'$. Differentiating $\psi=e^{-g}f$ twice yields
\[
 e^g\psi_{xx}=z_x^2f''+(z_{xx}-2hz_x^2)f'
 +[(h^2-h')z_x^2-hz_{xx}]f.
\]
The definition of $h$ makes the coefficient of $f'$ equal to $\sigma Y/\rho$. Using $Xf''+Yf'=-Zf$ then gives \eqref{Transformation potential}.
\end{proof}

The transformation above is valid locally, but it does not automatically establish that the original differential equation and the resulting Schr\"odinger equation have the same spectrum. For a real change of variable, we must choose an interval and a sign such that $\sigma\rho/X>0$. Complex changes of variable are also possible, but we must then check whether the resulting potential is real and determine the appropriate domain.

A single potential independent of the energy is obtained, for example, when $X$, $Y$, and $\rho$ do not depend on $E$, and $Z=\sigma E+Z_0$, with $Z_0$ also independent of $E$. When $Z=c_0+Z_0$, we use the convention $E=\sigma c_0$. In more general cases, the resulting equation may involve an energy-dependent potential rather than a single Schr\"odinger Hamiltonian.

The choice of integration measure is also important. When $\rho>0$, the natural Hilbert space for the symmetric realization of $\rho(-d^2/dx^2+V)$ is $L^2(dx/\rho)$, rather than necessarily $L^2(dx)$. When $\rho<0$ throughout the interval, we can introduce the positive weight $w=-1/\rho$ and write
\[
\left(-\frac{d^2}{dx^2}+V\right)\psi=(-E)w\psi.
\]

In particular, when $\rho>0$ the norm involves $\int |\psi(x)|^2\,dx/\rho(x)$. When $\rho<0$ and $w=-1/\rho>0$, it involves $\int w(x)|\psi(x)|^2\,dx$. This is why ordinary square integrability cannot simply be assumed for a weighted equation.

If $\rho$ changes sign or vanishes, the choice of intervals and the boundary conditions require separate examination. We discuss these questions for the examples in Section~5.

\section{Classification of ladder actions by monomial gaps}\label{Gap based classification of ladder actions}

The results in this section apply to arbitrary finite exponent sets. They show how the ordered gaps and the two endpoints restrict the positive and negative grade actions. The $\mathcal L_6$ classification in Subsection~\ref{finite L6 classification subsection} is considered only after these general restrictions have been established.

For a fixed exponent set $K=(k_0,\ldots,k_M)$, let
\[
 \delta_j=k_j-k_{j-1},\qquad j=1,\ldots,M.
\]
These ordered gaps determine the local action constraints. Sorting the gaps would record their sizes but not their original positions. For $M=0$ the gap list is empty. We therefore keep the original order when applying conditions involving the first or last exponent. Appendix~\ref{bounded enumeration appendix} records the ordered endpoint formulas and the complete bounded table.

For each exponent set, the admissibility equations define a linear coefficient space. By the generic action, we mean the action for parameter values for which every coefficient not forced to vanish by admissibility is nonzero. Special parameter choices may cause additional action coefficients to vanish and hence change the action graph without changing the exponent set.

\subsection{Differential realization of the ladder operators}
The ladder operators defined in Definition~\ref{ladder operator action rules} can be written explicitly as
\begin{align}
    &\begin{aligned}\label{rep R+}
        R_+=\sum_{i=3}^n a_i z^i \frac{d^2}{dz^2}+\sum_{j=2}^{n-1} b_j z^j \frac{d}{dz}+\sum_{k=1}^{n-2} c_k z^k,
    \end{aligned}\\
    &\begin{aligned}\label{rep R0}
        R_0=a_2z^2 \frac{d^2}{dz^2}+b_1 z\frac{d}{dz}+c_0,
    \end{aligned}\\
    &\begin{aligned}\label{rep R-}
        R_-=(a_1 z+a_0)\frac{d^2}{dz^2}+b_0 \frac{d}{dz}.
    \end{aligned}
\end{align}
Their actions on a basis monomial $z^{k_j}$ are
\[
R_+ z^{k_j}=\sum_{q=1}^{n-2}e_{q}(k_j)z^{k_j+q},
\]
\[
e_{q}(k_j)=k_j(k_j-1)a_{q+2}+k_jb_{q+1}+c_q,\quad q=1,2,\ldots, n-2,
\]

\[
    R_-z^{k_j}=f_{-1}(k_j)z^{k_j-1}+f_{-2}(k_j)z^{k_j-2},
\]
\[
f_{-1}(k_j)=k_j[(k_j-1)a_1+b_0],\quad f_{-2}(k_j)=k_j(k_j-1)a_0,
\]

\[
 R_0 z^{k_j}=h_0(k_j) z^{k_j}.
\]
\[
h_0(k_j)=k_j(k_j-1)a_2+k_jb_1+c_0.
\]
These formulas give the local raising, lowering and diagonal coefficients. In the following subsections, we impose the boundary and gap conditions required for these actions to reduce to a tridiagonal representation on an admissible monomial subspace.

\subsection{Lowering actions: boundary and gap conditions}

For \(k_j\geq 0\), the lowering operator acts by
\begin{equation}\label{rep R-zu}
    R_-z^{k_j}=f_{-1}(k_j)z^{k_j-1}+f_{-2}(k_j)z^{k_j-2},
\end{equation}
where
\[
f_{-1}(k_j)=k_j[(k_j-1)a_1+b_0],\quad f_{-2}(k_j)=k_j(k_j-1)a_0.
\]

\begin{lemma}
The lower boundary condition
\[
R_-z^{k_0}=0
\]
is equivalent to one of the following alternatives:
\[
\begin{array}{c|c}
k_0 & \text{parameter constraints} \\ \hline
k_0=0 & \text{no constraint},\\[1mm]
k_0=1 & b_0=0,\\[1mm]
k_0>1 & a_0=0,\quad b_0=(1-k_0)a_1.
\end{array}
\]
\end{lemma}

\begin{proof}
Substituting $k_j=k_0$ into \eqref{rep R-zu} gives the following three cases. The two output powers are distinct, so their coefficients vanish separately.

For $k_0=0$, we have
\[
R_-z^{k_0}=0.
\]
For $k_0=1$, we have
\[
R_-z^{k_0}=b_0=0.
\]
For $k_0>1$, we have
\[
R_- z^{k_0}= k_0\big[(k_0-1)a_1+b_0\big]z^{k_0-1}
   + k_0(k_0-1)a_0 z^{k_0-2}=0,
\]
\[
a_0=0,\quad b_0=(1-k_0)a_1.
\]
\end{proof}

\begin{lemma}\label{R- rule}
Let \(\delta_j=k_j-k_{j-1}\). The condition
\[
R_-z^{k_j}\in \operatorname{span}\{z^{k_{j-1}}\}
\]
is equivalent to the following local alternatives:
\[
\begin{array}{c|c|c}
\delta_j & \text{required vanishing condition} & \text{possible adjacent action} \\ \hline
\delta_j=1 & f_{-2}(k_j)=0 & z^{k_j}\mapsto z^{k_j-1},\\[1mm]
\delta_j=2 & f_{-1}(k_j)=0 & z^{k_j}\mapsto z^{k_j-2},\\[1mm]
\delta_j\geq 3 & f_{-1}(k_j)=f_{-2}(k_j)=0 & z^{k_j}\mapsto 0.
\end{array}
\]
\end{lemma}

\begin{proof}
The differential realization of the operator \(R_-\) in (\ref{rep R-}) can only lower the monomial degree by one or two. If the adjacent gap is one, the \(z^{k_j-1}\) term is allowed and the \(z^{k_j-2}\) term must vanish. If the adjacent gap is two, the \(z^{k_j-2}\) term is allowed and the \(z^{k_j-1}\) term must vanish. If the gap is at least three, neither term reaches the preceding basis monomial, and hence both coefficients must vanish.
\end{proof}

\subsection{Raising actions: boundary and gap conditions}
For \(k_j\geq 0\), the raising operator acts by
\begin{equation}
\begin{split}\label{rep R+zu}
        R_+ z^{k_j}=\sum_{q=1}^{n-2}e_{q}(k_j)z^{k_j+q},
\end{split}
\end{equation}
where
\[
e_{q}(k_j)=k_j(k_j-1)a_{q+2}+k_jb_{q+1}+c_q,\quad q=1,2,\ldots, n-2.
\]

\begin{lemma}\label{boundary condition R+}
    The upper boundary condition
\[
R_+z^{k_M}=0
\]
is equivalent to
\[
 c_q=-k_M[(k_M-1)a_{q+2}+b_{q+1}],\quad q=1,2,\ldots,n-2.
\]
\end{lemma}
\begin{proof}
    Substitution in \eqref{rep R+zu} gives distinct output powers for the different positive grades. Each coefficient must vanish, yielding the displayed conditions.
\end{proof}

\begin{lemma}\label{R+ rule}
Assume the upper boundary condition of Lemma~\ref{boundary condition R+}, and let $0\leq j<M$. Then
\[
 e_q(k_j)=(k_j-k_M)[(k_j+k_M-1)a_{q+2}+b_{q+1}].
\]
The condition $R_+z^{k_j}\in\operatorname{span}\{z^{k_{j+1}}\}$ holds if and only if
\[
 e_q(k_j)=0\quad(q\neq\delta_{j+1}),\qquad 1\leq q\leq n-2.
\]
Equivalently, each forbidden grade satisfies
$b_{q+1}=-(k_j+k_M-1)a_{q+2}$. If $\delta_{j+1}>n-2$, every positive-grade coefficient must vanish at $k_j$.
\end{lemma}
\begin{proof}
Substitution of the upper boundary condition gives the factorization. Since $j<M$, the factor $k_j-k_M$ is nonzero. Different positive grades have different output exponents, so the coefficient criterion gives the assertion, including the case of an unavailable gap.
\end{proof}

\subsection{Action graphs and structural classification of admissible patterns}\label{gap classification}

The admissible monomial space ${\cal L}_{N}^{(k_0,\ldots,k_M)}$ has the monomial basis
\[
z^{k_0},z^{k_1},\ldots,z^{k_M}.
\]
The chosen exponents determine the coefficient constraints for the ladder actions. Together with the boundary conditions, these constraints determine the allowed action patterns on ${\cal L}_{N}^{(k_0,\ldots,k_M)}$. Red and blue arrows represent the allowed actions of $R_-$ and $R_+$ between adjacent basis monomials, respectively.

\begin{definition}\label{action graph definition}
At a fixed parameter value, draw a red arrow $z^{k_j}\to z^{k_{j-1}}$ when its lowering coefficient is nonzero, and a blue arrow $z^{k_j}\to z^{k_{j+1}}$ when its raising coefficient is nonzero. The generic graph of an admissibility family contains an arrow when its coefficient is not identically zero on that family. All arrows that are generically present occur simultaneously for generic parameter values, since only finitely many conditions requiring nonzero coefficients must be satisfied.
\end{definition}

Here \emph{connected} means that the vertices remain connected when arrow directions are ignored, and \emph{strongly connected} means that each vertex can be reached from every other vertex by following the directions of the arrows. The two properties differ when a connection goes only one way.

\begin{proposition}[Module interpretation of the graph]\label{graph module proposition}
Let $\mathscr A$ be the unital algebra acting on $\mathcal F$ generated by $P_0,R_+,R_-$. Its invariant subspaces are exactly the spans of vertex sets closed under every outgoing arrow. The module is irreducible if and only if the action graph is strongly connected, and indecomposable if and only if its underlying undirected graph is connected. The connected components give its decomposition into indecomposable summands.
\end{proposition}
\begin{proof}
The eigenvalues $k_j-t$ of $P_0$ are distinct. The polynomials
\[
 \Pi_j=\prod_{\ell\ne j}\frac{P_0-(k_\ell-t)I}{k_j-k_\ell}
\]
are the projections onto the individual monomial lines. Hence every $\mathscr A$-invariant subspace is a coordinate subspace, and invariance under the ladders is exactly closure under outgoing arrows. A finite directed graph has no proper nonempty outgoing closed vertex set precisely when it is strongly connected. Further, an idempotent commuting with $\mathscr A$ commutes with $P_0$, so it is diagonal and commutation with every nonzero arrow forces its diagonal values to agree along each undirected edge. Thus a connected graph admits no nontrivial commuting idempotent, whereas disconnected components give such projections. This proves the decomposition assertion.
\end{proof}

The module statements concern this grading-extended algebra, not the single matrix $M_T$. They are valid even before a particular polynomial presentation of $\mathscr A$ has been found. The same algebra can be generated by $P_0$ and the homogeneous components. Since these components have distinct grades, we can use polynomials in the commutator operator $\operatorname{ad}P_0$ to isolate each component of $R_+$ and $R_-$. Moreover, $R_0$ is a polynomial in $P_0$.

\begin{lemma}\label{ladder operator coefficients lemma}
The polynomial $f_{-1}(s)=s[(s-1)a_1+b_0]$, unless identically zero, has at most one zero among positive exponents. If it vanishes at two distinct positive exponents, then $a_1=b_0=0$. The polynomial $f_{-2}(s)=a_0s(s-1)$ is nonzero at every integer $s\geq2$ when $a_0\neq0$.

After the upper boundary condition has been imposed, a fixed raising coefficient
\[
 e_q(s)=(s-k_M)[(s+k_M-1)a_{q+2}+b_{q+1}]
\]
that is not identically zero has at most one zero below $k_M$. Two distinct zeros below $k_M$ force $a_{q+2}=b_{q+1}=c_q=0$.
\end{lemma}
\begin{proof}
Divide the first coefficient by the nonzero exponent $s$, or the raising coefficient by $s-k_M$. In each case the remaining factor is affine in $s$, so two distinct zeros imply that both affine coefficients vanish. Since $f_{-2}(s)=a_0s(s-1)$, this coefficient cannot vanish for any integer $s\geq 2$ when $a_0\neq 0$. These statements do not imply that a nonzero differential operator has a nonzero restriction to every finite space: its entire basis may consist of zeros of its action coefficient.
\end{proof}

The restrictions to positive exponents and to exponents below the upper endpoint are essential. For example, $D^2$ is a nonzero operator but annihilates $\operatorname{span}\{1,z\}$. With this qualification the local rules give the following structural result. The detailed coefficient constraints are collected in Appendix~\ref{bounded enumeration appendix}.

\begin{proposition}\label{classification of ladder operator R+ R-}
Let
\[ \mathcal L_N^{(k_0,\ldots,k_M)} = \operatorname{span}\{z^{k_0},z^{k_1},\ldots,z^{k_M}\} \]
be an admissible monomial subspace. Let
\[ \Gamma_-(\mathcal L_N^{(k_0,\ldots,k_M)}) \qquad\text{and}\qquad \Gamma_+(\mathcal L_N^{(k_0,\ldots,k_M)}) \]
denote the generic admissible action graphs associated with \(R_-\) and \(R_+\), respectively. Then, for each of the two ladder operators, the corresponding generic admissible action graph belongs to one of the following structural types.
\begin{enumerate}
\item \textbf{Fully connected pattern.} Every adjacent pair of monomial basis elements is connected by a generic nonzero transition of the corresponding ladder operator. For \(R_-\), the action graph is

\[ \Gamma_-(\mathcal L_N^{(k_0,\ldots,k_M)})=\{z^{k_0}\ \textcolor{red}{\longleftarrow}\ z^{k_1} \ \textcolor{red}{\longleftarrow}\ \cdots \ \textcolor{red}{\longleftarrow}\ z^{k_j} \ \textcolor{red}{\longleftarrow} \ z^{k_{j+1}}\ \textcolor{red}{\longleftarrow}\ \cdots \ \textcolor{red}{\longleftarrow}\ z^{k_M}\}, \]

while for \(R_+\), the action graph is

\[ \Gamma_+(\mathcal L_N^{(k_0,\ldots,k_M)})=\{z^{k_0}\ \textcolor{blue}{\longrightarrow}\ z^{k_1} \ \textcolor{blue}{\longrightarrow}\ \cdots \ \textcolor{blue}{\longrightarrow}\ z^{k_j} \textcolor{blue}{\longrightarrow}\ z^{k_{j+1}}\ \textcolor{blue}{\longrightarrow}\ \cdots \ \textcolor{blue}{\longrightarrow}\ z^{k_M}\}. \]

\item \textbf{Single-defect pattern.} All adjacent pairs are connected by a generic nonzero transition except for one exceptional gap. In this case the ladder restriction is nonzero:

\[ R_\pm|_{\mathcal L_N^{(k_0,\ldots,k_M)}}\neq 0. \]

For \(R_-\) the action graph is

\[ \Gamma_-(\mathcal L_N^{(k_0,\ldots,k_M)})=\{z^{k_0}\ \textcolor{red}{\longleftarrow}\ \cdots \ \textcolor{red}{\longleftarrow}\ z^{k_j} \qquad z^{k_{j+1}}\ \textcolor{red}{\longleftarrow}\ \cdots \ \textcolor{red}{\longleftarrow}\ z^{k_M}\}, \]

and for \(R_+\) it is
\[ \Gamma_+(\mathcal L_N^{(k_0,\ldots,k_M)})=\{z^{k_0}\ \textcolor{blue}{\longrightarrow}\ \cdots \ \textcolor{blue}{\longrightarrow}\ z^{k_j} \qquad z^{k_{j+1}}\ \textcolor{blue}{\longrightarrow}\ \cdots \ \textcolor{blue}{\longrightarrow}\ z^{k_M}\}. \]

The empty space between \(z^{k_j}\) and \(z^{k_{j+1}}\) denotes the exceptional gap where no generic admissible action of the corresponding ladder operator is present.

\item \textbf{Zero-action pattern.} All generic nonzero transitions of this ladder operator vanish, and the corresponding action graph is a disjoint union of isolated vertices. Equivalently, the ladder restriction vanishes:

\[ R_\pm|_{\mathcal L_N^{(k_0,\ldots,k_M)}}=0. \]

The action graph is:

\[ \Gamma_\pm(\mathcal L_N^{(k_0,\ldots,k_M)})=\{z^{k_0}\quad z^{k_1}\quad \cdots \quad z^{k_j} \quad z^{k_{j+1}}\quad \cdots\quad z^{k_M}\}. \]

\end{enumerate}
\end{proposition}

\begin{proof}
The cases with at most two gaps satisfy the statement directly. For the lowering operator, first suppose $a_0=0$. Every nonunit gap requires a zero of $f_{-1}$ at its positive source exponent. If the lowering restriction is nonzero, Lemma~\ref{ladder operator coefficients lemma} permits at most one such missing edge, including any additional zero on an allowed edge. If $a_0\neq0$, every source exponent at least two must have a preceding gap of two, and the corresponding lowering arrow is nonzero. The only other possible source is the exponent one, which can contribute at most one missing edge. This proves the lowering assertion.

Consider a raising component of positive grade $q$ that acts nontrivially on the monomial space. Tridiagonality requires its coefficient to vanish at the source exponent of each gap different from $q$. By the preceding lemma, there is at most one such zero below $k_M$, so at least $M-1$ of the $M$ gaps must equal $q$. Two distinct positive grades acting nontrivially would therefore require $2(M-1)\leq M$, which implies $M\leq2$.

Thus, for $M\geq3$, at most one positive grade acts nontrivially. If such a component exists, at most one arrow between consecutive basis monomials is missing. Otherwise, the raising graph has no arrows. These conclusions hold for every admissible choice of parameters, including generic choices.
\end{proof}

\subsection{Indecomposable two-sector modules and one-way extensions}\label{two sector indecomposable subsection}

A useful indecomposable pattern consists of two internally irreducible sectors joined by one directed bridge. We first illustrate this construction on a space of consecutive monomials. The constraints for spaces with unequal exponent gaps are considered in the next subsection. Let
\[
 \mathcal F_M=\operatorname{span}\{1,z,\ldots,z^M\},\qquad
 \mathcal V_-=\operatorname{span}\{1,\ldots,z^m\},\qquad
 \mathcal V_+=\operatorname{span}\{z^{m+1},\ldots,z^M\},
\]
where $0\le m<M$, and put $\mathcal E=zD$.  The ladder operators
\begin{equation}\label{two sector ladders upward}
 R_+=\lambda z(M-\mathcal E),\qquad
 R_-=\mu D(\mathcal E-m-1),\qquad \lambda\mu\ne0,
\end{equation}
act by
\begin{equation}\label{two sector ladder action upward}
 R_+z^j=\lambda(M-j)z^{j+1},\qquad
 R_-z^j=\mu j(j-m-1)z^{j-1}.
\end{equation}
Hence both directions occur inside each sector, whereas
\[
 R_+z^m=\lambda(M-m)z^{m+1}\ne0,
 \qquad R_-z^{m+1}=0.
\]
The action graph is therefore
\[
 1\leftrightarrow z\leftrightarrow\cdots\leftrightarrow z^m
 \longrightarrow
 z^{m+1}\leftrightarrow\cdots\leftrightarrow z^M.
\]

\begin{proposition}[Two-sector nonsplit extension]\label{two sector extension proposition}
For the algebra generated by $\mathcal E,R_+,R_-$, the space $\mathcal V_+$ is irreducible, the quotient $\mathcal F_M/\mathcal V_+$ is irreducible, and
\begin{equation}\label{two sector exact sequence}
 0\longrightarrow\mathcal V_+\longrightarrow\mathcal F_M
 \longrightarrow\mathcal F_M/\mathcal V_+\longrightarrow0
\end{equation}
is nonsplit.  Thus $\mathcal F_M$ is indecomposable but reducible. The opposite one-way bridge orientation and an analogous gap-two construction can also be realized by second-order polynomial differential operators. Details are given in Appendix~\ref{appendix two sectors}.
\end{proposition}
\begin{proof}
The vanishing of the lowering coefficient at $j=m+1$ makes $\mathcal V_+$ invariant, and each sector is strongly connected by \eqref{two sector ladder action upward}.  Any complement of $\mathcal V_+$ that is invariant under $\mathcal E$ must be $\mathcal V_-$ because $\mathcal E$ has simple eigenvalues $0,1,\ldots,M$.  Since $R_+z^m$ has a nonzero component in $\mathcal V_+$, this complement is not invariant.
\end{proof}

The one-way link explains the difference between reducible and decomposable in this example. The upper sector is invariant, but the lower sector is not: the raising operator sends its top monomial into the upper sector. Thus the space has an invariant subspace without splitting into two invariant parts.

The same structure can be built directly into the ODE.  For real $\eta$ define
\begin{equation}\label{two sector ODE operator}
 T_{M,m}=\mathcal E(\mathcal E+\eta)+R_++R_-+c_0,
\end{equation}
or equivalently
\begin{equation}\label{two sector ODE}
 z(z+\mu)f''+
 \bigl[(\eta+1)z-\lambda z^2-\mu m\bigr]f'
 +(\lambda Mz+c_0)f=0.
\end{equation}
In the ordered decomposition $\mathcal F_M=\mathcal V_-\oplus\mathcal V_+$,
\begin{equation}\label{two sector block matrix}
 [T_{M,m}]=
 \begin{pmatrix}T_-(c_0)&0\\ C&T_+(c_0)\end{pmatrix},
 \qquad \operatorname{rank}C=1,
\end{equation}
so
\begin{equation}\label{two sector secular factorization}
 \det[T_{M,m}]=\det T_-(c_0)\,\det T_+(c_0).
\end{equation}
The characteristic polynomial factorizes, but the module does not split.  If $N=M-m$ and $u_n=z^{m+1+n}$, then the two off-diagonal coefficients of $T_+$ connecting $u_n$ and $u_{n+1}$ have product
\[
 \lambda\mu\,(N-1-n)(n+1)(m+n+2).
\]
For $\lambda\mu>0$ these products are positive, so $T_+$ is diagonally similar to a real symmetric Jacobi matrix.  It follows that the invariant sector has $N$ simple real algebraic eigenvalues.

The one-way bridge also affects resonant eigenvalues.  Write
\[
 \Pi(c_0)=\det T_-(c_0),\qquad \Delta(c_0)=\det T_+(c_0).
\]
\begin{theorem}[Resonance across the bridge]\label{two sector resonance theorem}
If $c_*$ is a simple zero of both $\Pi$ and $\Delta$, then $c_*$ has algebraic multiplicity two but geometric multiplicity one in $[T_{M,m}]$.  Hence the finite algebraic matrix contains a Jordan block of size two at $c_*$.
\end{theorem}
\begin{proof}
At a common simple zero, each diagonal block has a one-dimensional kernel.  The rank-one bridge couples the last component of the lower sector eigenvector to the first component of the upper sector. Both components are nonzero for the irreducible tridiagonal blocks.  The lower sector eigenvector therefore fails the compatibility condition required to extend it through the upper block, while the upper sector eigenvector remains.  The determinant factorization gives algebraic multiplicity two.
\end{proof}
For example, $M=2$, $m=0$, $\eta=0$ and $\lambda\mu=2$ give $\Pi(c_0)=c_0$ and $\Delta(c_0)=c_0(c_0+5)$, so $c_0=0$ is such a resonance.  This Jordan structure belongs to the finite algebraic representation, not to the physical Schr\"odinger Hamiltonian considered next.

\subsubsection{Schr\"odinger form and the physical invariant sector}
Assume $\lambda>0$ and $\mu>0$.  Since $X(z)=z(z+\mu)$, the Liouville coordinate and gauge factor may be chosen as
\begin{equation}\label{two sector coordinate}
 x=2\operatorname{arsinh}\sqrt{\frac z\mu},\qquad
 z=\mu\sinh^2\frac x2,
\end{equation}
\begin{equation}\label{two sector gauge}
 \psi=e^{-\lambda z/2}z^{-(2m+1)/4}
 (z+\mu)^{(2\eta+2\lambda\mu+2m+1)/4}f(z).
\end{equation}
Then
\begin{equation}\label{two sector Schrodinger equation}
 \left(-\frac{d^2}{dx^2}+V_{M,m}(x)\right)\psi=c_0\psi,
\end{equation}
with
\begin{align}
 V_{M,m}(x)={}&
 \frac{\lambda^2\mu^2}{4}\sinh^4\frac x2
 -\lambda\mu\left(M+\frac{\eta+1}{2}+\frac{\lambda\mu}{4}\right)\sinh^2\frac x2 \notag\\
 &+\frac{(2m+1)(2m+3)}{16}\operatorname{csch}^2\frac x2
 -\frac{4(\eta+\lambda\mu+m)^2-1}{16}\operatorname{sech}^2\frac x2 \notag\\
 &+\frac{\eta^2}{4}+\frac{\lambda\mu(\eta+m)}{2}
 +\frac{\lambda^2\mu^2}{4}.
 \label{two sector potential}
\end{align}
After $x=2y$, this has the standard hyperbolic QES functional form containing $\sinh^4y$, $\sinh^2y$, $\operatorname{csch}^2y$ and $\operatorname{sech}^2y$ terms \cite{ush94}.  The point here is therefore not a new functional form for the potential, but its realization through the nonsplit two-sector module.

\begin{proposition}[Physical algebraic sector]\label{two sector physical theorem}
For $\lambda,\mu>0$, the $N=M-m$ eigenvectors of the invariant block $T_+$ give square-integrable algebraic bound states. Algebraic eigenvectors with a nonzero quotient sector component are not square integrable at $x=0$.  Hence the physical algebraic sector is precisely $\mathcal V_+$.
\end{proposition}
\begin{proof}
For an upper-sector polynomial $f=z^{m+1}p(z)$, one has $z\sim\mu x^2/4$ at the origin and therefore
\[
 \psi(x)=O(x^{m+3/2}).
\]
At infinity, the factor $e^{-\lambda z/2}$ gives decay faster than any exponential in $x$.  By contrast, an eigenvector with nonzero quotient component has a nonzero lowest coefficient and
\[
 \psi(x)=O(x^{-m-1/2}),
\]
which is not square integrable.  The $N$ upper-sector energies are real and simple by the Jacobi similarity above.
\end{proof}

For instance, with $M=4$, $m=1$, $\lambda=\mu=1$ and $\eta=0$, the physical sector is $\operatorname{span}\{z^2,z^3,z^4\}$ and
\[
 \det T_+(c_0)=c_0^3+29c_0^2+230c_0+448,
\]
which has three simple real zeros.  The corresponding potential is
\begin{equation}\label{two sector example potential}
 V(x)=\frac14\sinh^4\frac x2-\frac{19}{4}\sinh^2\frac x2
 +\frac{15}{16}\operatorname{csch}^2\frac x2
 -\frac{15}{16}\operatorname{sech}^2\frac x2+\frac34.
\end{equation}
Thus the same example displays a nonsplit algebraic module, a factorized secular polynomial and a proper physical QES subspace.  Reverse bridge orientations and the related gap-two construction are recorded in Appendix~\ref{supp indecomposable appendix}.

\subsection{Nonuniform gaps: rigidity and three-state sectors}\label{nonuniform indecomposable subsection}
The preceding construction uses equally spaced exponents.  For a connected tridiagonal module this is essentially forced once the dimension is at least four.

\begin{theorem}[Uniform gaps in connected tridiagonal monomial spaces]\label{nonuniform indecomposable rigidity theorem}
Let
\[
 \mathcal F=\operatorname{span}\{z^{k_0},z^{k_1},\ldots,z^{k_M}\},
 \qquad k_0<k_1<\cdots<k_M,
\]
be tridiagonally admissible for a second-order polynomial differential operator, and suppose that its action graph is connected. If $M\ge3$, then all consecutive gaps are equal. Consequently, a connected tridiagonal monomial module with genuinely nonuniform gaps has dimension at most three.
\end{theorem}
\begin{proof}
Let $m_r$ be the number of gaps equal to $r$.  A nonzero homogeneous component of grade $r$ acts with a coefficient polynomial of degree at most two in the Euler eigenvalue.  If it supplies an edge, tridiagonal admissibility forces zeros at the relevant endpoint and at every source whose neighbouring gap is not $r$.  Hence it has at least $M+1-m_r$ distinct zeros, so $m_r\ge M-1$.  Two distinct gap values would therefore satisfy $M\ge2(M-1)$, which is impossible for $M\ge3$.
\end{proof}

The bound is sharp. The three-state case can be written explicitly.
\begin{proposition}[Arbitrary nonuniform three-state chain]\label{irregular triple proposition}
For $k_0<k_1<k_2$, put $p=k_1-k_0$ and $r=k_2-k_1$.  The operator
\begin{equation}\label{irregular triple operator}
 T=\mathcal E(\mathcal E+\eta)+c_0
 +\lambda z^p(\mathcal E-k_1)(\mathcal E-k_2)
 +\mu z^r(\mathcal E-k_0)(\mathcal E-k_2),
\end{equation}
with $\lambda\mu\ne0$, preserves $\operatorname{span}\{z^{k_0},z^{k_1},z^{k_2}\}$ and gives the chain $z^{k_0}\to z^{k_1}\to z^{k_2}$.  Away from
\[
 k_0+k_1+\eta=0,\qquad k_0+k_2+\eta=0,\qquad k_1+k_2+\eta=0,
\]
its eigenpairs are
\begin{align}
 c_{0,2}&=-k_2(k_2+\eta),& f_2&=z^{k_2},\notag\\
 c_{0,1}&=-k_1(k_1+\eta),&
 f_1&=z^{k_1}+\frac{\mu p}{k_1+k_2+\eta}z^{k_2},\notag\\
 c_{0,0}&=-k_0(k_0+\eta),&
 f_0&=z^{k_0}-\frac{\lambda(p+r)}{k_0+k_1+\eta}z^{k_1}
 -\frac{\lambda\mu pr}{(k_0+k_1+\eta)(k_0+k_2+\eta)}z^{k_2}.
 \label{irregular triple pair0}
\end{align}
At the excluded resonance values, the finite triangular matrix can develop Jordan blocks.
\end{proposition}
The statement follows directly from the triangular monomial action of \eqref{irregular triple operator}.

The associated Schr\"odinger geometry is controlled by
\begin{equation}\label{irregular triple A}
 A(z)=1+\lambda z^p+\mu z^r,
 \qquad X(z)=z^2A(z),
\end{equation}
and the Liouville coordinate
\begin{equation}\label{irregular triple coordinate}
 x=\int^z\frac{dt}{t\sqrt{1+\lambda t^p+\mu t^r}}.
\end{equation}
If $A$ is square-free of degree $d=\max\{p,r\}$, the curve $w^2=A(z)$ has genus $\lfloor(d-1)/2\rfloor$.  Thus the gap pattern already distinguishes elementary ($d\le2$), elliptic ($d=3,4$) and higher genus coordinate transformations.  The first nonuniform pattern $\{0,1,3\}$ reproduces the known codimension-one rational extension of the generalized P\"oschl--Teller system \cite{gom07,quesne08,bagchi09}. Its explicit transformation is given in Appendix~\ref{supp indecomposable appendix}.

As another example, consider
\[
 \mathcal F=\operatorname{span}\{1,z,z^4\},
\]
for which
\begin{equation}\label{irregular 014 operator}
 T=\mathcal E(\mathcal E+\eta)+c_0
 +\lambda z(\mathcal E-1)(\mathcal E-4)
 +\mu z^3\mathcal E(\mathcal E-4).
\end{equation}
For $\eta\ne-1,-4,-5$ the three algebraic states are
\begin{align}
 c_{0,2}&=-4(\eta+4),&f_2&=z^4,\notag\\
 c_{0,1}&=-(\eta+1),&f_1&=z+\frac{\mu}{\eta+5}z^4,\notag\\
 c_{0,0}&=0,&f_0&=1-\frac{4\lambda}{\eta+1}z
 -\frac{3\lambda\mu}{(\eta+1)(\eta+4)}z^4.
 \label{irregular 014 eigenpairs}
\end{align}
Now $A(z)=1+\lambda z+\mu z^3$, so the generic coordinate quadrature is elliptic.  The potential is conveniently kept in parametric form,
\begin{equation}\label{irregular 014 potential}
 V(z)=\frac{
 4\eta^2-(48\eta+108)\lambda z+35\lambda^2z^2
 -(56\eta+132)\mu z^3+90\lambda\mu z^4+55\mu^2z^6
 }{16(1+\lambda z+\mu z^3)},
\end{equation}
with $z=z(x)$ determined by \eqref{irregular triple coordinate}.  The corresponding gauge derivative is
\begin{equation}\label{irregular 014 gauge}
 h(z)=\frac{-2\eta+11\lambda z+11\mu z^3}
 {4z(1+\lambda z+\mu z^3)}.
\end{equation}

A real square-integrable algebraic state is obtained, for example, from
\begin{equation}\label{irregular 014 physical parameters}
 \eta=-\frac{15}{2},\qquad \lambda=\frac1{10},\qquad \mu=-1.
\end{equation}
Let $z_*>0$ be the positive root of $1+z/10-z^3=0$ and take $0<z<z_*$.  With the Liouville coordinate shifted so that $x\to-\infty$ at $z=0$ and $x\to0^-$ at $z=z_*$, the top state $f_2=z^4$ has energy $E=14$.  Its transformed wavefunction satisfies
\[
 \psi_2(x)=O(e^{x/4})\quad(x\to-\infty),\qquad
 \psi_2(x)=O((-x)^\nu)\quad(x\to0^-),
\]
where
\[
 \nu=-\frac{2\eta+11}{2(3+2\lambda z_*)}>\frac12.
\]
It is therefore square integrable at both ends and has the regular endpoint behaviour.  Codimension-two exceptional systems and elliptic QES potentials are known from other constructions \cite{gom07,tan10x2}. The result here is the direct connection with the nonuniform three-state chain, together with the rigidity theorem excluding such nonuniform tridiagonal sectors in dimension four or higher.

\subsection{\texorpdfstring{The standard $sl(2)$ realization and degree reduction}{The standard sl(2) realization and degree reduction}}
To distinguish the upper degree bound from the representation parameter, put $K=k_M$ in this subsection. The standard generators are
\[
 J_+=-z^2D+Kz,\qquad J_0=zD-\frac K2,\qquad J_-=D.
\]
We use ``standard $sl(2)$ algebraic'' to mean a differential operator quadratic in these generators, in this coordinate and gauge. Its coefficients obey
\begin{equation}\label{standard sl2 constraints}
 b_3=-2(K-1)a_4,\quad c_2=K(K-1)a_4,\quad
 c_1=-K[(K-1)a_3+b_2],
\end{equation}
and $a_{r+2}=b_{r+1}=c_r=0$ for $r\geq3$ \cite{gonzalez1993normalizability,zh12}. For $K\geq2$, these are also the constraints obtained by preserving the full standard space $\mathcal L_K$: they follow from $e_1(K)=e_2(K)=e_2(K-1)=0$, while three zeros kill every higher grade quadratic coefficient. For $K=0,1$, operators annihilating the small space must be considered separately and preservation alone does not imply the stated degree bounds.

The sufficiency of these coefficient constraints can also be seen directly. With $I$ denoting the identity operator, define
\[
 \beta=b_2+\left(\frac{3K}{2}-1\right)a_3,\qquad
 \eta=\frac{K(K-2)}4a_2+\frac K2b_1+c_0.
\]
Then the required quadratic expression is
\begin{equation}\label{explicit standard sl2 reconstruction}
\begin{aligned}
 T={}&a_4J_+^2-a_3J_+J_0-\beta J_+
       +a_2J_0^2+[(K-1)a_2+b_1]J_0+\eta I\\
    &+a_1J_0J_-+\left(b_0+\frac K2a_1\right)J_-+a_0J_-^2.
\end{aligned}
\end{equation}
Expanding the differential operators gives precisely $X$, $Y$ and $Z$ with \eqref{standard sl2 constraints}. This identity holds for every $K$. The assumption $K\geq2$ is needed only to show that preserving the space of all polynomials of degree at most $K$ forces these coefficient constraints.

\begin{definition}
A space is admitted by the standard $sl(2)$ family here when it is tridiagonally admissible for an operator satisfying \eqref{standard sl2 constraints}, and its raising restriction is nonzero. Ordinary invariance alone is not the definition. We call the operator degree four preserving when $a_4\neq0$, and degree reduced when $a_4=0$.
\end{definition}
The two possible raising coefficients are
\[
 e_1(s)=(s-K)[(s+K-1)a_3+b_2],\qquad
 e_2(s)=(s-K)(s-K+1)a_4.
\]

\begin{proposition}\label{sl2 gap proposition}
Under this definition, a degree four preserving space has either all adjacent gaps equal to two, or all gaps equal to two except for a final gap of one. A degree reduced space with nonzero raising action has all gaps equal to one, or all gaps equal to one except for one gap of size at least two. In each case the lower boundary and lowering constraints must still be imposed.
\end{proposition}
\begin{proof}
If $a_4\neq0$, $e_2(s)$ is nonzero at every basis exponent $s<K-1$. The outgoing gap at each such exponent must therefore be two. At $s=K-1$, the only possible following exponent is $K$, so a final gap of one is allowed. A gap of size at least three is impossible because its source is below $K-1$. At each gap of two, $e_1$ must vanish. Two such distinct source exponents force $a_3=b_2=0$ and one source gives only the single relation $b_2=-(s+K-1)a_3$.

If $a_4=0$, only grade one remains. Every nonunit outgoing gap requires a zero of $e_1$ below $K$, and there is at most one such zero unless the raising operator is identically zero. This gives the two stated forms. Conversely, the forms listed admit precisely the raising constraints just described, provided the required nonzero raising restriction and the independent lowering conditions are retained.
\end{proof}

In particular, a two-dimensional space with one gap of two does not force both $a_3$ and $b_2$ to vanish. Also, when there are at least two gaps of two followed by a final gap of one, the final raising arrow vanishes because $a_3=b_2=0$. The proposition classifies admissible exponent forms, not necessarily connected raising graphs.

For a space of dimension $m$, the restricted operator has a characteristic polynomial of degree $m$. It has $m$ linearly independent eigenvectors only when it is diagonalizable. Symmetry in a specified positive inner product is one sufficient condition and it is not a consequence of the mere existence of an algebraic invariant space. Failure of \eqref{standard sl2 constraints} excludes only this prescribed standard form, not another gauge, coordinate change or algebraic realization.

\subsection{\texorpdfstring{The finite classification in $\mathcal L_6$}{The finite classification in L6}}\label{finite L6 classification subsection}

We now apply the general criteria to $\mathcal L_6$. The choice $N=6$ already allows several gaps, nontrivial graph decompositions and degree reduction, while every exponent set can still be enumerated exactly. The preceding definitions and gap restrictions do not depend on this choice.

We now fix the coefficient degree bounds $(5,4,3)$ and consider each of the $2^7-1=127$ nonempty subsets of $\{0,\ldots,6\}$. Each subset has a nonempty admissibility family, since diagonal operators always satisfy the action conditions. The classification below refers to the generic member of each such family, not to every specialization of its parameters.

\begin{proposition}\label{finite classification proposition}
The possible adjacent action graphs in this bounded problem have the following six types and counts:
\[
\begin{array}{c|l|r}
\text{Type}&\text{Description}&\text{Count}\\\hline
 I&\text{At least two vertices and both orientations on every edge}&27\\
 II&\text{Connected, both ladders nonzero, not strongly connected}&3\\
 III&\text{Connected, only the raising ladder nonzero}&23\\
 IV&\text{Disconnected, lowering ladder nonzero}&27\\
 V&\text{Disconnected, only the raising ladder nonzero}&22\\
 VI&\text{Both ladder restrictions zero}&25
\end{array}
\]
The generic maximal degrees of $X$ are $2,3,4,5$ for respectively $12,56,20,39$ exponent sets. Exactly $74$ of these coefficient families automatically satisfy the standard $sl(2)$ constraints with $K=k_M$.
\end{proposition}
\begin{proof}
For each grade form the constraint matrix whose rows are the evaluations of its action polynomial at the forbidden set exponents. Its nullspace is exactly the allowed coefficient space by Proposition~\ref{coefficient criterion}. An edge is included in the generic graph exactly when its coefficient is nonzero for at least one allowed choice of parameters. Appendix~\ref{bounded enumeration appendix} lists the corresponding constraints and the complete finite table. The resulting classification is obtained by exact rational linear algebra for all $127$ cases. Classifying the resulting edge lists gives the six counts. Checking which leading coefficient coordinate is nonzero on the nullspace gives the degree counts, and testing \eqref{standard sl2 constraints} on the same nullspaces gives $74=12+56+6$.
\end{proof}

\begin{remark}
    The large number of families with $\deg(X)=3$ reflects the allowed gap patterns rather than simply the number of free parameters. By the gap restriction in Appendix~\ref{Ordered gaps, including the endpoints} and Lemma~\ref{ladder operator coefficients lemma}, a generically nonzero positive grade $q$ requires all but at most one adjacent gap to be equal to $q$. Let $\mathcal{S}_q$ denote the exponent sets satisfying this condition. For the cases in $\mathcal{L}_6$,
    \[
        |\mathcal{S}_1|=98,\qquad |\mathcal{S}_2|=52,\qquad |\mathcal{S}_3|=39.
    \]
    These sets may overlap. For example, a monomial space with three basis elements with gap pattern (2,3) or (3,2) belongs to $\mathcal{S}_2$ and $\mathcal{S}_3$. Assigning each exponent set to its highest surviving positive grade gives the generic maximal degree counts
    \[
        12,\qquad 56,\qquad 20,\qquad 39
    \]
    for $\deg(X)=2,3,4,5$, respectively. Thus, the largest degree three class reflects the greater combinatorial abundance of the admissible gap patterns, rather than greater freedom in the parameters.

\end{remark}

All seven spaces spanned by a single monomial belong to type VI. The three type II exponent sets are $(0,1,4)$, $(0,2,3)$ and $(0,3,4)$. Proposition~\ref{graph module proposition} justifies their indecomposable module interpretation for the grading-extended algebra. Types III and V are kept separate to record the absence of the lowering restriction. Special parameter choices may delete additional arrows and are not additional entries in this generic count.

The $74$ in the proposition counts coefficient families satisfying the standard algebraic conditions, including zero raising cases. It is not the count of spaces satisfying the additional nonzero raising requirement in the preceding definition. Among the twenty generically quartic families, six satisfy those conditions automatically and fourteen do not. The highest degree coefficient can vanish on a proper parameter subspace, so these counts must not be interpreted as a partition of individual operators by exact degree for every specialization.

The six graph types are already distinguished by Proposition~\ref{finite classification proposition}.  Since the indecomposable cases are central to the present paper, we display only the three generic type II ladder graphs here. The remaining graph types, together with their graded component versions, are presented in Appendix~\ref{graph gallery appendix}.

\begin{figure}[H]
  \centering
  \begin{subfigure}{0.32\linewidth}
    \centering
    \includegraphics[width=\linewidth]{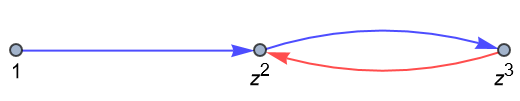}
    \caption{Ladder action graph in $\mathcal L_{6}^{(0,2,3)}$}
    \label{f 1z2z3_submodule}
  \end{subfigure}
  \hfill
  \begin{subfigure}{0.32\linewidth}
    \centering
    \includegraphics[width=\linewidth]{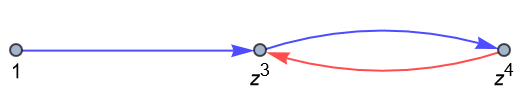}
    \caption{Ladder action graph in $\mathcal L_{6}^{(0,3,4)}$}
    \label{f 1z3z4_submodule}
  \end{subfigure}
    \hfill
  \begin{subfigure}{0.32\linewidth}
    \centering
    \includegraphics[width=\linewidth]{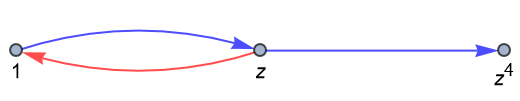}
    \caption{Ladder action graph in $\mathcal L_{6}^{(0,1,4)}$}
    \label{f 1zz4_submodule}
  \end{subfigure}
  \caption{Submodule-type action graphs of the ladder operators}
  \label{fig Indecomposable}
\end{figure}

The three examples above show the bounded counterparts of the nonsplit structures studied in Sections~\ref{two sector indecomposable subsection} and~\ref{nonuniform indecomposable subsection}.  The remaining graph types are used only for the finite counts and do not require separate figures in the main article.

\section{Fuchsian differential equations}

We next relate several admissible monomial spaces to standard Fuchsian equations. The starting point remains the polynomial ODE and its graded action. The Heun or higher Fuchsian form is identified after the admissibility conditions have been imposed. The action graph then supplies representation information in addition to the location and number of singularities.

We illustrate Heun and higher Fuchsian equations arising from three admissible spaces. These are examples, not a one-to-one correspondence between graph type and singularity structure. The symbols $d,e,g,h,k$ in this section are residues, unrelated to similarly named quantities elsewhere.

For $X$ of exact degree $n$ with simple roots and $\deg Y\leq n-1$, $\deg Z\leq n-2$, the normalized equation $f''+(Y/X)f'+(Z/X)f=0$ has at most $n$ finite regular singularities and a regular singularity or ordinary point at infinity. Indeed, its finite poles are at most simple, while $Y/X=O(z^{-1})$ and $Z/X=O(z^{-2})$ at infinity. At a simple root $r$ of $X$, the residue of $Y/X$ is $Y(r)/X'(r)$. All statements below about the number of singularities are made on the parameter domain where the indicated roots are pairwise distinct and the singularities are not removable. All denominators in the displayed eigenpairs must be nonzero. Eigenvalue collisions are handled by the finite kernel problem rather than by counting repeated formulas.

\subsection{Heun equation}
For the standard Heun and higher Fuchsian equations we use the conventions of \cite{ron95,sla00,de21,ish19a,ish19b}. Their relation with algebraic tridiagonalization has also been studied in \cite{gru17,cr20,cr23}. The present examples concern preservation in the prescribed monomial basis.

The space $\operatorname{span}\{1,z,z^5\}$ has a generic direct-sum action graph. Its coefficient constraints give

\begin{equation}\label{ODE 1zz5}
    (a_3 z^3+a_2 z^2+a_1 z)\frac{d^2f}{dz^2}+(-5 a_3 z^2-4 a_1+b_1 z)\frac{df}{dz}+(5 a_3 z+c_0)f=0.
\end{equation}

Impose $a_1=-a_2-a_3$ and assume $a_3\neq0$, $a_2+a_3\neq0$ and $a_2+2a_3\neq0$. The three finite roots are then distinct and equal to

\[
    z=0,\quad z=1,\quad z=z_1.
\]
The fourth singularity is at $z=\infty$. The normalized equation is
\begin{equation}
    \frac{d^2f}{dz^2}+\left(\frac{d}{z}+\frac{e}{z-1}+\frac{h}{z-z_1}\right)\frac{df}{dz}+\left(\frac{5 a_3 z+c_0}{a_3z(z-1)(z-z_1)}\right)f=0,
\end{equation}
where
\begin{equation}
    \begin{split}
        d=-4,\quad e=\frac{4 a_2-a_3+b_1}{a_2+2 a_3},\quad h=-\frac{5 a_2+a_3+b_1}{a_2+2 a_3},\quad z_1=-\frac{a_2}{a_3}-1.
    \end{split}
\end{equation}

The following three algebraic eigenpairs give polynomial solutions for the indicated, generally different, values of $c_0$. They are not three linearly independent solutions of one fixed second-order equation.

\begin{equation}
    \begin{split}
        f_1=z^5,\qquad c_0=-5 \left(4 a_2+b_1\right),
    \end{split}
\end{equation}
\begin{equation}
    \begin{split}
        f_{2,3}=z-\frac{b_1\pm \sqrt{80 a_3^2+80 a_2 a_3+b_1^2}}{10 a_3},\qquad c_0=\frac{1}{2} \left[-b_1\pm \sqrt{80 a_3 \left(a_2+a_3\right)+b_1^2}\right].
    \end{split}
\end{equation}

The solution $f_1$ is supported on the invariant monomial line $\operatorname{span}\{z^5\}$, while $f_2,f_3$ belong to $\operatorname{span}\{1,z\}$. This is consistent with the direct-sum graph. When the discriminant under the square root vanishes, the two displayed lower sector eigenvectors may coincide, and their geometric multiplicity must be checked separately.

\subsection{Generalized Heun equation}

The space $\operatorname{span}\{1,z^2,z^3\}$ has a generic type II graph. Its ODE is

\begin{equation}\label{Schrodinger form ODE}
    (a_4 z^4+a_3 z^3+a_2 z^2+a_1 z)\frac{d^2f}{dz^2}+(-4 a_4 z^3-2 a_3 z^2-a_1+b_1 z)\frac{df}{dz}+(6 a_4 z^2+c_0)f=0.
\end{equation}

Impose $a_3=-(a_1+a_2+a_4)$, with $a_1a_4\neq0$, $(a_1+a_2)^2+4a_1a_4\neq0$ and $2a_1+a_2-a_4\neq0$. These conditions make the four finite roots below pairwise distinct. For the displayed monic eigenvectors, also assume $a_1+a_2+a_4\neq0$. The equation has finite singularities at

\[
    z=0,\quad z=1,\quad z=z_1,\quad z=z_2.
\]
The fifth singularity is at $z=\infty$. The normalized equation is
\begin{equation}
    \frac{d^2f}{dz^2}+\left(\frac{d}{z}+\frac{e}{z-1}+\frac{g}{z-z_1}+\frac{h}{z-z_2}\right)\frac{df}{dz}+\left(\frac{6 a_4 z^2+c_0}{a_4z(z-1)(z-z_1)(z-z_2)}\right)f=0.
\end{equation}

Put $\eta=\sqrt{(a_1+a_2)^2+4a_1a_4}$. Then
\begin{equation}
\begin{split}
        &z_1=\frac{a_1+a_2-\eta}{2 a_4},\qquad z_2=\frac{a_1+a_2+\eta}{2 a_4},\\
        &d=-1,\qquad e=-\frac{a_1+2 a_2-2 a_4+b_1}{2 a_1+a_2-a_4},\\
        &g=\frac{1}{2 \left(2 a_1+a_2-a_4\right) \eta}\bigg[\eta b_1+\left(a_1+a_2\right) \left(3 \left(a_1+a_2\right)+b_1\right)\\&+a_4 \left(3 a_1-3 a_2-2 b_1\right)-5 \eta a_1-a_2 \eta+\eta a_4\bigg],\\
        &h=\frac{1}{2 \left(2 a_1+a_2-a_4\right) \eta}\bigg[\eta b_1-\left(a_1+a_2\right) \left(3 \left(a_1+a_2\right)+b_1\right)\\&+a_4 \left(-3 a_1+3 a_2+2 b_1\right)-5 \eta a_1-a_2 \eta+\eta a_4\bigg].
        \end{split}
\end{equation}

The polynomial eigenpairs, with their corresponding values of $c_0$, are as follows.

\begin{equation}
    \begin{split}
        f_1=z^3-\frac{3 \left(2 a_2+b_1\right)}{2 \left(a_1+a_2+a_4\right)}z^2+\frac{\left(a_2+b_1\right) \left(2 a_2+b_1\right)}{2 a_4 \left(a_1+a_2+a_4\right)}-\frac{a_1}{2 a_4},\quad c_0=0,
    \end{split}
\end{equation}
\begin{equation}
    \begin{split}
        f_{2,3}=z^3-\frac{4 a_2+b_1\pm\sqrt{8 a_2 b_1+24 a_1^2+24 a_2 a_1+24 a_4 a_1+16 a_2^2+b_1^2}}{4 \left(a_1+a_2+a_4\right)}z^2,\\
        c_0=\frac{1}{2} \left[\pm\sqrt{\left(4 a_2+b_1\right){}^2+24 a_1^2+24 \left(a_2+a_4\right) a_1}-8 a_2-5 b_1\right].
    \end{split}
\end{equation}

The subspace $\operatorname{span}\{z^2,z^3\}$ is invariant and contains $f_2,f_3$. Generically, the monomial line $\operatorname{span}\{1\}$ is not invariant because the raising arrow connects $1$ to $z^2$. Generically, the eigenvector $f_1$ involves all three monomials. This distinction concerns invariance under the grading-extended algebra. The space spanned by a single eigenvector of $T$ need not be preserved by each generator of the algebra.

\subsection{Second-order Fuchsian equation with six singularities}

The space $\operatorname{span}\{1,z^6\}$ has vanishing ladder restrictions, so its two monomial lines are invariant. The associated ODE is

\begin{equation}\label{ODE 1z6}
    (a_5 z^5+a_4 z^4+a_3 z^3+a_2 z^2+a_1 z)\frac{d^2f}{dz^2}+(-5 a_5 z^4-5 a_4 z^3-5 a_3 z^2-5 a_1+b_1 z)\frac{df}{dz}+c_0 f=0.
\end{equation}
Imposing the parameter constraints $a_4=-\frac{a_2 \left(a_2^2-4 a_1 a_3\right)}{8 a_1^2},\quad a_5=-\frac{\left(2 a_1+a_2\right) \left(4 a_1^2+2 \left(a_2+2 a_3\right) a_1-a_2^2\right)}{8 a_1^2}$, we can write \eqref{ODE 1z6} as a Fuchsian equation with five finite singularities at
\[
    z=0,\quad z=1,\quad z=z_1,\quad z=z_2,\quad z=z_3.
\]
There is also, generically, a sixth singularity at $z=\infty$. We assume $a_1a_5\neq0$, that every denominator below is nonzero and that the five displayed finite roots are pairwise distinct. These are additional nondegeneracy assumptions, not consequences of the coefficient parametrization. The normalized equation is
\begin{equation}
    \frac{d^2f}{dz^2}+\left(\frac{d}{z}+\frac{e}{z-1}+\frac{g}{z-z_1}+\frac{h}{z-z_2}+\frac{k}{z-z_3}\right)\frac{df}{dz}+\left(\frac{c_0}{a_5z(z-1)(z-z_1)(z-z_2)(z-z_3)}\right)f=0,
\end{equation}
where
\begin{equation}
    \begin{split}
        &z_1=-\frac{2 a_1}{2 a_1+a_2},\qquad z_2=\frac{-a_1 a_2-\sqrt{5 a_2^2 a_1^2-16 a_1^4-8 a_2 a_1^3-16 a_3 a_1^3}}{4 a_1^2+2 a_2 a_1+4 a_3 a_1-a_2^2},\\
        &z_3=\frac{-a_1 a_2+\sqrt{5 a_2^2 a_1^2-16 a_1^4-8 a_2 a_1^3-16 a_3 a_1^3}}{4 a_1^2+2 a_2 a_1+4 a_3 a_1-a_2^2},\\
        &d=-5,\\
        &e=-\frac{8 a_1^2 \left(5 a_2+b_1\right)}{\left(4 a_1+a_2\right) \left(8 a_1^2+4 \left(a_2+a_3\right) a_1-a_2^2\right)},\\
        &g=\frac{2 \left(2 a_1+a_2\right){}^2 \left(5 a_2+b_1\right)}{\left(4 a_1+a_2\right) \left(8 a_1^2+4 \left(a_2+a_3\right) a_1-a_2^2\right)},\\
        &h=-\frac{\left(8 a_1^3+4 \left(a_2+2 a_3\right) a_1^2-3 a_2^2 a_1+\sqrt{-a_1^2 \left(16 a_1^2+8 \left(a_2+2 a_3\right) a_1-5 a_2^2\right)} a_2\right) \left(5 a_2+b_1\right)}{\left(8 a_1^2+4 \left(a_2+a_3\right) a_1-a_2^2\right) \sqrt{-a_1^2 \left(16 a_1^2+8 \left(a_2+2 a_3\right) a_1-5 a_2^2\right)}},\\
        &k=\frac{\left(8 a_1^3+4 \left(a_2+2 a_3\right) a_1^2-3 a_2^2 a_1-a_2 \sqrt{-a_1^2 \left(16 a_1^2+8 \left(a_2+2 a_3\right) a_1-5 a_2^2\right)}\right) \left(5 a_2+b_1\right)}{\left(8 a_1^2+4 \left(a_2+a_3\right) a_1-a_2^2\right) \sqrt{-a_1^2 \left(16 a_1^2+8 \left(a_2+2 a_3\right) a_1-5 a_2^2\right)}}.
    \end{split}
\end{equation}

The two monomial eigenpairs are

\begin{equation}
    \begin{split}
        f_1=1,\qquad c_0=0,
    \end{split}
\end{equation}
\begin{equation}
    \begin{split}
        f_2=z^6,\qquad c_0=-6 \left(5 a_2+b_1\right).
    \end{split}
\end{equation}

The two eigenvectors lie in the invariant lines $\operatorname{span}\{1\}$ and $\operatorname{span}\{z^6\}$. Their $c_0$ values coincide only on the additional locus $5a_2+b_1=0$, where both are solutions of the same equation.

\section{Algebraic eigenpairs and Schr\"odinger realizations}

The finite monomial module gives algebraic eigenpairs, but a Schr\"odinger realization requires further analytic conditions. For each real specialization we therefore determine the coordinate range and measure and check normalizability and endpoint behaviour. This separates the algebraic QES statement from the conditions needed for a physical spectral problem.

\subsection{From finite matrices to spectral problems}
For each admissible exponent set, write $T=T_0+c_0I$ and let $M_0$ be the restriction of $T_0$. Polynomial eigenpairs are obtained from
\[
 \det(M_0+c_0I)=0,\qquad (M_0+c_0I)\mathbf v=0,\qquad \mathbf v\neq0.
\]
Repeated roots of the determinant give algebraic multiplicities, not necessarily the dimensions of the kernels. In particular, the zero vector is never an eigenvector. The examples below include nondiagonalizable restrictions after a discriminant specialization.

We organize the coefficient families by the generic maximal degree of $X$ and by whether $\operatorname{Disc}_z(X)$ vanishes identically on that family. A generically nonzero discriminant may still vanish after an additional specialization. Imposing its vanishing selects a subfamily with multiple roots. Repeated roots alone neither guarantee nor rule out an elementary inverse for the coordinate quadrature. For example, a quintic with only one double root can still leave an elliptic quadrature. The multiplicity pattern and the chosen weight must be analysed explicitly.

After a local transformation, physical interpretation requires a real potential, a specified interval, an energy-independent operator and a positive Hilbert space measure. We check the actual endpoint integrals and boundary behaviour. A plot or decay towards zero at infinity is not enough to show that a wavefunction is square integrable. At singular endpoints, vanishing alone is not enough: the local power and the corresponding integrability must also be checked. We therefore treat each displayed example on its natural real interval rather than apply a universal test at $0$ and $\pm\infty$.

\subsection{Degree and discriminant families for the bounds (5,4,3)}
The exact bounded enumeration gives
\[
\begin{array}{c|r|r|r}
 \text{Generic degree of }X&\text{Families}&\operatorname{Disc}_z(X)\equiv0&
 \operatorname{Disc}_z(X)\not\equiv0\\\hline
 2&12&12&0\\3&56&15&41\\4&20&14&6\\5&39&18&21
\end{array}
\]
The coefficient constraints are separated by grade, so the surviving coefficients of $X$ are independent. Its discriminant is identically zero precisely when the permitted support forces a multiple root at zero. Otherwise the family contains a polynomial with no repeated roots, and the discriminant is generically nonzero. The labels used below refer to these original families, even when a later specialization sets their discriminant to zero.

We illustrate the degree three, degree four and degree five classes. This is not an exhaustive classification of physical parameter ranges within the $127$ coefficient families. In particular, no count of all physically admissible families is inferred from the generic algebraic counts. All polynomial eigenvectors below are stated on their nonvanishing denominator domains and at collisions or excluded parameter values the matrix kernel must be used to determine the remaining solutions.

\subsection{Explicit ordinary and weighted realizations}

The following five parameter choices give eight displayed nonzero states. The wavefunctions are shown without fixing an overall normalization. The wavefunction plots in Figures~\ref{fig degX=3}--\ref{fig degX=5} display the unnormalized squared magnitudes \(|\psi(x)|^2\), rather than the wavefunctions themselves. We may multiply each wavefunction by a constant phase factor without changing its norm or the equation it satisfies. The singular examples are defined on $x>0$, and their plots also show the mirror image on $x<0$. The regular quartic example is defined on $\mathbb R$. The coordinate maps and endpoint analysis below specify these domains.

\subsubsection{\texorpdfstring{Cases with $\deg X=3$}{Cases with deg X = 3}}

The ODE is
\[
    (a_3 z^3+a_2 z^2+a_1 z)\frac{d^2f}{dz^2}+(-5 a_3 z^2-a_1+b_1 z)\frac{df}{dz}+c_0f=0.
\]

The admissible space is $\operatorname{span}\{1,z^2,z^3,z^4,z^5,z^6\}$. This degree three family satisfies the standard $sl(2)$ coefficient conditions. An explicit subfamily is specified below.

The following parameter relations impose the multiple-root specialization and the spectral collision:

\[
    a_1=\frac{a_2^2}{4 a_3},\qquad b_1=-3 a_2.
\]
The polynomial solutions and the corresponding $c_0$ are
    \begin{equation}
        \begin{split}
            f_1=z^6+\frac{12 a_2}{5 a_3} z^5+\frac{9 a_2^2 }{4 a_3^2}z^4+\frac{a_2^3}{a_3^3}z^3+\frac{3 a_2^4 }{16 a_3^4}z^2,\qquad f_2=1, \qquad c_0=0,
        \end{split}
    \end{equation}
    \begin{equation}
        \begin{split}
            f_3=z^6+\frac{2 a_2}{a_3}z^5+\frac{3 a_2^2}{2 a_3^2}z^4+\frac{a_2^3}{2 a_3^3} z^3+\frac{a_2^4}{16 a_3^4} z^2,\qquad c_0=-2 a_2,
        \end{split}
    \end{equation}
    \begin{equation}
        \begin{split}
            f_4=z^6+\frac{9 a_2}{5 a_3} z^5+\frac{6 a_2^2 }{5 a_3^2}z^4+\frac{7 a_2^3 }{20 a_3^3}z^3+\frac{3 a_2^4 }{80 a_3^4}z^2,\qquad c_0=-3 a_2.
        \end{split}
    \end{equation}

For $a_2a_3\neq0$, the determinant is $c_0^2(c_0+2a_2)^2(c_0+3a_2)^2$, and the kernel dimensions are $2,1,1$ at $c_0=0,-2a_2,-3a_2$, respectively. Thus there are four independent polynomial eigenvectors, even though the determinant has degree six. The space decomposes into the monomial line $\operatorname{span}\{1\}$ and the five-dimensional sector $\operatorname{span}\{z^2,z^3,z^4,z^5,z^6\}$.

For the transformed example set $a_2=a_3=1$, hence $a_1=1/4$ and $b_1=-3$, and take $\rho=1$. Put $u=\tanh(x/(2\sqrt2))$, $z=-u^2/2$, and $\sigma=-1$. The nonzero eigenvectors $f_4$ and $f_3$ give, up to constant factors,

\begin{equation}\label{degX=3 wavefunctions}
 \psi_1=u^{5/2}(1-u^2)^{1/2}(5u^2-3),\quad E_1=3,\qquad
 \psi_2=u^{5/2}(1-u^2)^{3/2},\quad E_2=2.
\end{equation}

The Schr\"odinger potential is
\begin{equation}
    \begin{split}
        V=\frac{1}{16} \left[25 \cosh \left(\sqrt{2} x\right)-128 \cosh \left(\frac{x}{\sqrt{2}}\right)+133\right]\text{csch}^2\left(\frac{x}{\sqrt{2}}\right).
    \end{split}
\end{equation}

\begin{figure}[H]
  \centering
  \begin{subfigure}{0.32\linewidth}
    \centering
    \includegraphics[width=\linewidth]{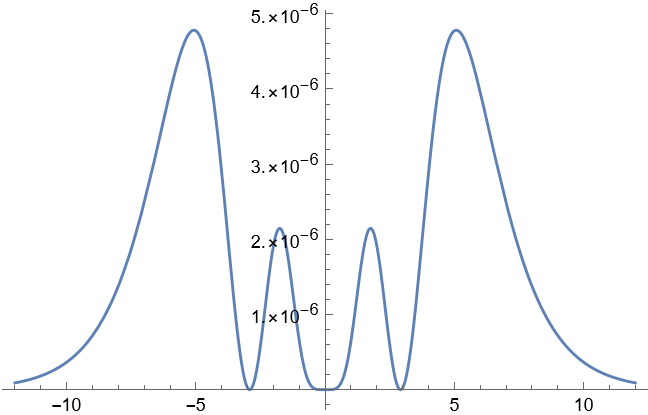}
    \caption{The physical state $|\psi_1|^2$}
    \label{f degX=3_w1}
  \end{subfigure}
  \hfill
  \begin{subfigure}{0.32\linewidth}
    \centering
    \includegraphics[width=\linewidth]{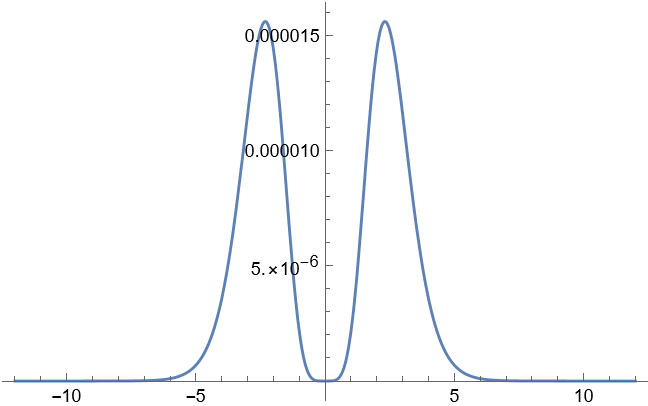}
    \caption{The physical state $|\psi_2|^2$}
    \label{f degX=3_w2}
  \end{subfigure}
   \hfill
  \begin{subfigure}{0.32\linewidth}
    \centering
    \includegraphics[width=\linewidth]{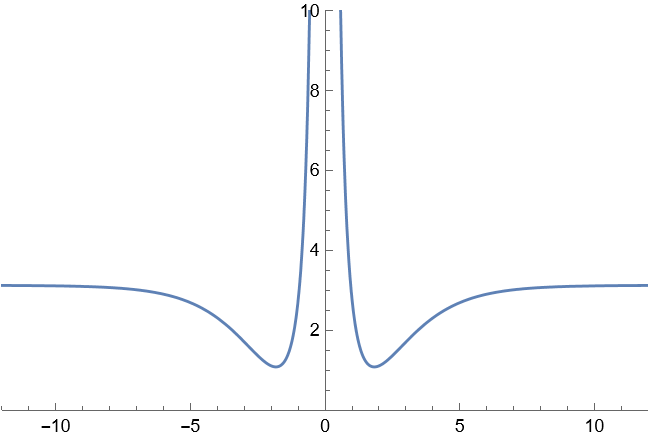}
    \caption{The Schr\"odinger potential $V$}
    \label{f degX=3_p}
  \end{subfigure}
  \caption{Wavefunctions and potential in the Schr\"odinger setting for $\deg X=3$.}
  \label{fig degX=3}
\end{figure}

Figure~\ref{fig degX=3} displays $|\psi_1|^2$, $|\psi_2|^2$, and the corresponding potential. The wavefunctions in (\ref{degX=3 wavefunctions}) both behave as a nonzero constant times $x^{5/2}$ at the origin, so both first derivatives tend to zero there. Their square integrability and the singular endpoint realization are proved below.

\subsubsection{\texorpdfstring{Cases with $\deg X=4$}{Cases with deg X = 4}}

We give two quartic examples, one from a family with identically zero discriminant and one from a generically square-free family followed by a multiple-root specialization.

The ODE is
\[
    (a_4 z^4+a_2 z^2)\frac{d^2f}{dz^2}+(b_3 z^3+b_1 z)\frac{df}{dz}+[c_0-6 z^2 \left(5 a_4+b_3\right)]f=0.
\]

The admissible space is $\operatorname{span}\{z^2,z^4,z^6\}$. Generically this family does not satisfy the standard $sl(2)$ coefficient conditions with $K=6$. Those conditions additionally require

\[
    b_3=-10a_4.
\]
The polynomial solutions and corresponding values of $c_0$ are
\begin{equation}
    \begin{split}
        f_1=z^6+\frac{2 \left(7 a_2+b_1\right)}{9 a_4+b_3}z^4+\frac{\left(5 a_2+b_1\right) \left(7 a_2+b_1\right)}{\left(7 a_4+b_3\right) \left(9 a_4+b_3\right)}z^2,\qquad c_0=-2 \left(a_2+b_1\right),
    \end{split}
\end{equation}
\begin{equation}
    \begin{split}
        f_2=z^6+\frac{9 a_2+b_1}{9 a_4+b_3}z^4 ,\qquad c_0=-4 \left(3 a_2+b_1\right),
    \end{split}
\end{equation}
\begin{equation}
    \begin{split}
        f_3=z^6,\qquad c_0=-6 \left(5 a_2+b_1\right).
    \end{split}
\end{equation}

For generic parameters away from denominator zeros and eigenvalue collisions, the three displayed eigenvectors are independent. The raising-only graph gives the nested invariant subspaces $\operatorname{span}\{z^6\}\subset\operatorname{span}\{z^4,z^6\}\subset\operatorname{span}\{z^2,z^4,z^6\}$. These nested subspaces do not form a direct-sum decomposition.

For the displayed realization set $a_2=a_4=b_1=b_3=1$. The additional $sl(2)$ specialization is not imposed. Take $\rho=1$, $u=\tanh x$, $z=i\,\operatorname{sech}x$ and $\sigma=1$. The eigenvectors $f_1,f_2$ yield the real profiles

\begin{equation}\label{degX=4 wavefunctions}
 \psi_1=u^{3/2}(1-u^2)\left(\frac25-u^2\right),\quad E_1=-4,\qquad
 \psi_2=u^{3/2}(1-u^2)^2,\quad E_2=-16.
\end{equation}

The Schr\"odinger potential is
\begin{equation}
    \begin{split}
        V=-\frac{1}{4} [70 \cosh (2 x)-73] \text{csch}^2(x) \text{sech}^2(x).
    \end{split}
\end{equation}

\begin{figure}[H]
  \centering
  \begin{subfigure}{0.32\linewidth}
    \centering
    \includegraphics[width=\linewidth]{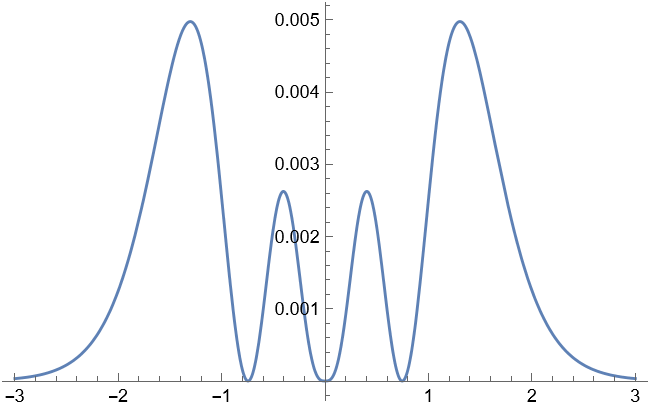}
    \caption{The physical state $|\psi_1|^2$}
    \label{f degX=4_w1_0}
  \end{subfigure}
  \hfill
  \begin{subfigure}{0.32\linewidth}
    \centering
    \includegraphics[width=\linewidth]{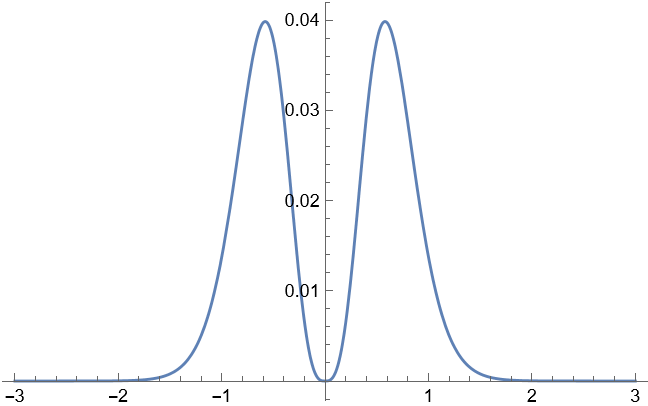}
    \caption{The physical state $|\psi_2|^2$}
    \label{f degX=4_w2_0}
  \end{subfigure}
   \hfill
  \begin{subfigure}{0.32\linewidth}
    \centering
    \includegraphics[width=\linewidth]{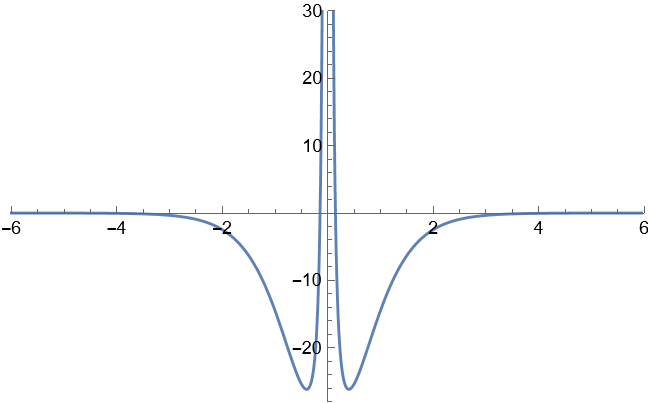}
    \caption{The Schr\"odinger potential $V$}
    \label{f degX=4_p_0}
  \end{subfigure}
  \caption{Wavefunctions and potential in the Schr\"odinger setting on the $\Delta_X=0$ branch.}
  \label{fig degX=4_0}
\end{figure}

Figure~\ref{fig degX=4_0} displays $|\psi_1|^2$, $|\psi_2|^2$, and the corresponding potential. Both wavefunctions in \eqref{degX=4 wavefunctions} are $O(x^{3/2})$ near zero, and their first derivatives tend to zero. The finite endpoint behaviour is therefore not a cusp discontinuity of the first derivative.

The ODE is
\[
    (a_4 z^4+a_2 z^2+a_0)\frac{d^2f}{dz^2}+(b_1 z-4 a_4 z^3)\frac{df}{dz}+c_0f=0.
\]

The admissible space is $\operatorname{span}\{1,z,z^3,z^5\}$. This family does not generically satisfy the standard $sl(2)$ conditions with $K=5$. Within the stated family those conditions require

\[
    a_4=0.
\]

This reduces $X=a_2z^2+a_0$ to degree at most two. The following quartic example instead keeps $a_4\neq0$.

The multiple-root and spectral specializations are

\[
    b_1=-2a_2, \qquad a_0=\frac{a_2^2}{4 a_4}.
\]
For these parameter values, some roots of $X(z)$ coincide. The polynomial solutions and their corresponding values of $c_0$ are
\begin{equation}
    \begin{split}
        f_1=z^5+\frac{5 a_2}{3 a_4} z^3+\frac{5 a_2^2}{4 a_4^2} z,\qquad c_0=0,
    \end{split}
\end{equation}
\begin{equation}
    \begin{split}
        f_2=1,\qquad c_0=0,
    \end{split}
\end{equation}
\begin{equation}
\begin{split}
        &f_3=z^5+\frac{a_2}{a_4} z^3+\frac{a_2^2}{4 a_4^2}z,\qquad c_0=-4 a_2.
\end{split}
\end{equation}

The determinant is $c_0^2(c_0+4a_2)^2$. For $a_2a_4\neq0$, its two kernel dimensions are $2$ and $1$, so only three independent polynomial eigenvectors are present.

The space is $\operatorname{span}\{1\}\oplus\operatorname{span}\{z,z^3,z^5\}$. The zero energy eigenvectors occur in these two sectors, while the nonzero $c_0$ eigenvector lies in the odd sector.

Set $a_2=a_4=1$, so $a_0=1/4$ and $b_1=-2$, and take $\rho=1$. With $u=\tanh(x/\sqrt2)$, $z=iu/\sqrt2$ and $\sigma=-1$, the polynomial $f_3$ gives the real physical profile:

\begin{equation}
 \psi=u\sqrt{1-u^2},\qquad E=4,\qquad x\in\mathbb R.
\end{equation}

The Schr\"odinger potential is
\begin{equation}
    \begin{split}
        V=\frac{3}{2} \left[2 \tanh ^2\left(\frac{x}{\sqrt{2}}\right)+1\right].
    \end{split}
\end{equation}

\begin{figure}[H]
  \centering
  \begin{subfigure}{0.45\linewidth}
    \centering
    \includegraphics[width=\linewidth]{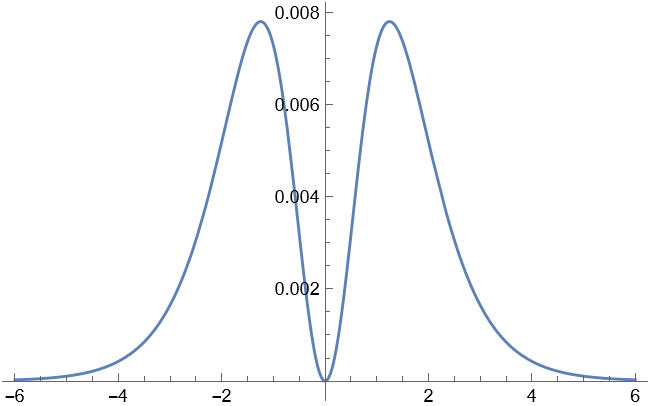}
    \caption{The physical state $|\psi|^2$}
    \label{f degX=4_w1_n0}
  \end{subfigure}
  \hfill
  \begin{subfigure}{0.45\linewidth}
    \centering
    \includegraphics[width=\linewidth]{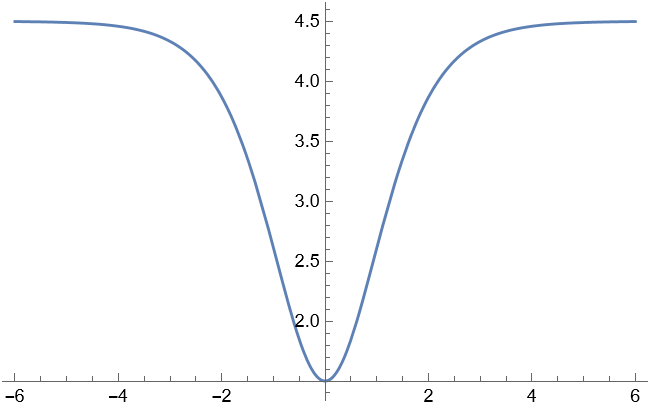}
    \caption{The Schr\"odinger potential $V$}
    \label{f degX=4_p_n0}
  \end{subfigure}
  \caption{The regular quartic realization after imposing a multiple-root condition within a family whose discriminant is generically nonzero.}
  \label{fig degX=4_n0}
\end{figure}

Figure~\ref{fig degX=4_n0} displays $|\psi|^2$ and the corresponding potential. The wavefunction $\psi$ and its first derivative are continuous at the origin.

\subsubsection{\texorpdfstring{Cases with $\deg X=5$}{Cases with deg X = 5}}

The next two examples have quintic leading coefficients. Their ODEs are not quadratic expressions in the stated standard $sl(2)$ generators in the same coordinate and gauge. This does not exclude a different algebraization after another transformation. One example is naturally weighted and the other gives an ordinary Schr\"odinger operator.

The ODE of the first case is
\[
    (a_5 z^5+a_4 z^4+a_2 z^2)\frac{d^2f}{dz^2}+(-9 a_5 z^4-6 a_4 z^3+b_1 z)\frac{df}{dz}+(24 a_5 z^3+6 a_4 z^2+c_0)f=0.
\]

The space is $\operatorname{span}\{z,z^4,z^6\}$. To select an explicit multiple-root subfamily, impose

\[
    a_2=-\frac{4 a_4^3}{27 a_5^2}.
\]
The polynomial solutions and corresponding values of $c_0$ are
\begin{equation}
    \begin{split}
        f_1=z^6-\frac{5 \left(8 a_4^3-9 a_5^2 b_1\right)}{54 a_4 a_5^2} z^4-\frac{\left(243 a_5^4 b_1^2-360 a_5^2 a_4^3 b_1+128 a_4^6\right)}{1458 a_4 a_5^5}z,\qquad c_0=-b_1,
    \end{split}
\end{equation}
\begin{equation}
    \begin{split}
        f_2=z^6-\frac{4 a_4^3-3 a_5^2 b_1}{9 a_4 a_5^2}z^4,\qquad c_0=\frac{4 \left(4 a_4^3-9 a_5^2 b_1\right)}{9 a_5^2},
    \end{split}
\end{equation}
\begin{equation}
    \begin{split}
        f_3=z^6,\qquad c_0=\frac{2 \left(20 a_4^3-27 a_5^2 b_1\right)}{9 a_5^2}.
    \end{split}
\end{equation}

The raising action preserves subspaces contained in one another, rather than splitting the monomial space into three independent invariant subspaces. Set $a_4=a_5=b_1=1$, hence $a_2=-4/27$, and take $\rho(z)=z$. Put
\[
 C=\cosh\!\left(\sqrt{\frac23}\,x\right),\qquad
 z=\frac4{C+5}-\frac23,\qquad \sigma=1,\qquad x>0.
\]
The polynomials $f_2,f_3$ yield, up to nonzero constant factors,

\begin{equation}\label{degX=5 wavefunctions pho}
\begin{aligned}
 \psi_1&=(C-7)(C-1)^{3/8}(C+1)^{3/4}(C+5)^{-1/2}e^{-3(C+5)/16},
 &E_1&=-\frac{20}{9},\\
 \psi_2&=(C-1)^{19/8}(C+1)^{-1/4}(C+5)^{-1/2}e^{-3(C+5)/16},
 &E_2&=-\frac{14}{9}.
\end{aligned}
\end{equation}

With $C=\cosh\!\left(\sqrt{2/3}\,x\right)$ as above, the Schr\"odinger potential can be written as
\begin{equation}\label{weighted quintic potential C}
 V(C)=\frac{3C^2-68C+357}{128}
 +\frac{5}{C+5}+\frac{12}{(C+5)^2}
 -\frac{1}{4(C+1)}+\frac{319}{16(C-1)}.
\end{equation}
This form is equivalent to the expression obtained directly from the transformation and is more convenient for the endpoint analysis.

These profiles satisfy the weighted equation, not an ordinary Schr\"odinger equation with unit weight:

\[
    \rho\left(-\frac{d^2}{dx^2}+V\right)\psi=E\psi,\qquad \rho= \frac{4}{\cosh \left(\sqrt{2/3} x\right)+5}-\frac{2}{3}.
\]

\begin{figure}[H]
  \centering
  \begin{subfigure}{0.32\linewidth}
    \centering
    \includegraphics[width=\linewidth]{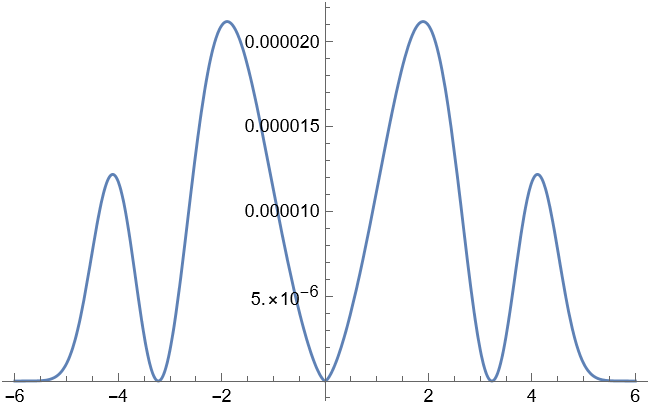}
    \caption{The physical state $|\psi_1|^2$}
    \label{f degX=5_w1_rho}
  \end{subfigure}
  \hfill
  \begin{subfigure}{0.32\linewidth}
    \centering
    \includegraphics[width=\linewidth]{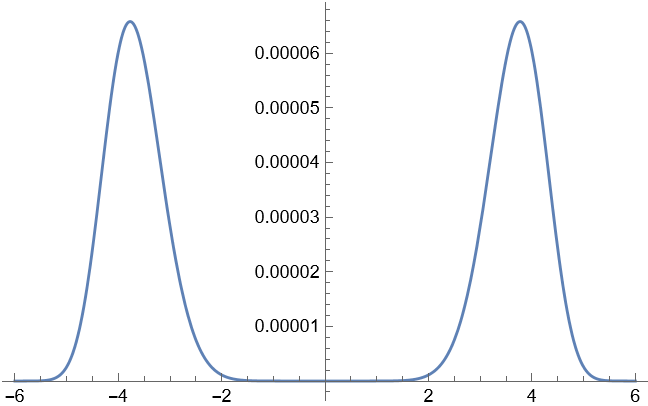}
    \caption{The physical state $|\psi_2|^2$}
    \label{f degX=5_w2_rho}
  \end{subfigure}
   \hfill
  \begin{subfigure}{0.32\linewidth}
    \centering
    \includegraphics[width=\linewidth]{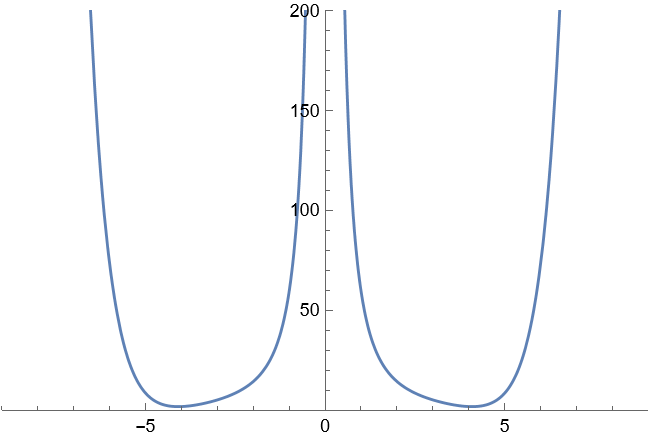}
    \caption{The Schr\"odinger potential $V$}
    \label{f degX=5_p_rho}
  \end{subfigure}
  \caption{Wavefunctions and potential in the weighted Schr\"odinger setting for $\deg X=5$.}
  \label{fig degX=5_rho}
\end{figure}

For $x>0$ the displayed weight is strictly negative. We therefore use the positive weight $w=-1/\rho$ and the equivalent Sturm--Liouville equation $(-d^2/dx^2+V)\psi=(-E)w\psi$. Figure~\ref{fig degX=5_rho} displays $|\psi_1|^2$, $|\psi_2|^2$, and the corresponding potential. The wavefunctions in \eqref{degX=5 wavefunctions pho} behave near the origin as $x^{3/4}$ and $x^{19/4}$, respectively: the first derivative of $\psi_1$ diverges, whereas that of $\psi_2$ tends to zero. Both functions are square integrable in the natural measure $w\,dx$.

The ODE of the second case is
\[
    (a_5 z^5+a_2 z^2)\frac{d^2f}{dz^2}+(b_4 z^4+b_1 z)\frac{df}{dz}+(c_0-6 z^3 \left(5 a_5+b_4\right))f=0.
\]

The admissible space is $\operatorname{span}\{1,z^3,z^6\}$. The polynomial solutions and their corresponding values of $c_0$ are

\begin{equation}
    f_1=z^6+\frac{2 \left(5 a_2+b_1\right)}{8 a_5+b_4} z^3+\frac{\left(2 a_2+b_1\right) \left(5 a_2+b_1\right)}{\left(5 a_5+b_4\right) \left(8 a_5+b_4\right)},\qquad c_0=0,
\end{equation}
\begin{equation}
    f_2=z^6+\frac{8 a_2+b_1}{8 a_5+b_4}z^3,\qquad c_0=-3 \left(2 a_2+b_1\right),
\end{equation}
\begin{equation}
    f_3=z^6,\qquad c_0=-6 \left(5 a_2+b_1\right).
\end{equation}

\begin{figure}[H]
  \centering
  \begin{subfigure}{0.45\linewidth}
    \centering
    \includegraphics[width=\linewidth]{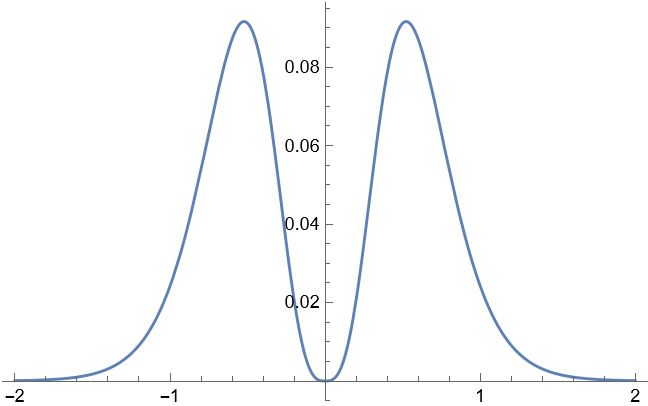}
    \caption{The physical state $|\psi|^2$}
    \label{f degX=5_w1}
  \end{subfigure}
  \hfill
  \begin{subfigure}{0.45\linewidth}
    \centering
    \includegraphics[width=\linewidth]{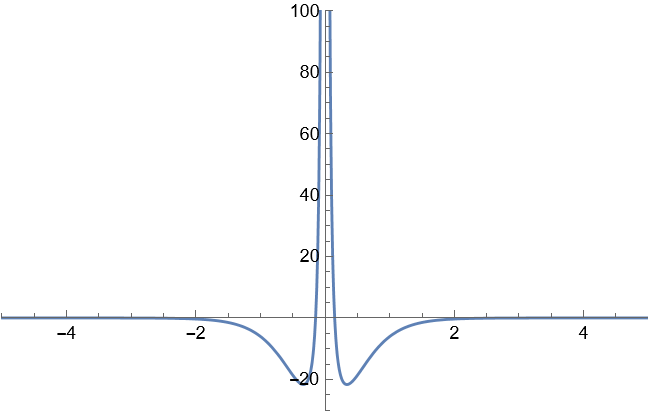}
    \caption{The Schr\"odinger potential $V$}
    \label{f degX=5_p}
  \end{subfigure}
  \caption{Wavefunction and potential in the ordinary Schr\"odinger setting for $\deg X=5$.}
  \label{fig degX=5}
\end{figure}

The graph is a raising chain with nested invariant coordinate subspaces. Set $a_2=a_5=b_1=b_4=1$ and $\rho=1$. Put $u=\tanh(3x/2)$, choose $z=e^{i\pi/3}\operatorname{sech}^{2/3}(3x/2)$, and take $\sigma=1$. The nonzero polynomial $f_2$ gives

\begin{equation}
 \psi=u^{3/2}(1-u^2),\qquad E=-9,\qquad x>0.
\end{equation}
The corresponding potential is
\begin{equation}\label{corrected quintic potential}
 V(x)=\frac{27}{16}\operatorname{csch}^2\!\left(\frac{3x}{2}\right)
       -\frac{567}{16}\operatorname{sech}^2\!\left(\frac{3x}{2}\right).
\end{equation}
Indeed, direct differentiation gives $V-\psi''/\psi=-9$. The same expression follows from \eqref{Transformation potential}. The profile is $O(x^{3/2})$ at the origin and its first derivative tends to zero. Figure~\ref{fig degX=5} displays $|\psi|^2$ and the corresponding potential.

\subsection{Normalizability and endpoint behaviour}
\begin{proposition}\label{displayed physical states}
The ordinary wavefunctions given above are square-integrable eigenfunctions of the stated real Schr\"odinger equations.  For the examples defined on $x>0$ with a singularity at $x=0$, these wavefunctions have the regular, square-integrable behaviour near the origin. The regular quartic profile is defined on $\mathbb R$.  In the weighted example the two displayed profiles are square integrable with respect to the positive measure $w(x)\,dx$, where $w=-1/\rho$.
\end{proposition}
\begin{proof}
For the ordinary Schr\"odinger examples on $x>0$, the leading inverse square terms at the origin are $15/(4x^2)$ in the cubic case and $3/(4x^2)$ in the singular quartic and ordinary quintic cases.  The corresponding wavefunctions behave respectively as $x^{5/2}$ and $x^{3/2}$. The companion local solutions behave as $x^{-3/2}$ and $x^{-1/2}$ and are not square integrable.  At infinity, these states decay exponentially, or faster than any exponential in the two-sector example above, so the boundary terms vanish.  The regular quartic profile is smooth at the origin and decays exponentially at both infinities.

For the weighted example, $w=-1/\rho\sim27/x^2$ at the origin, while $\psi_1=O(x^{3/4})$ and $\psi_2=O(x^{19/4})$.  Thus the weighted norm densities are $O(x^{-1/2})$ and $O(x^{15/2})$, both integrable.  At infinity $w$ tends to a positive constant and the common exponential factor in the two profiles gives rapid decay.  These endpoint estimates, together with direct substitution in the differential equations, establish the physical admissibility of the displayed states.  Further endpoint details are given in Appendix~\ref{supp indecomposable appendix}.
\end{proof}

A simple way to read the endpoint estimates is to note that $\psi(x)\sim x^\alpha$ has a finite ordinary norm near $0$ precisely when $\alpha>-1/2$. If the positive weight behaves as $w(x)\sim Cx^{-2}$, the weighted norm instead requires $\alpha>1/2$. This explains why the measure must be included in each test.

The proposition concerns the parameter choices shown in the figures.  It does not imply that every algebraic eigenvector in a finite invariant space is physical.  In particular, the finite algebraic matrices may have Jordan structure involving formal solutions that do not satisfy the square-integrability conditions of the Schr\"odinger problem.

\section{Polynomial algebra of the graded differential operators}\label{polynomial closure section}
The grading introduced in Section~2 also organizes the commutator algebra of the differential operators.  Write
\begin{equation}\label{Ar Euler form}
 A_r=z^rQ_r(\mathcal E),\qquad
 Q_r(\mathcal E)=a_{r+2}\mathcal E(\mathcal E-1)+b_{r+1}\mathcal E+c_r,
 \qquad \mathcal E=zD,
\end{equation}
with absent coefficients understood to be zero.  Since
\[
 \mathcal E z^r=z^r(\mathcal E+r),
\]
one has
\begin{equation}\label{general graded commutator}
 [A_r,A_s]=z^{r+s}H_{r,s}(\mathcal E),
\end{equation}
where
\begin{equation}\label{Hrs definition}
 H_{r,s}(\mathcal E)=Q_r(\mathcal E+s)Q_s(\mathcal E)
 -Q_s(\mathcal E+r)Q_r(\mathcal E).
\end{equation}
The fourth-order terms cancel, so $H_{r,s}$ has degree at most three.  Equations~\eqref{general graded commutator}--\eqref{Hrs definition} give a direct description of what closure means in the present setting: a commutator has the expected total grade $r+s$ and its coefficient is a cubic polynomial in the Euler operator. Here polynomial closure means an ordered polynomial expression for each pairwise commutator, using one fixed order of the original graded generators. This is a question about how the differential operators are expressed in the chosen generators, not merely about membership in their associative algebra. The latter is automatic for a commutator. The precise convention is given below.

Two simple consequences are worth noting.  First,
\begin{equation}\label{closure grading relation}
 [\mathcal E,A_r]=rA_r.
\end{equation}
Second, whenever $s=-r$, the power of $z$ in \eqref{general graded commutator} disappears and the commutator is automatically a cubic polynomial in $\mathcal E$.  For example,
\begin{align}\label{generic grade zero relation}
[A_2,A_{-2}]={}&-8a_0a_4\mathcal E^3
 +(12a_0a_4-6a_0b_3)\mathcal E^2\notag\\
&-(4a_0a_4+4a_0c_2)\mathcal E-2a_0c_2I.
\end{align}
This illustrates the nonlinear character of the commutator algebra without introducing any finite-dimensional representation.

\subsection{Two closure criteria: nested closure and full generator closure}\label{Two closure criteria}

Let $\mathcal{A}$ and $\mathcal{B}$ denote the unital associative algebras generated by the displayed graded operators.
\[
    \mathcal{B}=\operatorname{Alg}\langle A_2, A_1,A_{-1}, A_{-2}, \mathcal E \rangle,\qquad \mathcal{A}=\operatorname{Alg}\langle A_{n-2},A_{n-3},\ldots,A_1,A_{-1}, A_{-2}, \mathcal E\rangle,\qquad n\geq 4.
\]
By construction,
\[
    \mathcal{B} \subseteq \mathcal{A}.
\]
Fix an order $r_1\succ\cdots\succ r_m$ of the nonzero grades. On a generic coefficient family, let $\mathbb F$ be the field of rational functions of its independent parameters. An ordered polynomial expression is a finite sum
\[
 \sum_{\mathbf n} A_{r_1}^{n_1}\cdots A_{r_m}^{n_m}
 p_{\mathbf n}(\mathcal E),\qquad
 n_i\in\mathbb Z_{\ge0},\quad p_{\mathbf n}\in\mathbb F[\mathcal E].
\]
We impose no bound on the lengths of these products or on the degrees of the accompanying polynomials in $\mathcal E$. Denominators depending only on the coefficient parameters are allowed away from their zeros, but division by a nonconstant polynomial in $\mathcal E$ is not allowed. All identities in this definition are identities of the unrestricted differential operators, not identities obtained by using a finite space annihilator.

Full generator closure means that every pairwise commutator of the generators of $\mathcal A$ has such an expression in one common order. Nested closure additionally requires that commutators among the generators of $\mathcal B$ use only those generators, in the induced order. Thus nested closure implies full generator closure, but the converse need not hold.

\begin{proposition}[Generic nested polynomial closure]\label{generic closure proposition}
For generic coefficients in the unrestricted class with degree bounds $(n,n-1,n-2)$ and $n\geq 4$, the graded operators satisfy nested closure for any fixed ordering. They consequently satisfy full generator closure. The grade-zero commutators are polynomials of degree at most three in $\mathcal E$.
\end{proposition}
\begin{proof}
The proof is given in Appendix~\ref{Proof for the full coefficient class}.

\end{proof}
The generic statement must be distinguished from closure after the coefficients have been constrained to preserve a particular finite monomial space.  Some graded components may then disappear and additional identities may arise.

\subsection{\texorpdfstring{Global closure for the $127$ $\mathcal L_6$ families}{Global closure for the 127 L6 families}}

We now specialize the general framework of
Section~\ref{Two closure criteria} to $n=5$, corresponding to the coefficient degree bounds $(5,4,3)$, and consider the 127 nonempty monomial subspaces of $\mathcal L_6$. We distinguish the natural order from alternative orders. The natural order is
\[
    A_3 \succ A_2\succ A_1\succ A_{-1}\succ A_{-2}\succ \mathcal{E}.
\]
An alternative order is a different permutation of the nonzero graded generators, with $\mathcal E$ kept on the right. A family admits ordered polynomial closure when one common order works for all the required commutators. Generators that vanish identically on the admissible coefficient family are omitted, since their positions do not affect the expressions. These ordering choices concern the presentation, not a change in the differential operators.

\begin{theorem}[Global closure for the $\mathcal L_6$ families]\label{all 127 closure theorem}
For the $127$ nonempty exponent sets $K\subseteq\{0,\ldots,6\}$ and their generic admissible coefficient families, exactly $100$ satisfy nested closure and $111$ admit full generator closure under the ordered polynomial convention above. Thus $11$ satisfy full generator closure but not nested closure. The remaining $16$ admit no such global ordered polynomial presentation in the original graded generators, for any ordering.
\begin{table}[htbp]
\centering
\caption{Joint classification of global ordered
polynomial closure for the 127 admissible
$\mathcal L_6$ families.}
\label{tab:joint_closure}

\renewcommand{\arraystretch}{1.25}

\begin{tabular*}{0.95\linewidth}{
@{\extracolsep{\fill}} lcccc @{}
}
\toprule
& \multicolumn{3}{c}{Full generator closure} & \\
\cmidrule(lr){2-4}
Nested closure
& Natural
& Alternative only
& No global closure
& Total \\
\midrule
Natural order
& 81 & 0 & 0 & 81 \\
Alternative only
& 9 & 10 & 0 & 19 \\
No nested closure
& 10 & 1 & 16 & 27 \\
\midrule
\textbf{Total}
& \textbf{100} & \textbf{11}
& \textbf{16} & \textbf{127} \\
\bottomrule
\end{tabular*}
\end{table}
Nested closure implies full generator closure in the same ordering, but the converse does not hold. In particular, nine families require an alternative ordering for nested closure while already satisfying full generator closure in the natural order. Thus the two ordering classifications are related but not identical.

\end{theorem}

\begin{proof}
For each exponent set, solve the independent admissibility systems exactly and normalize the surviving action polynomials. The coefficient ideal criterion in Appendix~\ref{Ordered words and coefficient ideal} is then applied to each required commutator and each effective generator order. A successful test identifies finite ordered words and a greatest-common-divisor calculation that yields the required polynomial identity. A failed test identifies an integer value $u=\xi$ (not necessarily an exponent of $K$) at which every ordered word of the required grade vanishes, while the reversed two generator product does not. The latter statement is checked for all nonnegative word multiplicities, not up to a selected word length.

The resulting counts are $81+19=100$ for nested closure and $100+11=111$ for full generator closure. Every order is excluded for the remaining cases. The polynomial identities and integer obstruction checks for each family are given in the computational companion (see the Data availability statement). The alternative orders already listed in Tables~\ref{tab:alternative-sub} and~\ref{tab:alternative-full} satisfy the corresponding tests. Since the nested criterion includes the full criterion in the same order, the $100$ nested cases form a subset of the $111$ full generator cases.
\end{proof}

Although 100 families admit nested closure and 100 admit full generator closure in the natural order, these are not the same subsets of the 127 cases.

\subsection{Closure on the finite QES module}

The global statement follows by applying \eqref{general graded commutator} after the admissibility constraints have been imposed. The distribution of the $111$ and $16$ cases is given in Appendix~\ref{closure appendix}.  For the finite-space statement, let $\pi_K$ denote restriction to $\mathcal F_K$.  Since $\mathcal E$ has distinct eigenvalues on the monomial basis, polynomial interpolation produces the projectors onto the individual monomial lines.  An arrow $k_i\to k_j$ in the action graph then gives the matrix unit $e_{ji}$ after sandwiching the corresponding graded operator between these projectors.  Products give the matrix units associated with directed paths, and no other matrix entries can occur.  Hence
\begin{equation}\label{effective reachability algebra concise}
 \pi_K(\mathscr A_K)=\operatorname{span}\{e_{ji}:k_i\leadsto k_j\},
\end{equation}
where $\mathscr A_K$ is generated by the active graded operators and $\mathcal E$.

For example, the graph on $\operatorname{span}\{1,z,z^4\}$ has two vertices connected in both directions and a one-way link to the third. The resulting finite algebra has four matrix entries within the two-vertex sector, two along the one-way link, and one diagonal entry at the remaining vertex. It therefore has dimension seven, rather than nine. This illustrates why the finite algebra can close even when the global ordered-polynomial closure condition fails.

Equation~\eqref{effective reachability algebra concise} connects the polynomial algebra directly with the graph structure developed in Section~\ref{Gap based classification of ladder actions}.  A strongly connected component gives a full matrix block, while a one-way link between components gives a block-triangular algebra.  Thus irreducibility, indecomposability and finite algebraic closure are different aspects of the same graded action.  The distinction between global and finite closure is also transparent: on a finite module the Euler operator satisfies
\[
 \prod_{j=0}^{M}(\mathcal E-k_jI)=0,
\]
so additional reductions occur that are not identities of the unrestricted differential operators.

\begin{proposition}[Finite only closure]
For the $16$ generic admissible $\mathcal L_6$ families with no global ordered polynomial presentation in the original generators, restriction to the corresponding invariant monomial spaces nevertheless gives finite-dimensional matrix algebras with finite commutator presentations.
\end{proposition}
\begin{proof}
On the finite-dimensional invariant space
$\mathcal{F}_{K}=\operatorname{span}\{z^{k_0},\ldots,z^{k_M}\}$,
the Euler operator satisfies
\[
\prod_{j=0}^{M}(\mathcal{E}-k_jI)=0.
\]
The monomial projectors and the directed paths described above give a finite basis of matrix units for the associative image. Products and commutators therefore have finite expansions in that basis. The basis may include products of the original generators, as in the additional element $C=J_3J_1$ in Appendix~\ref{How to read the finite closure classification}. This finite matrix presentation uses the restricted action and its additional identities. It is distinct from an unrestricted ordered polynomial presentation in the original generator set.
\end{proof}

\section{Conclusion}

We have developed a grading method for second-order differential equations with polynomial coefficients of general degree bounds $(n,n-1,n-2)$. The Euler decomposition produces homogeneous differential operators directly from the ODE. Their positive, zero and negative grades define generalized ladder operators, and tridiagonal admissibility on an arbitrary finite monomial exponent set is equivalent to explicit linear conditions on the ODE coefficients. The method therefore determines the finite QES module and the corresponding matrix problem from the equation itself, without first choosing a standard $sl(2)$ realization.

The same construction gives more than the finite matrix problem. The action graph records the nonzero ladder transitions and determines reducible, decomposable and indecomposable module structure. The homogeneous operators provide generators for a polynomial algebra analysis, while local coordinate and gauge transformations connect the algebraic sector with ordinary or weighted Schr\"odinger equations. These parts of the construction answer different questions: finite-dimensional invariance, global differential operator closure, closure on the finite module, and physical admissibility are related but do not follow from one another automatically.

The gap analysis gives restrictions on the possible raising and lowering actions for general exponent sets without fixing an upper degree bound in advance. We then applied these results to the degree bounds $(5,4,3)$ on subspaces of $\mathcal L_6$. All $127$ nonempty exponent sets are admissible for some coefficient family, and their generic action graphs fall into six types. The same calculation identifies degree reductions and gives a direct comparison with the standard quadratic realization of $sl(2)$ in one variable. The Heun and higher Fuchsian equations and the ordinary and weighted Schr\"odinger systems show how the algebraic data obtained from the ODE can be carried through to explicit differential equations and spectral states.

The polynomial algebra analysis separates identities of the differential operators from relations that arise only after restriction to a finite QES module. For the $\mathcal L_6$ classification, $111$ generic admissible families close polynomially in the graded differential operators, while the remaining $16$ do not admit the same global reduction in this presentation. After restriction, every case generates a finite algebra determined directly by reachability in the action graph. Appendix~\ref{closure appendix} gives additional details of the closure calculation.

The indecomposable analysis can also be carried out without fixing an upper bound on the monomial degrees in advance.  The two-sector construction of Section~\ref{two sector indecomposable subsection} gives a nonsplit extension of two irreducible sectors joined by one directed bridge.  Its ODE matrix is block triangular and its characteristic polynomial factorizes, but the grading module does not decompose.  We obtained separate recurrences for the two sector polynomials and showed that a common simple sector eigenvalue produces a Jordan block of size two in the finite algebraic matrix.  In the hyperbolic Schr\"odinger realization, the invariant sector produces exactly $M-m$ physical algebraic bound states, whereas states with nonzero quotient component are excluded by their singular endpoint behaviour.  The functional form of this potential belongs to the known Ushveridze-type family of hyperbolic QES potentials. The new information supplied by the present construction is the nonsplit sector structure and its spectral interpretation.

Theorem~\ref{nonuniform indecomposable rigidity theorem} gives a complementary restriction: a connected tridiagonal second-order monomial module with four or more basis monomials must have uniform gaps.  The remaining genuinely nonuniform case is therefore three-dimensional.  Proposition~\ref{irregular triple proposition} solves the arbitrary three-state chain explicitly.  Its Liouville coordinate is governed by the hyperelliptic curve $w^2=1+\lambda z^p+\mu z^r$. The codimension-one pattern $\{0,1,3\}$ reproduces the known rationally extended generalized P\"oschl--Teller system, while the higher gap pattern $\{0,1,4\}$ gives a generic elliptic quadrature and admits a real square-integrable algebraic state.  These results show how the gap structure of the monomial module controls not only its representation graph but also the geometry of the associated spectral transformation.

The general construction is not restricted to $\mathcal L_6$. The grading, coefficient criterion, gap analysis, finite matrix representation and local Schr\"odinger transformation apply to arbitrary $n$ and arbitrary finite exponent sets. Larger degree bounds and larger exponent sets lead to larger algebraic constraint systems but require no change in the method. The same approach can also be applied to ODEs obtained from Darboux or supersymmetric transformations, Bethe ansatz constructions and other QES mechanisms. In such problems it provides a direct way to determine which finite monomial module and which polynomial algebra are associated with the differential equation.

\section*{Acknowledgment}

\noindent IM was supported by the Australian Research Council Future Fellowship FT180100099. SL was supported by a La Trobe Graduate Research Scholarship (LTGRS) and a La Trobe University Full-Fee Research Scholarship (LTFFRS).

\section*{Data availability}

\noindent The computational companion referred to in the text (exact admissibility solutions and closure for the $127$ exponent sets) is available from the authors on reasonable request.

\section*{AI declaration}\label{ahp-ai-declaration}

\noindent During the preparation of this manuscript, the authors used ChatGPT (OpenAI) and Claude (Anthropic) for language editing, improving the clarity of explanations, and checking selected algebraic calculations and proof arguments. All AI-generated suggestions were reviewed by the authors before being adopted, and the authors take full responsibility for the content of the paper.

\appendix

\section{Supplementary calculations for indecomposable and spectral sectors}\label{supp indecomposable appendix}
The main text gives the structural results and the physical interpretation.  This appendix records the longer recurrences, endpoint estimates and secondary variants used in those arguments.

\subsection{Two-sector recurrences and resonance}
This section records the recurrences and endpoint argument omitted from the main text.  With $N=M-m$ and $u_n=z^{m+1+n}$, the invariant block has diagonal entries
\[
 d_n(c_0)=(m+1+n)(m+1+n+\eta)+c_0
\]
and off-diagonal products
\[
 a_nb_{n+1}=\lambda\mu\,(N-1-n)(n+1)(m+n+2).
\]
If $\Delta_0=1$ and $\Delta_1=d_0(c_0)$, then
\begin{equation}
 \Delta_{r+1}=d_r(c_0)\Delta_r
 -\lambda\mu\,r(N-r)(m+r+1)\Delta_{r-1},
 \qquad 1\le r\le N-1.
\end{equation}
For the quotient block put $\Pi_0=1$, $\Pi_1=c_0$ and
\begin{equation}
 \Pi_{r+1}=[r(r+\eta)+c_0]\Pi_r
 +\lambda\mu\,r(M-r+1)(m-r+1)\Pi_{r-1},
 \qquad 1\le r\le m.
\end{equation}
Thus $\det T_+=\Delta_N$ and $\det T_-=\Pi_{m+1}$.

At a simple common zero $c_*$, let $v_-$ span $\ker T_-(c_*)$ and $w_+^T$ span the left kernel of $T_+(c_*)$.  In the ordered basis the bridge is
\[
 C=\lambda(M-m)e_1e_{m+1}^T.
\]
The irreducibility of the two tridiagonal blocks implies $(v_-)_{m+1}\ne0$ and $(w_+)_1\ne0$, so
\[
 w_+^TCv_-=\lambda(M-m)(w_+)_1(v_-)_{m+1}\ne0.
\]
Hence the lower sector eigenvector cannot be continued through the bridge, whereas the upper sector eigenvector survives.  This gives the size two Jordan block stated in the main text.

For the hyperbolic Schr\"odinger realization, $z\sim\mu x^2/4$ at the origin.  An upper sector polynomial starts with $z^{m+1}$ and therefore gives $\psi=O(x^{m+3/2})$. A state with nonzero quotient component gives $\psi=O(x^{-m-1/2})$.  The first behaviour is square integrable and the second is not.  At infinity the factor $e^{-\lambda z/2}$ gives decay faster than any exponential in $x$. These estimates are enough for the physical distinction used in the main text.

\subsection{Endpoint checks for the displayed Schr\"odinger states}
For the ordinary singular examples in the main text, the leading potentials at the origin are $15/(4x^2)$ in the cubic case and $3/(4x^2)$ in the singular quartic and ordinary quintic cases.  The displayed solution powers are respectively $5/2$ and $3/2$, while the other local powers are $-3/2$ and $-1/2$.  The displayed branches are therefore square integrable and the other branches are not.  Their exponential decay rates at infinity are
\[
\begin{array}{c|c}
 \text{cubic }(\psi_1,\psi_2)&1/(2\sqrt2),\;3/(2\sqrt2)\\
 \text{singular quartic }(\psi_1,\psi_2)&2,\;4\\
 \text{ordinary quintic }\psi&3.
\end{array}
\]
The regular quartic state is smooth at the origin and decays as $e^{-|x|/\sqrt2}$.

For the weighted example, $\rho\sim-x^2/27$ and hence $w=-1/\rho\sim27/x^2$ at the origin.  Since $\psi_1=O(x^{3/4})$ and $\psi_2=O(x^{19/4})$, the weighted norm densities are $O(x^{-1/2})$ and $O(x^{15/2})$.  Both are integrable.  At infinity $w$ tends to a positive constant and the factor $e^{-3C/16}$ gives rapid decay.

For the operator domain, the same estimates show that the wavefunctions can be approximated in the quadratic form norm by smooth functions that vanish outside a finite interval lying strictly inside the chosen domain. For a local behaviour $\psi=O(x^\alpha)$ with $\alpha>1/2$, a cutoff $\chi_\varepsilon$ supported away from the origin satisfies
\[
 \int_\varepsilon^{2\varepsilon}|\chi_\varepsilon'\psi|^2\,dx
 =O(\varepsilon^{2\alpha-1})\longrightarrow0.
\]
The remaining derivative, potential and norm tails vanish by the estimates above.  Thus the displayed states belong to the natural self-adjoint realization selected by the regular square-integrable endpoint behaviour.  This is the functional-analytic statement behind the shorter physical discussion in the main text.

\subsection{Additional formulas for nonuniform three-state sectors}
For the general three-state operator of the main text, with
\[
 A(z)=1+\lambda z^p+\mu z^r,
\]
the full polynomial coefficients are
\begin{align}
 X(z)&=z^2A(z),\notag\\
 Y(z)&=z\{\eta+1+\lambda(1-k_1-k_2)z^p
 +\mu(1-k_0-k_2)z^r\},\notag\\
 Z(z)&=c_0+\lambda k_1k_2z^p+\mu k_0k_2z^r.
\end{align}
For the unweighted Liouville transformation the gauge derivative is
\[
 h(z)=\frac{-2\eta+\lambda[2(k_1+k_2)+p]z^p
 +\mu[2(k_0+k_2)+r]z^r}{4zA(z)}.
\]
For the $\{0,1,4\}$ specialization this reduces to
\[
 h(z)=\frac{-2\eta+11\lambda z+11\mu z^3}
 {4z(1+\lambda z+\mu z^3)},
\]
which is the expression used in the endpoint calculation of the physical algebraic state.

\subsection{Secondary two-sector variants}\label{appendix two sectors}
\subsubsection{The opposite bridge orientation and the gap-two case}
The direction of the bridge can be reversed while retaining two strongly connected sectors.  More generally let
\[
 \mathcal F_{k,M}=\operatorname{span}\{z^k,z^{k+1},\ldots,z^{k+M}\},
 \qquad K=k+M,
\]
and put \(s_m=k+m\).  The operators
\begin{equation}\label{two sector reverse ladders}
 \widetilde R_-=\mu D(\mathcal E-k),\qquad
 \widetilde R_+=\lambda z(\mathcal E-K)(\mathcal E-s_m)
\end{equation}
connect consecutive monomials in both directions within each sector, but
\[
 \widetilde R_+z^{s_m}=0,
 \qquad
 \widetilde R_-z^{s_m+1}=\mu(s_m+1)(m+1)z^{s_m}\ne0.
\]
Thus the bridge points from the upper sector to the lower sector.  For \(k=0\), the forward ladder pair of the main text together with \eqref{two sector reverse ladders} shows that both bridge orientations occur within second-order polynomial differential operators.

There is also a gap-two version.  Let \(k\in\{0,1\}\),
\[
 \mathcal F_{k,2,M}=\operatorname{span}\{z^k,z^{k+2},\ldots,z^{k+2M}\},
 \qquad K=k+2M,
\]
and let \(s_m=k+2m\).  Then
\begin{equation}\label{two sector gap two ladders}
 R_-^{(2)}=\mu D^2,
 \qquad
 R_+^{(2)}=\lambda z^2(\mathcal E-K)(\mathcal E-s_m)
\end{equation}
produces two sectors in which consecutive monomials are connected in both directions, with a single downward bridge.  For gaps \(q>2\), a second-order polynomial differential operator has no component of grade \(-q\). Consequently, two arbitrarily large sectors with actions in both directions within each sector cannot be joined by a single bridge between adjacent basis monomials in this tridiagonal setting.  This gives a simple structural reason why the two-sector pattern is concentrated at gaps one and two.

\subsection{Codimension-one nonuniform gap comparison}
\subsubsection{\texorpdfstring{The codimension-one case $\boldsymbol{\{0,1,3\}}$}{The codimension-one case {0,1,3}}}
The first nonuniform example is
\[
 \mathcal F=\operatorname{span}\{1,z,z^3\},
\]
which is the canonical codimension-one monomial exceptional space $\widehat{E}_3$ in the classification of G\'omez-Ullate, Kamran and Milson \cite{gom07}.  Here $p=1$, $r=2$.  Put
\[
 \delta^2=\lambda^2-4\mu,\qquad c=-\frac{\lambda}{\delta},
\]
and choose a branch with $\delta\ne0$.  Up to a translation and reversal of $x$, the coordinate map can be written
\begin{equation}\label{irregular 013 coordinate}
 z=\frac{2}{\delta(\cosh x+c)}.
\end{equation}
Writing
\[
 \mathsf A=\frac{\eta+6}{2},\qquad
 \mathsf B=\frac{(\eta+5)c}{2},
\]
the corresponding potential is
\begin{align}
 V(x)={}&\frac{\eta^2}{4}
 +[\mathsf A(\mathsf A-1)+\mathsf B^2]\operatorname{csch}^2x
 +(2\mathsf A-1)\mathsf B\,\operatorname{coth}x\operatorname{csch}x\notag\\
 &-\frac{2c}{\cosh x+c}
 +\frac{2(c^2-1)}{(\cosh x+c)^2}.
 \label{irregular 013 potential}
\end{align}
This is precisely the rationally extended generalized P\"oschl--Teller form associated with the $X_1$ construction, up to the additive constant and parameter conventions \cite{quesne08,bagchi09}.  This agreement is useful as a check on the present ODE construction, but the potential itself is not new.

\section{\texorpdfstring{Additional $\mathcal L_6$ action graphs}{Additional L6 action graphs}}\label{graph gallery appendix}
The main text displays the indecomposable type II graphs.  For reference, this appendix collects the remaining generic graph types and their graded-component versions.

The following figures illustrate the six generic types for the degree bounds $(5,4,3)$. Red and blue denote lowering and raising actions, respectively. In the graphs showing individual grades, brown, purple, green, orange and black denote grades $3,2,1,-1,-2$. A nonzero transition between two fixed monomials has a unique grade, namely their exponent difference. The refined graphs therefore identify which homogeneous component supplies each arrow. The degree of $X$ may decrease after the admissibility constraints are imposed.

\[
    \left[\deg (X), \deg(Y), \deg(Z)\right]=(5,4,3).
\]

The displayed triple denotes the original degree bounds, before imposing the admissibility constraints. Other degree bounds may give different generic graphs for the same exponent sets.

\paragraph{Type I: Connected graphs with both orientations}

\begin{figure}[ht]
  \centering
  \begin{subfigure}{0.41\linewidth}
    \centering
    \includegraphics[width=\linewidth]{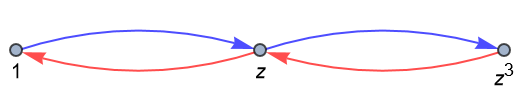}
    \caption{Action graph of the ladder operators}
    \label{f 1zz3_continue}
  \end{subfigure}
  \hfill
  \begin{subfigure}{0.41\linewidth}
    \centering
    \includegraphics[width=\linewidth]{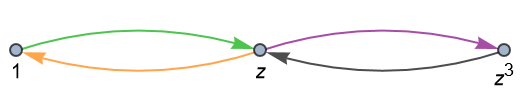}
    \caption{Action graph of the graded components}
    \label{f 1zz3_continue_algebra}
  \end{subfigure}
    \caption{Strongly connected action graph in $\mathcal L_{6}^{(0,1,3)}$}
  \label{fig Continous}
\end{figure}

Figure~\ref{fig Continous} gives the ladder and graded action graphs for $\mathcal L_6^{(0,1,3)}$. Both adjacent edges have raising and lowering arrows, so the corresponding grading-extended module is irreducible.

\paragraph{Type II: Indecomposable graphs with a nontrivial submodule}
The three type II cases are displayed in Figure~\ref{fig Indecomposable} of the main text and they are not repeated here.

\paragraph{Type III: Connected graphs with \(\left.R_-\right|_{\mathcal L_6^{(k_0,\ldots,k_M)}}=0\)}

\begin{figure}[H]
  \centering
  \begin{subfigure}{0.41\linewidth}
    \centering
    \includegraphics[width=\linewidth]{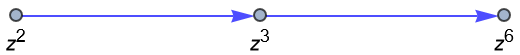}
    \caption{Ladder action graph in $\mathcal L_{6}^{(2,3,6)}$}
    \label{f z2z3z6_continueR+}
  \end{subfigure}
  \hfill
  \begin{subfigure}{0.41\linewidth}
    \centering
    \includegraphics[width=\linewidth]{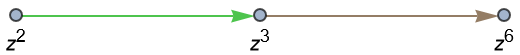}
    \caption{Graded-component action graph in $\mathcal L_{6}^{(2,3,6)}$}
    \label{f z2z3z6_continueR+_algebra}
  \end{subfigure}
  \caption{Connected action graph with $R_-|_{\mathcal L_6^{(k_0,\ldots,k_M)}}=0$}
  \label{fig Continue R+}
\end{figure}

Figure~\ref{fig Continue R+} shows $\mathcal L_6^{(2,3,6)}$. Its raising arrows have grades one and three, while the lowering restriction is zero.

\paragraph{Type IV: Decomposable direct-sum graphs}

\begin{figure}[H]
  \centering
  \begin{subfigure}{0.48\linewidth}
    \centering
    \includegraphics[width=\linewidth]{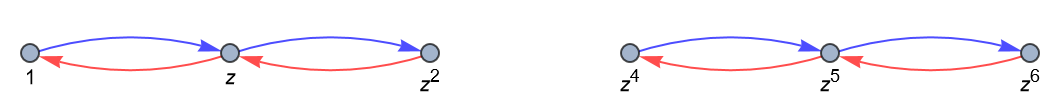}
    \caption{Ladder action graph in $\mathcal L_6^{(0,1,2,4,5,6)}$}
    \label{f 1-z6_direct_sum}
  \end{subfigure}
  \hfill
  \begin{subfigure}{0.48\linewidth}
    \centering
    \includegraphics[width=\linewidth]{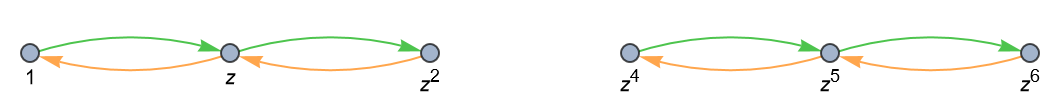}
    \caption{Graded-component action graph in $\mathcal L_6^{(0,1,2,4,5,6)}$}
    \label{f 1-z6_direct_sum_algebra}
  \end{subfigure}
  \caption{Decomposable direct-sum graph in $\mathcal L_6^{(0,1,2,4,5,6)}$}
  \label{fig direct sum}
\end{figure}

Figure~\ref{fig direct sum} shows $\mathcal L_6^{(0,1,2,4,5,6)}$. Only grades $1$ and $-1$ contribute, and the gap between exponents two and four separates two invariant summands.

\paragraph{Type V: Decomposable graphs with \(\left.R_-\right|_{\mathcal L_6^{(k_0,\ldots,k_M)}}=0\)}

\begin{figure}[H]
  \centering
  \begin{subfigure}{0.48\linewidth}
    \centering
    \includegraphics[width=\linewidth]{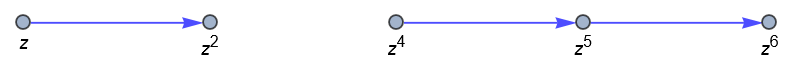}
    \caption{Ladder action graph in $\mathcal L_6^{(1,2,4,5,6)}$}
    \label{f z-z6_R-=0}
  \end{subfigure}
  \hfill
  \begin{subfigure}{0.48\linewidth}
    \centering
    \includegraphics[width=\linewidth]{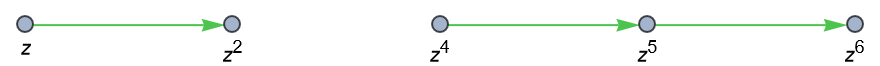}
    \caption{Graded-component action graph in $\mathcal L_6^{(1,2,4,5,6)}$}
    \label{f z-z6_R-=0_algebra}
  \end{subfigure}
  \caption{Decomposable graphs with \(\left.R_-\right|_{\mathcal L_6^{(k_0,\ldots,k_M)}}=0\)}
  \label{fig R-=0}
\end{figure}

Figure~\ref{fig R-=0} shows $\mathcal L_6^{(1,2,4,5,6)}$. Only grade one contributes. The missing edge separates two raising chains.

\paragraph{Type VI: Completely decomposable graphs}

In type VI, both ladder restrictions vanish, and the grading-extended module is the direct sum of its monomial lines. The example $\mathcal L_6^{(0,2,4,5,6)}$ is shown below.

\begin{figure}[ht]
    \centering
    \includegraphics[width=0.5\linewidth]{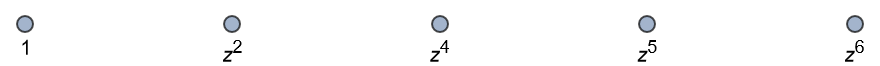}
    \caption{Completely decomposable graph in $\mathcal L_6^{(0,2,4,5,6)}$}
    \label{f 1-z6_completely_direct_sum}
\end{figure}

\section{Additional details on polynomial closure}\label{closure appendix}
The formulas below support Section~\ref{polynomial closure section} and give the detailed finite-family information without interrupting the main discussion.

\subsection{Reduction on monomials}
For every homogeneous component,
\begin{equation}\label{appendix action polynomial}
 A_rz^u=q_r(u)z^{u+r}.
\end{equation}
Products of homogeneous components have the same form,
\begin{equation}\label{appendix product action}
 A_{r_1}\cdots A_{r_\ell}z^u=p(u)z^{u+r_1+\cdots+r_\ell},
\end{equation}
with $p(u)$ obtained by shifting the arguments of the quadratic action polynomials.  Thus equality of homogeneous differential operators is equivalent to equality of their coefficient polynomials in $u$.  This is the finite calculation used to establish the global closure statements in Section~\ref{polynomial closure section}.

When only grades $\pm1$ are active one obtains the universal cubic relation
\begin{align}\label{appendix degree three closure}
[A_1,A_{-1}]={}&-4a_1a_3\mathcal E^3
 +(6a_1a_3-3a_1b_2-3a_3b_0)\mathcal E^2\notag\\
&+(-2a_1a_3+a_1b_2-2a_1c_1+3a_3b_0-2b_0b_2)\mathcal E-b_0c_1,
\end{align}
with $[\mathcal E,A_{\pm1}]=\pm A_{\pm1}$.  This covers all generic degree-three families in the finite classification.

\subsection{Exact criteria for global ordered polynomial closure}

\subsubsection{Ordered words and coefficient ideal}\label{Ordered words and coefficient ideal}

We now give a criterion for excluding global polynomial closure without imposing any upper bound on the length of generator products.

Let \(\mathcal G=\{A_{r_1},\ldots,A_{r_m}\}\) be the active nonzero grade generators, with a fixed ordering

\[
A_{r_1}\succ A_{r_2}\succ\cdots\succ A_{r_m}\succ \mathcal{E},
\]

where

\[
A_r=z^rQ_r(\mathcal{E}),\qquad \mathcal{E}=zD.
\]

An arbitrary ordered monomial in these generators can be written as
\begin{equation}\label{associative algebra in the RHS}
    W=A_{r_1}^{n_1}A_{r_2}^{n_2}\cdots A_{r_m}^{n_m}\mathcal{E}^d,
\qquad n_i,d\in\mathbb Z_{\geq0}.
\end{equation}
Its total grade is

\[
g=\sum_{i=1}^{m}n_ir_i.
\]

Using the composition rule

\[
\bigl(z^rP(\mathcal{E})\bigr)\bigl(z^sQ(\mathcal{E})\bigr)
=z^{r+s}P(\mathcal{E}+s)Q(\mathcal{E}),
\]

the ordered monomial takes the form

\[
W=z^gp_W(\mathcal{E}),
\]

where
\begin{equation}
    p_W(\mathcal{E})=\mathcal{E}^d
\prod_{i=1}^{m}
\prod_{k=0}^{n_i-1}
Q_{r_i}(\mathcal{E}+B_i+kr_i),
\qquad
B_i=\sum_{j=i+1}^{m}n_jr_j.
\end{equation}
Thus the coefficient polynomial of an arbitrary ordered monomial is determined by the number of times each generator occurs and the corresponding shifts in the Euler operator.

Suppose that the ordered monomial $W$ acts on an arbitrary monomial $z^{u}$ and \(\rho\) is a zero of \(Q_{r_i}\). A factor belonging to the block \(A_{r_i}^{n_i}\) vanishes at \(u=\xi\) precisely when
\[
\xi+B_i+kr_i=\rho
\]
for some integer \(k\) satisfying \(0\leq k\leq n_i-1\). Consequently, a common zero $\xi$ of all ordered monomials of a prescribed grade can be established by examining the nonnegative integer solutions of the total grade equation, without restricting the multiplicities \(n_i\).

\begin{proposition}[Unbounded common root obstruction]\label{Unbounded common root obstruction}
Fix an ordering of the active graded generators and let \(g=r+s\). Suppose there exists a number \(\xi\) such that
\[
p_W(\xi)=0
\]
for every ordered monomial \(W\) of total grade \(g\), whereas the coefficient polynomial of the commutator
\[
[A_r,A_s]=z^gH_{r,s}(\mathcal{E})
\]
satisfies
\[
H_{r,s}(\xi)\neq0.
\]
Then \([A_r,A_s]\) cannot be expressed as a polynomial in the generators in the prescribed ordering, regardless of the length of the ordered products.
\end{proposition}

\begin{proof}
Suppose that such an ordered polynomial expression exists. Since the commutator is homogeneous of grade \(g\), its coefficient polynomial must admit a representation
\[
H_{r,s}(u)=\sum_{\alpha}c_{\alpha}p_{W_{\alpha}}(u),
\]
where each \(W_{\alpha}\) is an ordered monomial of total grade \(g\), and the sum is finite. Evaluating at \(u=\xi\) gives
\[
H_{r,s}(\xi)
=\sum_{\alpha}c_{\alpha}p_{W_{\alpha}}(\xi)=0,
\]
contradicting \(H_{r,s}(\xi)\neq0\). Hence no such ordered polynomial representation exists.
\end{proof}

For the finite \(\mathcal L_6\) classification, the admissible generators are first determined from the tridiagonal coefficient constraints. For each remaining family and each effective ordering, the common root condition is verified over all nonnegative integer multiplicities satisfying the prescribed total grade. A nonzero commutator evaluation then provides an obstruction independent of any bound on the number of generator factors.

All exponents $n_i$ are nonnegative integers in (\ref{associative algebra in the RHS}). Since a polynomial in $\mathcal E$ may be placed on the right, the possible coefficients at total grade $g$ form the ideal
\[
 I_g^\succ=\big\langle p_W(\mathcal{E}):\mathbf n\ge0,\ \sum_i n_i r_i=g\big\rangle
 \subseteq\mathbb F[\mathcal{E}].
\]
Here $\mathbb F$ is the field of rational functions of the independent coefficient parameters on the family under consideration. A homogeneous commutator has an ordered polynomial expression exactly when its coefficient belongs to this ideal. This is a one-variable polynomial ideal, so its generator is the greatest common divisor of its generators. The definition allows arbitrarily long ordered words, not just products up to a selected length.

For a pair of generators, let $P$ be the coefficient of their product in the chosen order and let $R$ be the coefficient of the reversed product. Since $P\in I_g^\succ$, the closure condition is $P-R\in I_g^\succ$, which is equivalently $R\in I_g^\succ$. Every possible common divisor divides $P$, which has degree at most four. Thus only the roots of this one seed polynomial, with their multiplicities, need to be examined.

When the divisibility condition holds, the extended Euclidean algorithm provides a finite B\'ezout representation of the target polynomial in terms of the ordered word coefficients. Such an identity gives an explicit polynomial identity for the corresponding ordered polynomial closure.

\subsubsection{Proof for the full coefficient class and a Weyl algebra consequence}\label{Proof for the full coefficient class}

On the open set where the relevant leading coefficients are nonzero, normalize each $A_r$ to have a monic action polynomial and denote the result by $\widehat A_r$. In particular,
\[
 q_{-2}(u)=u(u-1),\qquad q_{-1}(u)=u(u-\theta),
\]
while $q_1$ and $q_2$ are arbitrary monic quadratics. For $d>0$, set $m=\lceil d/2\rceil$ and $\epsilon=2m-d$. Use the two words, ordered according to the chosen fixed generator ordering,
\[
 \widehat A_1^d,\qquad \widehat A_i^{m_i}\widehat A_{j}^{m_j},\qquad (i,j)\in\{(-1,2),(2,-1)\},
\]
and
\[
    m_{-1}=\epsilon,\quad m_2=m.
\]
Their coefficient polynomials are generically coprime. By B\'ezout's identity, their coefficient polynomials generate $\mathbb F[\mathcal E]$, so every
positive grade polynomial coefficient differential operator admits an ordered expression in the generators of $\mathcal B$. For $d=-k<0$, set instead $m=\lceil k/2\rceil$ and $\epsilon=2m-k$, and use
\[
 \widehat A_{-1}^k,\qquad \widehat A_i^{m_i}\widehat A_{j}^{m_j},\qquad (i,j)\in\{(1,-2),(-2,1)\},
\]
and
\[
    m_1=\epsilon,\qquad m_{-2}=m.
\]
Their coefficient polynomials have generic greatest
common divisor
\[
F_k(u)=u(u-1)\cdots(u-k+1),
\]
for either relative ordering of the generators.
Since every polynomial coefficient differential
operator of grade $-k$ has an action coefficient
divisible by $F_k$, B\'ezout's identity gives an
ordered expression in the generators of $\mathcal B$.

Only \(d=1,\ldots,2n-5\) and \(k\in\{1,3\}\) are needed for the pairwise commutators here. The required conditions are the nonvanishing of finitely many resultants, computed after dividing out the common factor \(F_k\) in negative grades, together with the normalization denominators. They hold simultaneously, for example, at
\[
 \theta=\frac12,\qquad
 q_1(u)=\left(u-\frac13\right)\left(u-\frac15\right),\qquad
 q_2(u)=\left(u-\frac17\right)\left(u-\frac1{11}\right).
\]
The noninteger roots contributed by $q_1$, $q_2$, and $q_{-1}$ belong to distinct classes modulo $\mathbb Z$. For odd $k$, the second negative grade witness has integer roots $0,\ldots,k$ or $-1,\ldots,k-1$, depending on the ordering.
Hence its common roots with $\widehat A_{-1}^{\,k}$ are exactly $0,\ldots,k-1$. Thus the required coprimality conditions hold for either relative ordering.

For $3\le r\le n-2$, the remaining $q_r$ may be chosen as $u^2+u+1$,  ensuring the actual coefficient degrees $(n,n-1,n-2)$. Therefore, the resultant product is not identically zero in the full coefficient parameter space. Thus, the required nonvanishing conditions can be satisfied simultaneously and therefore hold for generic coefficients in the unrestricted class. The polynomial identities above express every required commutator in any fixed ordering. The words used for relations among $A_2,A_1,A_{-1},A_{-2}$ involve only those generators, and hence prove nested closure as well as full generator closure.

\begin{corollary}[Generic Weyl algebra realization]\label{Generic Weyl algebra realization}
Let $\mathbb F$ be the rational function field of the
independent coefficient parameters. Under the generic
conditions established above, the associative algebras
$\mathcal B$ and $\mathcal A$ coincide with the first
Weyl algebra over $\mathbb F$:
\[
\mathcal B=\mathcal A=\mathscr W_1(\mathbb F),
\]
where
\[
\mathscr W_1(\mathbb F)
=\mathbb F\langle z,D\rangle,
\qquad [D,z]=1.
\]
\end{corollary}

\begin{proof}
The grade one coefficient polynomials satisfy
\[
\gcd\bigl(q_1(u),q_2(u-1)q_{-1}(u)\bigr)=1.
\]
Hence the B\'ezout identity gives polynomials
$U_+,V_+\in\mathbb F[u]$ such that
\[
q_1(u)U_+(u)
+q_2(u-1)q_{-1}(u)V_+(u)=1.
\]
Consequently,
\[
z=\widehat A_1U_+(\mathcal E)
+\widehat A_2\widehat A_{-1}V_+(\mathcal E)
\in\mathcal B.
\]

Similarly, the grade minus one coefficient polynomials
satisfy
\[
\gcd\bigl(q_{-1}(u),
q_1(u-2)q_{-2}(u)\bigr)=u.
\]
Thus there exist $U_-,V_-\in\mathbb F[u]$ such that
\[
q_{-1}(u)U_-(u)
+q_1(u-2)q_{-2}(u)V_-(u)=u,
\]
which yields
\[
D=\widehat A_{-1}U_-(\mathcal E)
+\widehat A_1 \widehat A_{-2}V_-(\mathcal E)
\in\mathcal B.
\]
Since
\[
    \mathscr W_1(\mathbb F)\subseteq \mathcal{B}, \quad \mathcal{B}\subseteq \mathscr W_1(\mathbb F),\quad \mathcal{B}\subseteq \mathcal{A},\quad \mathcal{A}\subseteq \mathscr W_1(\mathbb F),
\]
we have
\[
    \mathcal{A}=\mathcal{B}=\mathscr W_1(\mathbb F).
\]
\end{proof}

\begin{remark}
Since the first Weyl algebra over a field of
characteristic zero is simple, the generic algebras
$\mathcal A$ and $\mathcal B$ are simple associative
algebras over $\mathbb F$. Here simplicity refers
to the absence of nonzero proper two-sided ideals.

The generic conditions of Corollary~\ref{Generic Weyl algebra realization} are incompatible with finite-dimensional tridiagonal admissibility, since every graded generator preserves the admissible monomial space, whereas multiplication by \(z\in\mathcal B\) does not.
\end{remark}

\subsection{\texorpdfstring{Distribution of the finite $\mathcal L_6$ families}{Distribution of the finite L6 families}}\label{Distribution of the finite L6 families}
The following table gives the degree distribution of full-generator ordered closure for the 127 admissible $\mathcal L_6$ families.
\[
\begin{array}{c|ccc|c}
\deg X&\text{Natural order}&\text{Alternative order only}&\text{No global closure}&\text{Total}\\\hline
2&12&0&0&12\\
3&56&0&0&56\\
4&12&2&6&20\\
5&20&9&10&39\\\hline
\text{all}&100&11&16&127.
\end{array}
\]
The exponent sets of the sixteen generic families without the same global reduction are
\[
\begin{gathered}
(0,1,4),(0,2,5),(0,3,4),(0,3,5),\\
(1,2,4),(1,2,5),(1,3,4),(1,3,6),(1,4,5),(1,4,6),\\
(2,3,5),(2,3,6),(2,4,5),(2,5,6),(3,4,6),(3,5,6).
\end{gathered}
\]
For each of these 16 cases, we examined all orderings of the active nonzero-grade generators, keeping the Euler operator on the right. For every ordering, at least one commutator has a common-root obstruction as described in Proposition~\ref{Unbounded common root obstruction}. Hence none of these cases admits global ordered polynomial closure under any permitted ordering, independently of the length of the ordered words. These conclusions hold for generic parameters in each admissible family. Special parameter values may satisfy additional relations.

\subsection{How to read the finite closure classification}\label{How to read the finite closure classification}
The classification separates three algebraic situations.  The second concerns only the order of noncommuting operator products, not any change of degree.  Two explicit families make the distinction concrete.

\begin{enumerate}
\item[(i)] \textbf{Direct global closure.}  The commutators can be written polynomially in the same graded differential operators using the natural grade ordering.  For example, on the generic degree-three families only grades $\pm1$ are active and
\[
 [A_1,A_{-1}]=P_3(\mathcal E),\qquad [\mathcal E,A_{\pm1}]=\pm A_{\pm1},
\]
where $P_3$ is the cubic polynomial displayed in \eqref{appendix degree three closure}.  No new differential operator is produced by taking commutators.

\item[(ii)] \textbf{Global closure with an alternative product ordering.}
Consider
\[
 K=(0,1,3),\qquad \mathcal F_K=\operatorname{span}\{1,z,z^3\}.
\]
Tridiagonal admissibility imposes
\begin{equation}\label{013 parameter constraints}
 a_5=b_4=c_3=c_2=0,\qquad
 b_3=-2a_4,\qquad
 b_2=-3a_3,\qquad c_1=3a_3,\qquad b_0=-2a_1,
\end{equation}
while $a_2,b_1,c_0$ are unrestricted.  At a generic point we assume
$a_4a_3a_1a_0\neq0$ and introduce normalized generators
\begin{align}
 J_2&=\frac{A_2}{a_4}=z^2\mathcal E(\mathcal E-3),
 &J_1&=\frac{A_1}{a_3}=z(\mathcal E-1)(\mathcal E-3),\notag\\
 J_{-1}&=\frac{A_{-1}}{a_1}=z^{-1}\mathcal E(\mathcal E-3),
 &J_{-2}&=\frac{A_{-2}}{a_0}=z^{-2}\mathcal E(\mathcal E-1).
 \label{013 normalized generators}
\end{align}
The negative powers in \eqref{013 normalized generators} cancel: explicitly
$J_{-1}=zD^2-2D$ and $J_{-2}=D^2$.  The diagonal component is
\[
 A_0=a_2\mathcal E(\mathcal E-1)+b_1\mathcal E+c_0,
\]
so it introduces no independent generator.  Besides
$[\mathcal E,J_r]=rJ_r$, the complete list of pairwise commutators among
$J_{\pm1},J_{\pm2}$ is
\begin{align}
[J_2,J_{-2}]&=-4\mathcal E(2\mathcal E^2-6\mathcal E+1),\notag\\
[J_1,J_{-1}]&=-(\mathcal E-3)(\mathcal E-2)(4\mathcal E-1),\notag\\
[J_2,J_{-1}]&=-6J_1\mathcal E,
&[J_1,J_{-2}]&=-6J_{-1}(\mathcal E-1),\notag\\
24[J_2,J_1]&=J_2J_1(\mathcal E^2+8\mathcal E+24)-J_{-1}J_2^2,\notag\\
24[J_{-1},J_{-2}]&=J_{-1}J_{-2}(\mathcal E^2+2\mathcal E+9)-J_{-2}^2J_1.
\label{013 full algebra}
\end{align}
Polynomials in $\mathcal E$ are written on the right in the last two relations.  These formulas show explicitly what the alternative ordering means.  For instance,
\begin{equation}\label{013 reordering example}
 J_1J_2=\frac1{24}\left[J_{-1}J_2^2-J_2J_1\,\mathcal E(\mathcal E+8)\right].
\end{equation}
Thus the product $J_1J_2$ is replaced by products ordered as
$J_{-1}\succ J_2\succ J_{-2}\succ J_1$.  The differential-operator algebra closes globally. Only the ordering used to express the products differs from the natural grade order.

\item[(iii)] \textbf{No global ordered presentation, but closure on the finite module.}

For
\[
 K=(0,1,4),\qquad \mathcal F_K=\operatorname{span}\{1,z,z^4\},
\]
the admissibility conditions are
\begin{equation}\label{014 parameter constraints}
 a_4=a_0=b_3=c_3=c_2=0,\qquad
 b_4=-3a_5,\qquad
 b_2=-4a_3,\qquad c_1=4a_3,\qquad b_0=-3a_1,
\end{equation}
with $a_2,b_1,c_0$ unrestricted.  For $a_5a_3a_1\neq0$ set
\begin{equation}\label{014 normalized generators}
 J_3=\frac{A_3}{a_5}=z^3\mathcal E(\mathcal E-4),\qquad
 J_1=\frac{A_1}{a_3}=z(\mathcal E-1)(\mathcal E-4),\qquad
 J_{-1}=\frac{A_{-1}}{a_1}=z^{-1}\mathcal E(\mathcal E-4).
\end{equation}
Again $A_0$ is only a quadratic polynomial in $\mathcal E$. A different commutator shows why the ordered presentation fails:
\begin{equation}\label{014 obstruction}
[J_3,J_1]=-z^4(\mathcal E-1)(\mathcal E-4)(4\mathcal E+3).
\end{equation}
Let \(H_4(u)=-(u-1)(u-4)(4u+3)\). Any ordered word containing \(a,b,c\) copies of \(J_3,J_1,J_{-1}\), respectively, must satisfy \(3a+b-c=4\) to have grade four.

For \(J_1\succ J_3\), every such ordered word annihilates \(1\), since \(J_3 1=J_{-1}1=J_1^2 1=0\). For \(J_3\succ J_1\), every ordered word annihilates \(z^{-1}\). When \(J_3\) is leftmost, this follows from \(J_3 1=0\), or from \(J_1 z=0\) if no \(J_3\) occurs. For the remaining order \(J_{-1}\succ J_3\succ J_1\), the cases \(b\geq3\), \(b=1\), \(b=2\), and \(b=0\) vanish because the action encounters, respectively, \(J_1 z=0\), \(J_3 1=0\), a generator acting on \(z^4\), and \(J_{-1}z^4=0\).

Multiplication on the right by a polynomial in \(\mathcal E\) preserves these zeros. However, \(H_4(0)=-12\) and \(H_4(-1)=10\). Therefore, no fixed ordering yields a global polynomial expression for this commutator.

On $\mathcal F_K$, however,
\begin{equation}\label{014 minimal Euler}
 \mathcal E(\mathcal E-1)(\mathcal E-4)=0.
\end{equation}
In the ordered basis $(1,z,z^4)$,
\begin{equation}\label{014 matrices}
 \mathcal E=\begin{pmatrix}0&0&0\\0&1&0\\0&0&4\end{pmatrix},\quad
 J_1=\begin{pmatrix}0&0&0\\4&0&0\\0&0&0\end{pmatrix},\quad
 J_{-1}=\begin{pmatrix}0&-3&0\\0&0&0\\0&0&0\end{pmatrix},\quad
 J_3=\begin{pmatrix}0&0&0\\0&0&0\\0&-3&0\end{pmatrix}.
\end{equation}
Putting $C=J_3J_1$, the restricted commutator algebra closes with
\begin{align}
[\mathcal E,J_1]&=J_1,&
[\mathcal E,J_{-1}]&=-J_{-1},&
[\mathcal E,J_3]&=3J_3,&
[\mathcal E,C]&=4C,\notag\\
[J_1,J_{-1}]&=7\mathcal E^2-31\mathcal E+12I,&
[J_3,J_1]&=C,&
[J_3,J_{-1}]&=0,\notag\\
[J_1,C]&=0,&
[J_3,C]&=0,&
[J_{-1},C]&=12J_3.
\label{014 finite algebra}
\end{align}
Together with \eqref{014 minimal Euler}, these are all pairwise commutator relations among the displayed generators.  The associative image is the seven-dimensional block-triangular algebra
\[
 \left\{\begin{pmatrix} *&*&0\\ *&*&0\\ *&*&*\end{pmatrix}\right\},
\]
in agreement with the one-way action graph of this indecomposable three-state module.

\end{enumerate}

\subsection{Expanded commutator specialization}
\subsubsection{An explicit specialization}
Consider the coefficient family with degree bounds $(5,4,3)$ and impose
\[
 a_5=a_4=b_3=0.
\]
Here the leading coefficient actually has degree at most three, whereas $Y$ and $Z$ may still have degrees four and three. This is a specialization of the coefficient family, not a generic quintic leading coefficient. The formulas below exhibit fifteen commutator identities for the six chosen operators, and ten of them involve only
\[
 \mathcal G_1=\{A_2,A_1,A_{-1},A_{-2},P_0\}.
\]
Accordingly the latter operators generate a subalgebra. No minimality claim is made: for $a_0c_2\neq0$, the displayed relation between $A_2$ and $A_{-2}$ gives
\begin{equation}\label{redundant grading operator}
 P_0=-\frac{[A_2,A_{-2}]}{4a_0c_2}-\frac{2t+1}{2}I,
\end{equation}
so that $P_0$ is already in the associative algebra generated by $A_2,A_{-2}$ and $I$. Retaining it makes the grading and the chosen form of the relations easier to follow.

This open-domain presentation is not a finite-dimensional monomial QES example. Indeed, let $K$ be the largest exponent of a nonempty finite monomial space. Since $A_2=c_2z^2$, the coefficient of $z^{K+2}$ in $R_+z^K$ is $c_2$. Distinct grades cannot cancel this term, so admissibility forces $c_2=0$. The rational presentation below, however, requires $c_2\neq0$. The identities are therefore verified identities of differential operators on this open parameter set, not identities for the finite admissible families of Section~3. A presentation on a finite-space stratum must be recomputed after imposing $c_2=0$. This observation does not exclude other presentations or other representations of an associated abstract algebra.

All identities are valid on the open parameter set on which their displayed denominators are nonzero. Values such as $t=0,1$ must be treated by resolving the coefficient system or by another presentation. The operators themselves remain well defined there. The shift is consistently $t$, independent of the coefficient degree and any finite-space truncation degree. The generators are
\begin{equation}
    \begin{split}
        &A_{3}=b_4z^4\frac{d}{dz}+c_3z^3,\qquad
        A_{2}=c_2z^2,\qquad A_{1}=a_3z^3 \frac{d^2}{dz^2}+b_2 z^2\frac{d}{dz}+c_1 z,\\ &A_{-1}=a_1z\frac{d^2}{dz^2}+b_0\frac{d}{dz},\qquad A_{-2}=a_0\frac{d^2}{dz^2},\qquad P_0=z\frac{d}{dz}-t.
    \end{split}
\end{equation}
For the subset $\mathcal G_1$, the identities are
\begin{align}
    &\begin{aligned}
         [A_{2}, A_{1}]=\gamma^{12}_1 A_{2}A_{1}+\gamma^{12}_2A_{2}^2A_{-1}+\gamma^{12}_3 A_{2}A_{1}P_0+\gamma^{12}_4 A_{2}^2A_{-1}P_0,
    \end{aligned}\\
    &\begin{aligned}
            [A_{2},A_{-1}]=\gamma^{13}_1 A_{1}+\gamma^{13}_2 A_{2}A_{-1}+\gamma^{13}_3 A_{1}P_0+\gamma^{13}_4 A_{2}A_{-1}P_0,
    \end{aligned}\\
    &\begin{aligned}
        [A_{2},A_{-2}]=-4a_0c_2 P_0-2a_0c_2(2t+1),
    \end{aligned}\\
    &\begin{aligned}
        [A_{2},P_0]=-2A_{2},
    \end{aligned}\\
    &\begin{aligned}
        [A_{1},A_{-1}]=-2[b_0b_2+a_1(b_2+c_1)]P_0+\frac{a_3[a_1 (2-4 t)-3b_0]-3 a_1 b_2}{a_0 c_2}A_{2}A_{-2}\\-\frac{4a_1a_3}{a_0c_2}A_{2}A_{-2}P_0-2a_1t(b_2+c_1)-b_0(c_1+2b_2t)
    \end{aligned}\\
    &\begin{aligned}
        [A_{1},A_{-2}]=\gamma^{24}_1 A_{-1}+\gamma^{24}_2 A_{1}A_{-2}+\gamma^{24}_3 A_{-1}P_0+\gamma^{24}_4 A_{2}A_{-1}A_{-2},
    \end{aligned}\\
    &\begin{aligned}
        [A_{1},P_0]=-A_{1}
    \end{aligned}\\
    &\begin{aligned}
         [A_{-1},A_{-2}]=\gamma^{34}_1 A_{-1}A_{-2}+\gamma^{34}_2 A_{1}A_{-2}A_{-2}+\gamma^{34}_3 A_{-1}A_{-2}P_0+\gamma^{34}_4 A_{2}A_{-1}A_{-2}^2,
    \end{aligned}\\
    &\begin{aligned}
        [A_{-1},P_0]=A_{-1},
    \end{aligned}\\
    &\begin{aligned}
        [A_{-2},P_0]=2A_{-2},
    \end{aligned}
\end{align}
The remaining identities involve $A_3$ and the five generators in $\mathcal G_1$:
\begin{align}
    &\begin{aligned}
        [A_{3}, A_{2}]=\gamma^{01}_1A_{3}A_{2}+\gamma^{01}_2 A_{2}^2A_{1}+\gamma^{01}_3A_{2}^3A_{-1},
    \end{aligned}\\
    &\begin{aligned}
        [A_{3}, A_{1}]=\gamma^{02}_1A^2_2P_0+\gamma^{02}_2 A^3_2A_{-2}+\gamma^{02}_3 A^2_2P^2_0,
    \end{aligned}\\
    &\begin{aligned}
        [A_{3}, A_{-1}]=\gamma^{03}_1 A_{2}+\gamma^{03}_2 A_{2}P_0+\gamma^{03}_3 A_{2}^2 A_{-2},
    \end{aligned}\\
    &\begin{aligned}
        [A_{3}, A_{-2}]=\gamma^{04}_1 A_{1}+\gamma^{04}_2 A_{3}A_{-2}+\gamma^{04}_3 A_{2}A_{-1}+\gamma^{04}_4 A_{2}A_{1}A_{-2}+\gamma^{04}_5 A_{2}^2 A_{-1}A_{-2},
    \end{aligned}\\
    &\begin{aligned}
        [A_{3}, P_0]=-3A_{3},
    \end{aligned}
\end{align}
The coefficients $\gamma_j^{ab}$ are listed in Appendix~\ref{sup commutator coefficients}. The superscripts are labels for the eight coefficient groups, not the grades of the original operators. The group $04$ has five coefficients. The identities are statements about the specialized operators on the parameter domain specified above.

\begin{proposition}
For the above specialization, the fifteen displayed commutator identities hold wherever their rational coefficients are defined, with the coefficients of Appendix~\ref{sup commutator coefficients}.
\end{proposition}
\begin{proof}
Their grades agree term by term. Using the graded action formula, the six action polynomials are
\[
 b_4u+c_3,\quad c_2,\quad a_3u(u-1)+b_2u+c_1,\quad
 a_1u(u-1)+b_0u,\quad a_0u(u-1),\quad u-t,
\]
with grades $3,2,1,-1,-2,0$, respectively. Apply the graded action formula repeatedly to each ordered product, substitute the displayed rational coefficients, and clear their denominators. Coefficient comparison in $u$ gives zero in each of the fifteen differences. For example,
\[
 [A_2,A_{-2}]z^u
 =a_0c_2\{u(u-1)-(u+2)(u+1)\}z^u
 =-2a_0c_2(2u+1)z^u,
\]
which is the stated expression in $P_0$. The same multiplication formula gives every other identity without imposing a finite-dimensional truncation.
\end{proof}

\subsection{Coefficients in the expanded specialization}\label{sup commutator coefficients}
For the explicit specialization above it is convenient to introduce
\begin{align*}
R&=a_3b_0-a_1b_2,\\
D_1&=a_1^2(b_2+c_1)-a_1b_0(a_3+b_2)+a_3b_0^2,\\
D_2&=a_1^2c_1+(a_1+b_0)R,\\
D_3&=R(2b_4+c_3)+a_1b_4c_1,\qquad
D_4=Rc_3+a_1b_4c_1,\\
S&=-3a_1b_2c_3+6a_1b_4c_1+3a_1c_1c_3+3a_3b_0c_3-4b_0b_4c_1.
\end{align*}
A sufficient common domain is
\[
 a_0b_0c_1c_2\,t(t-1)D_1D_2D_3D_4\ne0.
\]
The coefficients can then be listed compactly by commutator family.  This notation removes the repeated denominators that obscure the structure in the fully expanded formulas.

\small
\begin{align*}
\gamma^{12}_1={}&-\frac{2}{c_1D_1}\Bigl\{a_1^2[(a_3+b_2)(b_2+c_1)-b_2t(a_3+b_2)+2a_3c_1t]\\[-2pt]
&\hspace{3.0cm}+a_1b_0(a_3+b_2)[a_3(t-1)-b_2]+a_3b_0^2(a_3+b_2)\Bigr\},\\
\gamma^{12}_2={}&-\frac{2}{c_1c_2D_1}\Bigl\{a_3^2[a_1t(b_2-2c_1)-a_1(b_2+c_1)+b_0(2c_1-b_2t)]\\[-2pt]
&\hspace{3.0cm}+a_3b_2(a_1b_2t-3a_1c_1-b_0b_2)+a_1b_2^3+a_3^3b_0(1-t)\Bigr\},\\
\gamma^{12}_3={}&\frac{2a_1[(a_3+b_2)(a_1b_2-a_3b_0)-2a_1a_3c_1]}{c_1D_1},\\
\gamma^{12}_4={}&\frac{2a_3[(a_3+b_2)R+2a_1a_3c_1]}{c_1c_2D_1}.
\end{align*}

\begin{align*}
\gamma^{13}_1={}&-\frac{2c_2}{c_1}\left[a_1+b_0-\frac{a_1t\{(a_1+b_0)(a_1b_2-a_3b_0)-2a_1^2c_1\}}{D_1}\right],\\
\gamma^{13}_2={}&\frac{2}{c_1D_1}\Bigl\{a_1^2[a_3(b_2+2c_1t+c_1-tb_2)-b_2(b_2-2c_1)]\\[-2pt]
&\hspace{3.0cm}-a_1b_0[(a_3-b_2)^2+a_3c_1]+a_1a_3b_0t(a_3-b_2)+a_3b_0^2[a_3(t-1)+b_2]\Bigr\},\\
\gamma^{13}_3={}&\frac{2a_1c_2[(a_1+b_0)(a_1b_2-a_3b_0)-2a_1^2c_1]}{c_1D_1},\\
\gamma^{13}_4={}&\frac{2a_3[2a_1^2c_1+(a_1+b_0)R]}{c_1D_1}.
\end{align*}

\begin{align*}
\gamma^{24}_1={}&\frac{2a_0}{b_0D_2}\Bigl\{a_3b_0[a_1(4b_2t-5b_2-2c_1t+c_1)-b_0(2b_2t-b_2+c_1)]\\[-2pt]
&\hspace{2.7cm}+a_1[b_0b_2(2b_2t-b_2+c_1)-a_1(b_2+c_1)(b_2(t-2)+c_1)]-3a_3^2b_0^2(t-1)\Bigr\},\\
\gamma^{24}_2={}&\frac{2a_1[a_1(a_1(b_2+c_1)-2b_0b_2)+3a_3b_0^2]}{b_0D_2},\\
\gamma^{24}_3={}&-\frac{2a_0}{b_0D_2}\Bigl\{2a_3b_0[a_1(c_1-2b_2)+b_0b_2]+a_1b_2[a_1(b_2+c_1)-2b_0b_2]+3a_3^2b_0^2\Bigr\},\\
\gamma^{24}_4={}&-\frac{2a_3[a_1(a_1(b_2+c_1)-2b_0b_2)+3a_3b_0^2]}{b_0c_2D_2}.
\end{align*}

\begin{align*}
\gamma^{34}_1&=-\frac{2a_1[a_1^2(b_2(t-4)+c_1)-a_1b_0(a_3(t-4)+b_2)+a_3b_0^2]}{b_0D_2},\\
\gamma^{34}_2&=\frac{2a_1^4}{a_0b_0D_2},\qquad
\gamma^{34}_3=\frac{2a_1^2R}{b_0D_2},\qquad
\gamma^{34}_4=-\frac{2a_1^3a_3}{a_0b_0c_2D_2}.
\end{align*}

\begin{align*}
\gamma^{01}_1&=\frac{2b_4R}{D_3},\qquad
\gamma^{01}_2=\frac{2a_1b_4^2}{c_2D_3},\qquad
\gamma^{01}_3=-\frac{2a_3b_4^2}{c_2^2D_3},\\
\gamma^{02}_1&=\frac{b_4[2t^2(6a_3+b_2)-2c_1t+c_1]+6c_3t[a_3(t+2)+b_2]-3c_3(2a_3+b_2)}{c_2^2t(t-1)},\\
\gamma^{02}_2&=\frac{b_4[c_1-t(5a_3t+7a_3+2b_2)]-3c_3[2a_3(t+1)+b_2]}{a_0c_2^3t(t-1)},\\
\gamma^{02}_3&=\frac{2b_4t(6a_3+b_2)+3c_3[2a_3(t+1)+b_2]-b_4c_1}{c_2^2t(t-1)}.
\end{align*}

\begin{align*}
\gamma^{03}_1&=-\frac{6a_1(2b_4t+c_3t+c_3)+b_0(4b_4t+3c_3)}{c_2},\\
\gamma^{03}_2&=-\frac{2[3a_1(2b_4+c_3)+2b_0b_4]}{c_2},\qquad
\gamma^{03}_3=-\frac{7a_1b_4}{a_0c_2^2},\\
\gamma^{04}_1&=-\frac{6a_0c_3}{c_1},\qquad
\gamma^{04}_2=\frac{2RS}{b_0c_1D_4},\qquad
\gamma^{04}_3=-\frac{6a_0[c_3(c_1-b_2)+2b_4c_1]}{b_0c_1c_2},\\
\gamma^{04}_4&=\frac{2a_1b_4S}{b_0c_1c_2D_4},\qquad
\gamma^{04}_5=-\frac{2a_3b_4S}{b_0c_1c_2^2D_4}.
\end{align*}
\normalsize

\subsection{Alternative order}

For each of the $127$ nonempty exponent sets, the same procedure is applied to the full generator set and to the required nested subset with the induced ordering. Zero generators are omitted: permuting them has no effect on an ordered expression. Successful cases require one common ordering, while each unsuccessful case is checked in every effective ordering. This gives the counts in Theorem~\ref{all 127 closure theorem}, the sixteen exponent sets in Appendix~\ref{Distribution of the finite L6 families}, and the orders already listed in Tables~\ref{tab:alternative-sub} and~\ref{tab:alternative-full}. The coefficient systems, finite positive certificates and unrestricted negative certificates are contained in the same computational companion.

\begin{table}[htbp]
\centering
\small
\renewcommand{\arraystretch}{1.16}
\setlength{\tabcolsep}{9pt}
\caption{Alternative orders for nested closure, verified by the coefficient certificates. Relations among $A_2,A_1,A_{-1},A_{-2},\mathcal E$ use only these generators and relations involving $A_3$ may use the full set.}
\label{tab:alternative-sub}
\begin{tabular}{cll}
\toprule
Case & Monomial space & Effective alternative order \\
\midrule
1 & $\operatorname{span}\{1\}$ & $A_{3}\succ A_{1}\succ A_{2}\succ A_{-1}\succ A_{-2}$ \\
2 & $\operatorname{span}\{z\}$ & $A_{3}\succ A_{1}\succ A_{2}\succ A_{-2}\succ A_{-1}$ \\
3 & $\operatorname{span}\{z^{2}\}$ & $A_{3}\succ A_{-1}\succ A_{2}\succ A_{1}$ \\
4 & $\operatorname{span}\{z^{3}\}$ & $A_{3}\succ A_{1}\succ A_{2}\succ A_{-1}$ \\
5 & $\operatorname{span}\{z^{4}\}$ & $A_{3}\succ A_{1}\succ A_{2}\succ A_{-1}$ \\
6 & $\operatorname{span}\{z^{5}\}$ & $A_{3}\succ A_{1}\succ A_{2}\succ A_{-1}$ \\
7 & $\operatorname{span}\{z^{6}\}$ & $A_{3}\succ A_{1}\succ A_{2}\succ A_{-1}$ \\
8 & $\operatorname{span}\{1,z\}$ & $A_{2}\succ A_{1}\succ A_{3}\succ A_{-1}\succ A_{-2}$ \\
9 & $\operatorname{span}\{1,z^{2}\}$ & $A_{3}\succ A_{1}\succ A_{2}\succ A_{-2}\succ A_{-1}$ \\
11 & $\operatorname{span}\{1,z^{4}\}$ & $A_{3}\succ A_{-1}\succ A_{2}\succ A_{1}$ \\
12 & $\operatorname{span}\{1,z^{5}\}$ & $A_{3}\succ A_{-1}\succ A_{2}\succ A_{1}$ \\
13 & $\operatorname{span}\{1,z^{6}\}$ & $A_{3}\succ A_{-1}\succ A_{2}\succ A_{1}$ \\
14 & $\operatorname{span}\{z,z^{2}\}$ & $A_{2}\succ A_{1}\succ A_{3}\succ A_{-1}$ \\
19 & $\operatorname{span}\{z^{2},z^{3}\}$ & $A_{2}\succ A_{-1}\succ A_{3}\succ A_{1}$ \\
23 & $\operatorname{span}\{z^{3},z^{4}\}$ & $A_{2}\succ A_{-1}\succ A_{3}\succ A_{1}$ \\
26 & $\operatorname{span}\{z^{4},z^{5}\}$ & $A_{2}\succ A_{1}\succ A_{3}\succ A_{-1}$ \\
28 & $\operatorname{span}\{z^{5},z^{6}\}$ & $A_{2}\succ A_{1}\succ A_{3}\succ A_{-1}$ \\
30 & $\operatorname{span}\{1,z,z^{3}\}$ & $A_{-1}\succ A_{2}\succ A_{-2}\succ A_{1}$ \\
34 & $\operatorname{span}\{1,z^{2},z^{3}\}$ & $A_{1}\succ A_{2}\succ A_{-1}$ \\
\bottomrule
\end{tabular}
\end{table}

\begin{table}[htbp]
\centering
\small
\renewcommand{\arraystretch}{1.16}
\setlength{\tabcolsep}{9pt}
\caption{Alternative orders for full generator closure, verified by the coefficient certificates. All generators may occur in every commutator relation.}
\label{tab:alternative-full}
\begin{tabular}{cll}
\toprule
Case & Monomial space & Effective alternative order \\
\midrule
2 & $\operatorname{span}\{z\}$ & $A_{3}\succ A_{2}\succ A_{1}\succ A_{-2}\succ A_{-1}$ \\
8 & $\operatorname{span}\{1,z\}$ & $A_{2}\succ A_{1}\succ A_{3}\succ A_{-1}\succ A_{-2}$ \\
9 & $\operatorname{span}\{1,z^{2}\}$ & $A_{3}\succ A_{2}\succ A_{1}\succ A_{-2}\succ A_{-1}$ \\
14 & $\operatorname{span}\{z,z^{2}\}$ & $A_{2}\succ A_{1}\succ A_{3}\succ A_{-1}$ \\
15 & $\operatorname{span}\{z,z^{3}\}$ & $A_{3}\succ A_{2}\succ A_{-2}\succ A_{1}$ \\
19 & $\operatorname{span}\{z^{2},z^{3}\}$ & $A_{2}\succ A_{-1}\succ A_{3}\succ A_{1}$ \\
23 & $\operatorname{span}\{z^{3},z^{4}\}$ & $A_{2}\succ A_{-1}\succ A_{3}\succ A_{1}$ \\
26 & $\operatorname{span}\{z^{4},z^{5}\}$ & $A_{2}\succ A_{1}\succ A_{3}\succ A_{-1}$ \\
28 & $\operatorname{span}\{z^{5},z^{6}\}$ & $A_{2}\succ A_{1}\succ A_{3}\succ A_{-1}$ \\
30 & $\operatorname{span}\{1,z,z^{3}\}$ & $A_{-1}\succ A_{2}\succ A_{-2}\succ A_{1}$ \\
34 & $\operatorname{span}\{1,z^{2},z^{3}\}$ & $A_{1}\succ A_{2}\succ A_{-1}$ \\
\bottomrule
\end{tabular}
\end{table}

\newpage

\section{\texorpdfstring{Complete gap constraints and bounded $\mathcal L_6$ enumeration}{Complete gap constraints and bounded L6 enumeration}}\label{bounded enumeration appendix}
This appendix records the endpoint constraints and the complete bounded enumeration used in Section~\ref{Gap based classification of ladder actions}.
\subsection{Ordered gaps, including the endpoints}\label{Ordered gaps, including the endpoints}

Let $K=\{k_0<\cdots<k_M\}\subset\mathbb Z_{\geq0}$ and let $\delta_j=k_j-k_{j-1}$ for $1\leq j\leq M$. These gaps retain their order: sorting their numerical values would lose the information needed to identify a source and its adjacent target. When $M=0$, there are no gaps and both ladder actions must vanish on the single monomial.

For a positive grade $q\leq n-2$, define the forbidden set
\begin{equation}\label{positive forbidden set}
 F_q=\{k_M\}\cup\{k_j:0\leq j<M,\ \delta_{j+1}\neq q\}.
\end{equation}
The complete admissibility conditions for this grade are
\begin{equation}
 \begin{pmatrix}
 s_1(s_1-1)&s_1&1\\[-2pt]
 \vdots&\vdots&\vdots\\[-2pt]
 s_r(s_r-1)&s_r&1
 \end{pmatrix}
 \begin{pmatrix}a_{q+2}\\ b_{q+1}\\c_q\end{pmatrix}=0,
 \qquad F_q=\{s_1,\ldots,s_r\}.
\end{equation}
The rows at distinct sources have rank $\min(r,3)$ because their columns span the polynomials of degree at most two. Thus the grade-$q$ parameter space has dimension $\max(3-r,0)$. If $F_q=\{k_M\}$, its action polynomial has the form $(u-k_M)(\alpha u+\beta)$. If $F_q=\{k_M,v\}$, it has the form $\alpha(u-k_M)(u-v)$. Three or more forbidden sources force the grade-$q$ component to vanish identically. This includes the upper endpoint in every case and avoids treating $k_M$ as a possible raising source.

For grade $-1$, set
\begin{equation}
 F_{-1}=\bigl(\{k_0\}\cup\{k_j:1\leq j\leq M,\ \delta_j\neq1\}\bigr)\setminus\{0\}.
\end{equation}
For every $s\in F_{-1}$ the equation is
\begin{equation}
 (s-1)a_1+b_0=0.
\end{equation}
Consequently there are two free parameters if $F_{-1}$ is empty, one if it has one element, and no free parameters if it has at least two elements. The source zero is excluded because its derivative vanishes automatically. One must not count that automatic zero as a root of the remaining affine factor.

For grade $-2$, set
\begin{equation}
 F_{-2}=\bigl(\{k_0\}\cup\{k_j:1\leq j\leq M,\ \delta_j\neq2\}\bigr)\setminus\{0,1\}.
\end{equation}
Then $a_0$ is free if $F_{-2}$ is empty and is forced to zero otherwise. These formulas recover the lower boundary cases: $k_0=0$ imposes no extra condition, $k_0=1$ forces $b_0=0$, and $k_0\geq2$ forces both $a_0=0$ and $(k_0-1)a_1+b_0=0$. The diagonal parameters $a_2,b_1,c_0$ are unrestricted.

Together these equations are necessary and sufficient by the coefficient criterion of the main text. They also cover one- and two-dimensional spaces, for which root count arguments that assume three distinct sources would be invalid. For example, on $\operatorname{span}\{z^i,z^{i+s},z^{i+s+r}\}$ the last exponent is $i+s+r$, not $i+r$ and its use in \eqref{positive forbidden set} automatically places the roots correctly.

\subsection{Generic graphs and the finite table}
We solve the independent coefficient systems above for every nonempty subset of $\{0,\ldots,6\}$ with $n=5$. A potential edge is present in the generic graph exactly when its action coefficient is not identically zero on the solution space. Excluding parameter values for which any of these coefficients is zero leaves a nonempty open set where all these edges are present. Special parameter values can delete edges. The generic classification need not describe every special choice of parameters. The action graph in Table~\ref{tab:all-exponents-action-graphs} records these generic nonzero transitions.

The generic leading degree is the largest index $i$ for which $a_i$ is not forced to zero. The independent grade systems make the allowable coefficients of $X$ independent. The discriminant vanishes identically exactly when every allowed polynomial has a multiple root. In this enumeration that occurs when the lowest available power of $z$ is at least two, otherwise a polynomial with no repeated roots can be chosen. For instance, a permitted constant term together with the leading monomial gives a polynomial with two terms and no repeated roots, while a permitted linear term gives a polynomial $\alpha z+\beta z^d$ with no repeated roots when $d>1$ and $\alpha\beta\neq0$. The same argument covers the remaining cases of low degree. This is a generic statement: a family whose discriminant is not identically zero can still contain repeated root members.

The $sl(2)$ column tests whether all coefficients in the admissible family satisfy the standard $sl(2)$ constraints with truncation degree $k_M$. It does not require nonzero raising action. Thus its $74$ positive entries include families excluded by any additional nonzero raising requirement. For $k_M<2$ the constraints are tested directly and no converse from ordinary invariance is used.
\definecolor{TThreeUp}{RGB}{0,75,185}
\definecolor{TThreeDown}{RGB}{190,35,35}
\newcommand{\TThreeGraph}[3]{%
  \begin{tikzpicture}[x=4.8mm,y=1mm,baseline=-2.8mm,
    >={Stealth[length=1.1mm,width=.8mm]},line width=.35pt]
    \path[use as bounding box] (-.25,-4.7) rectangle (6.25,2.3);
    \foreach \e [count=\i from 1] in {#1}{%
      \coordinate (v\i) at (\i-1,0);
      \fill (v\i) circle[radius=.38mm];
      \node[anchor=north,inner sep=0pt,font=\fontsize{7}{7}\selectfont]
        at (\i-1,-1.8) {$\ifnum\e=0 1\else\ifnum\e=1 z\else z^{\e}\fi\fi$};
    }
    \if\relax\detokenize{#2}\relax\else
      \foreach \a/\b in {#2}{%
        \draw[->,TThreeUp,shorten <=.55mm,shorten >=.55mm]
          (v\a) to[bend left=26] (v\b);
      }
    \fi
    \if\relax\detokenize{#3}\relax\else
      \foreach \a/\b in {#3}{%
        \draw[->,TThreeDown,shorten <=.55mm,shorten >=.55mm]
          (v\a) to[bend left=26] (v\b);
      }
    \fi
  \end{tikzpicture}%
}

\begingroup
\fontsize{8}{10}\selectfont
\setlength{\tabcolsep}{2.1pt}
\renewcommand{\arraystretch}{1}
\setlength{\LTpre}{6pt}
\setlength{\LTpost}{6pt}
\begin{longtable}{@{}lcccc l@{\hspace{9pt}}lcccc l@{}}
\caption{All 127 nonempty exponent sets, arranged in two blocks.
Here $d=\deg X$, $T$ is the generic graph type, and the $sl(2)$
column records the standard $sl(2)$ constraints.
The degree and action graph are generic; $\Delta_X=0$ means identically
zero on the family. Vertices are the monomials $z^s$ in increasing exponent
order. Blue arrows show the raising action and red arrows the lowering
action; diagonal actions are omitted. A missing arrow means that its
coefficient vanishes identically on the family.}\label{tab:all-exponents-action-graphs}\\
\toprule
Exponents & $T$ & $d$ & $\Delta_X$ & $\mathfrak{sl}(2)$ & Action graph & Exponents & $T$ & $d$ & $\Delta_X$ & $\mathfrak{sl}(2)$ & Action graph \\
\midrule
\endfirsthead
\multicolumn{12}{c}{\tablename\ \thetable\ (continued)}\\
\toprule
Exponents & $T$ & $d$ & $\Delta_X$ & $\mathfrak{sl}(2)$ & Action graph & Exponents & $T$ & $d$ & $\Delta_X$ & $\mathfrak{sl}(2)$ & Action graph \\
\midrule
\endhead
\midrule
\multicolumn{12}{r}{\emph{Continued on next page}}\\
\endfoot
\bottomrule
\endlastfoot
$0$ & VI & $5$ & $\ne0$ & N & \TThreeGraph{0}{}{} & $0,1,2,4$ & IV & $3$ & $\ne0$ & Y & \TThreeGraph{0,1,2,4}{1/2,2/3}{2/1,3/2} \\
$1$ & VI & $5$ & $\ne0$ & N & \TThreeGraph{1}{}{} & $0,1,2,5$ & IV & $3$ & $\ne0$ & Y & \TThreeGraph{0,1,2,5}{1/2,2/3}{2/1,3/2} \\
$2$ & VI & $5$ & $\ne0$ & N & \TThreeGraph{2}{}{} & $0,1,2,6$ & IV & $3$ & $\ne0$ & Y & \TThreeGraph{0,1,2,6}{1/2,2/3}{2/1,3/2} \\
$3$ & VI & $5$ & $\ne0$ & N & \TThreeGraph{3}{}{} & $0,1,3,4$ & IV & $3$ & $\ne0$ & Y & \TThreeGraph{0,1,3,4}{1/2,3/4}{2/1,4/3} \\
$4$ & VI & $5$ & $\ne0$ & N & \TThreeGraph{4}{}{} & $0,1,3,5$ & IV & $4$ & $\ne0$ & N & \TThreeGraph{0,1,3,5}{2/3,3/4}{3/2,4/3} \\
$5$ & VI & $5$ & $\ne0$ & N & \TThreeGraph{5}{}{} & $0,1,3,6$ & VI & $2$ & $0$ & Y & \TThreeGraph{0,1,3,6}{}{} \\
$6$ & VI & $5$ & $\ne0$ & N & \TThreeGraph{6}{}{} & $0,1,4,5$ & IV & $3$ & $\ne0$ & Y & \TThreeGraph{0,1,4,5}{1/2,3/4}{2/1,4/3} \\
$0,1$ & I & $5$ & $\ne0$ & N & \TThreeGraph{0,1}{1/2}{2/1} & $0,1,4,6$ & VI & $2$ & $0$ & Y & \TThreeGraph{0,1,4,6}{}{} \\
$0,2$ & I & $5$ & $\ne0$ & N & \TThreeGraph{0,2}{1/2}{2/1} & $0,1,5,6$ & IV & $3$ & $\ne0$ & Y & \TThreeGraph{0,1,5,6}{1/2,3/4}{2/1,4/3} \\
$0,3$ & III & $5$ & $\ne0$ & N & \TThreeGraph{0,3}{1/2}{} & $0,2,3,4$ & IV & $3$ & $\ne0$ & Y & \TThreeGraph{0,2,3,4}{2/3,3/4}{3/2,4/3} \\
$0,4$ & VI & $5$ & $\ne0$ & N & \TThreeGraph{0,4}{}{} & $0,2,3,5$ & V & $4$ & $0$ & N & \TThreeGraph{0,2,3,5}{1/2,3/4}{} \\
$0,5$ & VI & $5$ & $\ne0$ & N & \TThreeGraph{0,5}{}{} & $0,2,3,6$ & VI & $2$ & $0$ & Y & \TThreeGraph{0,2,3,6}{}{} \\
$0,6$ & VI & $5$ & $\ne0$ & N & \TThreeGraph{0,6}{}{} & $0,2,4,5$ & V & $4$ & $0$ & Y & \TThreeGraph{0,2,4,5}{1/2,2/3}{} \\
$1,2$ & I & $5$ & $\ne0$ & N & \TThreeGraph{1,2}{1/2}{2/1} & $0,2,4,6$ & I & $4$ & $\ne0$ & N & \TThreeGraph{0,2,4,6}{1/2,2/3,3/4}{2/1,3/2,4/3} \\
$1,3$ & I & $5$ & $\ne0$ & N & \TThreeGraph{1,3}{1/2}{2/1} & $0,2,5,6$ & VI & $2$ & $0$ & Y & \TThreeGraph{0,2,5,6}{}{} \\
$1,4$ & III & $5$ & $0$ & N & \TThreeGraph{1,4}{1/2}{} & $0,3,4,5$ & IV & $3$ & $\ne0$ & Y & \TThreeGraph{0,3,4,5}{2/3,3/4}{3/2,4/3} \\
$1,5$ & VI & $5$ & $0$ & N & \TThreeGraph{1,5}{}{} & $0,3,4,6$ & VI & $2$ & $0$ & Y & \TThreeGraph{0,3,4,6}{}{} \\
$1,6$ & VI & $5$ & $0$ & N & \TThreeGraph{1,6}{}{} & $0,3,5,6$ & VI & $2$ & $0$ & Y & \TThreeGraph{0,3,5,6}{}{} \\
$2,3$ & I & $5$ & $\ne0$ & N & \TThreeGraph{2,3}{1/2}{2/1} & $0,4,5,6$ & IV & $3$ & $\ne0$ & Y & \TThreeGraph{0,4,5,6}{2/3,3/4}{3/2,4/3} \\
$2,4$ & III & $5$ & $0$ & N & \TThreeGraph{2,4}{1/2}{} & $1,2,3,4$ & I & $3$ & $\ne0$ & Y & \TThreeGraph{1,2,3,4}{1/2,2/3,3/4}{2/1,3/2,4/3} \\
$2,5$ & III & $5$ & $0$ & N & \TThreeGraph{2,5}{1/2}{} & $1,2,3,5$ & V & $3$ & $0$ & Y & \TThreeGraph{1,2,3,5}{1/2,2/3}{} \\
$2,6$ & VI & $5$ & $0$ & N & \TThreeGraph{2,6}{}{} & $1,2,3,6$ & V & $3$ & $0$ & Y & \TThreeGraph{1,2,3,6}{1/2,2/3}{} \\
$3,4$ & I & $5$ & $\ne0$ & N & \TThreeGraph{3,4}{1/2}{2/1} & $1,2,4,5$ & V & $3$ & $0$ & Y & \TThreeGraph{1,2,4,5}{1/2,3/4}{} \\
$3,5$ & III & $5$ & $0$ & N & \TThreeGraph{3,5}{1/2}{} & $1,2,4,6$ & V & $4$ & $0$ & N & \TThreeGraph{1,2,4,6}{2/3,3/4}{} \\
$3,6$ & III & $5$ & $0$ & N & \TThreeGraph{3,6}{1/2}{} & $1,2,5,6$ & V & $3$ & $0$ & Y & \TThreeGraph{1,2,5,6}{1/2,3/4}{} \\
$4,5$ & I & $5$ & $\ne0$ & N & \TThreeGraph{4,5}{1/2}{2/1} & $1,3,4,5$ & V & $3$ & $0$ & Y & \TThreeGraph{1,3,4,5}{2/3,3/4}{} \\
$4,6$ & III & $5$ & $0$ & N & \TThreeGraph{4,6}{1/2}{} & $1,3,4,6$ & V & $4$ & $0$ & N & \TThreeGraph{1,3,4,6}{1/2,3/4}{} \\
$5,6$ & I & $5$ & $\ne0$ & N & \TThreeGraph{5,6}{1/2}{2/1} & $1,3,5,6$ & V & $4$ & $0$ & Y & \TThreeGraph{1,3,5,6}{1/2,2/3}{} \\
$0,1,2$ & I & $3$ & $\ne0$ & Y & \TThreeGraph{0,1,2}{1/2,2/3}{2/1,3/2} & $1,4,5,6$ & V & $3$ & $0$ & Y & \TThreeGraph{1,4,5,6}{2/3,3/4}{} \\
$0,1,3$ & I & $4$ & $\ne0$ & N & \TThreeGraph{0,1,3}{1/2,2/3}{2/1,3/2} & $2,3,4,5$ & I & $3$ & $\ne0$ & Y & \TThreeGraph{2,3,4,5}{1/2,2/3,3/4}{2/1,3/2,4/3} \\
$0,1,4$ & II & $5$ & $\ne0$ & N & \TThreeGraph{0,1,4}{1/2,2/3}{2/1} & $2,3,4,6$ & V & $3$ & $0$ & Y & \TThreeGraph{2,3,4,6}{1/2,2/3}{} \\
$0,1,5$ & IV & $3$ & $\ne0$ & Y & \TThreeGraph{0,1,5}{1/2}{2/1} & $2,3,5,6$ & V & $3$ & $0$ & Y & \TThreeGraph{2,3,5,6}{1/2,3/4}{} \\
$0,1,6$ & IV & $3$ & $\ne0$ & Y & \TThreeGraph{0,1,6}{1/2}{2/1} & $2,4,5,6$ & V & $3$ & $0$ & Y & \TThreeGraph{2,4,5,6}{2/3,3/4}{} \\
$0,2,3$ & II & $4$ & $\ne0$ & Y & \TThreeGraph{0,2,3}{1/2,2/3}{3/2} & $3,4,5,6$ & I & $3$ & $\ne0$ & Y & \TThreeGraph{3,4,5,6}{1/2,2/3,3/4}{2/1,3/2,4/3} \\
$0,2,4$ & I & $4$ & $\ne0$ & N & \TThreeGraph{0,2,4}{1/2,2/3}{2/1,3/2} & $0,1,2,3,4$ & I & $3$ & $\ne0$ & Y & \TThreeGraph{0,1,2,3,4}{1/2,2/3,3/4,4/5}{2/1,3/2,4/3,5/4} \\
$0,2,5$ & III & $5$ & $0$ & N & \TThreeGraph{0,2,5}{1/2,2/3}{} & $0,1,2,3,5$ & IV & $3$ & $\ne0$ & Y & \TThreeGraph{0,1,2,3,5}{1/2,2/3,3/4}{2/1,3/2,4/3} \\
$0,2,6$ & V & $4$ & $0$ & N & \TThreeGraph{0,2,6}{1/2}{} & $0,1,2,3,6$ & IV & $3$ & $\ne0$ & Y & \TThreeGraph{0,1,2,3,6}{1/2,2/3,3/4}{2/1,3/2,4/3} \\
$0,3,4$ & II & $5$ & $\ne0$ & N & \TThreeGraph{0,3,4}{1/2,2/3}{3/2} & $0,1,2,4,5$ & IV & $3$ & $\ne0$ & Y & \TThreeGraph{0,1,2,4,5}{1/2,2/3,4/5}{2/1,3/2,5/4} \\
$0,3,5$ & III & $5$ & $0$ & N & \TThreeGraph{0,3,5}{1/2,2/3}{} & $0,1,2,4,6$ & VI & $2$ & $0$ & Y & \TThreeGraph{0,1,2,4,6}{}{} \\
$0,3,6$ & III & $5$ & $0$ & N & \TThreeGraph{0,3,6}{1/2,2/3}{} & $0,1,2,5,6$ & IV & $3$ & $\ne0$ & Y & \TThreeGraph{0,1,2,5,6}{1/2,2/3,4/5}{2/1,3/2,5/4} \\
$0,4,5$ & IV & $3$ & $\ne0$ & Y & \TThreeGraph{0,4,5}{2/3}{3/2} & $0,1,3,4,5$ & IV & $3$ & $\ne0$ & Y & \TThreeGraph{0,1,3,4,5}{1/2,3/4,4/5}{2/1,4/3,5/4} \\
$0,4,6$ & V & $4$ & $0$ & N & \TThreeGraph{0,4,6}{2/3}{} & $0,1,3,4,6$ & VI & $2$ & $0$ & Y & \TThreeGraph{0,1,3,4,6}{}{} \\
$0,5,6$ & IV & $3$ & $\ne0$ & Y & \TThreeGraph{0,5,6}{2/3}{3/2} & $0,1,3,5,6$ & VI & $2$ & $0$ & Y & \TThreeGraph{0,1,3,5,6}{}{} \\
$1,2,3$ & I & $3$ & $\ne0$ & Y & \TThreeGraph{1,2,3}{1/2,2/3}{2/1,3/2} & $0,1,4,5,6$ & IV & $3$ & $\ne0$ & Y & \TThreeGraph{0,1,4,5,6}{1/2,3/4,4/5}{2/1,4/3,5/4} \\
$1,2,4$ & III & $4$ & $0$ & N & \TThreeGraph{1,2,4}{1/2,2/3}{} & $0,2,3,4,5$ & IV & $3$ & $\ne0$ & Y & \TThreeGraph{0,2,3,4,5}{2/3,3/4,4/5}{3/2,4/3,5/4} \\
$1,2,5$ & III & $5$ & $0$ & N & \TThreeGraph{1,2,5}{1/2,2/3}{} & $0,2,3,4,6$ & VI & $2$ & $0$ & Y & \TThreeGraph{0,2,3,4,6}{}{} \\
$1,2,6$ & V & $3$ & $0$ & Y & \TThreeGraph{1,2,6}{1/2}{} & $0,2,3,5,6$ & VI & $2$ & $0$ & Y & \TThreeGraph{0,2,3,5,6}{}{} \\
$1,3,4$ & III & $4$ & $0$ & Y & \TThreeGraph{1,3,4}{1/2,2/3}{} & $0,2,4,5,6$ & VI & $2$ & $0$ & Y & \TThreeGraph{0,2,4,5,6}{}{} \\
$1,3,5$ & I & $4$ & $\ne0$ & N & \TThreeGraph{1,3,5}{1/2,2/3}{2/1,3/2} & $0,3,4,5,6$ & IV & $3$ & $\ne0$ & Y & \TThreeGraph{0,3,4,5,6}{2/3,3/4,4/5}{3/2,4/3,5/4} \\
$1,3,6$ & III & $5$ & $0$ & N & \TThreeGraph{1,3,6}{1/2,2/3}{} & $1,2,3,4,5$ & I & $3$ & $\ne0$ & Y & \TThreeGraph{1,2,3,4,5}{1/2,2/3,3/4,4/5}{2/1,3/2,4/3,5/4} \\
$1,4,5$ & III & $5$ & $0$ & N & \TThreeGraph{1,4,5}{1/2,2/3}{} & $1,2,3,4,6$ & V & $3$ & $0$ & Y & \TThreeGraph{1,2,3,4,6}{1/2,2/3,3/4}{} \\
$1,4,6$ & III & $5$ & $0$ & N & \TThreeGraph{1,4,6}{1/2,2/3}{} & $1,2,3,5,6$ & V & $3$ & $0$ & Y & \TThreeGraph{1,2,3,5,6}{1/2,2/3,4/5}{} \\
$1,5,6$ & V & $3$ & $0$ & Y & \TThreeGraph{1,5,6}{2/3}{} & $1,2,4,5,6$ & V & $3$ & $0$ & Y & \TThreeGraph{1,2,4,5,6}{1/2,3/4,4/5}{} \\
$2,3,4$ & I & $3$ & $\ne0$ & Y & \TThreeGraph{2,3,4}{1/2,2/3}{2/1,3/2} & $1,3,4,5,6$ & V & $3$ & $0$ & Y & \TThreeGraph{1,3,4,5,6}{2/3,3/4,4/5}{} \\
$2,3,5$ & III & $4$ & $0$ & N & \TThreeGraph{2,3,5}{1/2,2/3}{} & $2,3,4,5,6$ & I & $3$ & $\ne0$ & Y & \TThreeGraph{2,3,4,5,6}{1/2,2/3,3/4,4/5}{2/1,3/2,4/3,5/4} \\
$2,3,6$ & III & $5$ & $0$ & N & \TThreeGraph{2,3,6}{1/2,2/3}{} & $0,1,2,3,4,5$ & I & $3$ & $\ne0$ & Y & \TThreeGraph{0,1,2,3,4,5}{1/2,2/3,3/4,4/5,5/6}{2/1,3/2,4/3,5/4,6/5} \\
$2,4,5$ & III & $4$ & $0$ & Y & \TThreeGraph{2,4,5}{1/2,2/3}{} & $0,1,2,3,4,6$ & IV & $3$ & $\ne0$ & Y & \TThreeGraph{0,1,2,3,4,6}{1/2,2/3,3/4,4/5}{2/1,3/2,4/3,5/4} \\
$2,4,6$ & III & $4$ & $0$ & N & \TThreeGraph{2,4,6}{1/2,2/3}{} & $0,1,2,3,5,6$ & IV & $3$ & $\ne0$ & Y & \TThreeGraph{0,1,2,3,5,6}{1/2,2/3,3/4,5/6}{2/1,3/2,4/3,6/5} \\
$2,5,6$ & III & $5$ & $0$ & N & \TThreeGraph{2,5,6}{1/2,2/3}{} & $0,1,2,4,5,6$ & IV & $3$ & $\ne0$ & Y & \TThreeGraph{0,1,2,4,5,6}{1/2,2/3,4/5,5/6}{2/1,3/2,5/4,6/5} \\
$3,4,5$ & I & $3$ & $\ne0$ & Y & \TThreeGraph{3,4,5}{1/2,2/3}{2/1,3/2} & $0,1,3,4,5,6$ & IV & $3$ & $\ne0$ & Y & \TThreeGraph{0,1,3,4,5,6}{1/2,3/4,4/5,5/6}{2/1,4/3,5/4,6/5} \\
$3,4,6$ & III & $4$ & $0$ & N & \TThreeGraph{3,4,6}{1/2,2/3}{} & $0,2,3,4,5,6$ & IV & $3$ & $\ne0$ & Y & \TThreeGraph{0,2,3,4,5,6}{2/3,3/4,4/5,5/6}{3/2,4/3,5/4,6/5} \\
$3,5,6$ & III & $4$ & $0$ & Y & \TThreeGraph{3,5,6}{1/2,2/3}{} & $1,2,3,4,5,6$ & I & $3$ & $\ne0$ & Y & \TThreeGraph{1,2,3,4,5,6}{1/2,2/3,3/4,4/5,5/6}{2/1,3/2,4/3,5/4,6/5} \\
$4,5,6$ & I & $3$ & $\ne0$ & Y & \TThreeGraph{4,5,6}{1/2,2/3}{2/1,3/2} & $0,1,2,3,4,5,6$ & I & $3$ & $\ne0$ & Y & \TThreeGraph{0,1,2,3,4,5,6}{1/2,2/3,3/4,4/5,5/6,6/7}{2/1,3/2,4/3,5/4,6/5,7/6} \\
$0,1,2,3$ & I & $3$ & $\ne0$ & Y & \TThreeGraph{0,1,2,3}{1/2,2/3,3/4}{2/1,3/2,4/3} &  & & & & &  \\
\end{longtable}
\endgroup

\end{document}